\documentclass[%
 reprint, floatfix, superscriptaddress, longbibliography,
 amsmath,amssymb,
 aps,
 pra,
]{revtex4-2}

\usepackage[T1]{fontenc}
\usepackage[utf8]{inputenc}
\usepackage{graphicx}
\usepackage{bm}
\usepackage{booktabs}
\usepackage{xcolor}
\usepackage{pifont}
\usepackage{hyperref}
\hypersetup{colorlinks=true,linkcolor=blue,citecolor=blue,urlcolor=blue}
\usepackage{orcidlink}

\providecommand{\onecolumngrid}{\onecolumn}
\newcommand{\qber}{\mathrm{QBER}}
\newcommand{\rinf}{r_{\infty}}
\newcommand{\hbin}{h_2}

\newcommand{\pdepol}{p_{\mathrm{depol}}}
\newcommand{\psurv}{p_{\mathrm{surv}}}
\newcommand{\psig}{p_{\mathrm{sig}}}
\newcommand{\pdark}{p_{\mathrm{dark}}}
\newcommand{\ket}[1]{\left|#1\right\rangle}
\newcommand{\bra}[1]{\left\langle#1\right|}

\newcommand{\stage}[1]{\ding{\numexpr171+#1\relax}}

\begin{document}

\title{Phase-error budgets and quantum memory control in decoy-state BB84 under temporally correlated noise}

\author{Jharold Axel Alvarez-Quichca\,\orcidlink{0009-0001-6832-6280}}
\email{jharoldalvarez10@gmail.com}
\affiliation{Research Department, QuantumHub Peru, Lima 15412, Peru}
\author{Gabriel Manayay-Cadillo\,\orcidlink{0009-0008-8965-732X}}
\email{gabrielmanayayimc7@gmail.com}
\affiliation{Research Department, QuantumHub Peru, Lima 15412, Peru}
\author{Rosario Mercedes Morales Orvezo\,\orcidlink{0009-0008-2580-1679}}
\email{rosario.morales@utec.edu.pe}
\affiliation{Research Department, QuantumHub Peru, Lima 15412, Peru}
\affiliation{Department of Electrical and Mechatronics Engineering, University of Engineering and Technology, Lima 15063, Peru}
\author{Freddy Herrera Cueva\,\orcidlink{0009-0009-4793-7195}}
\email{fredhc25@illinois.edu}
\affiliation{Research Department, QuantumHub Peru, Lima 15412, Peru}
\affiliation{Holonyak Micro and Nanotechnology Laboratory and Department of Electrical and Computer Engineering, University of Illinois Urbana-Champaign, Urbana, Illinois 61801, USA}

\date{December 19, 2026}

\begin{abstract}
 In quantum repeaters and memory-assisted quantum key distribution (QKD), a node may need to store a qubit until a classical signal arrives. During storage, environmental noise randomizes the qubit phase. We study a decoy-state BB84 receiver that stores every qubit for a fixed time $\tau$ before measuring it. Our question is how much residual memory phase error this receiver can tolerate at a target key rate, modeling memory noise as a Gaussian Ornstein--Uhlenbeck process. Under ideal dynamical decoupling (DD), the resulting phase error enters the key rate through vacuum-plus-weak-decoy estimation. Since DD acts only on the stored phase, the detection probabilities are unchanged and the raw decoy-state bound on the single-photon error rate varies linearly with the memory phase error. Inverting the asymptotic key rate and optimizing the source intensities gives a phase-error budget, the upper limit on residual memory error for exceeding the target rate, against which any pulse sequence can be checked. For example, at 140~km, more than ten secret bits per million emitted gates requires a residual phase-error probability below $P_{\mathrm{crit}}\approx0.2362\%$. For memories with equal free-evolution error, the required control depends on the noise correlation time $\tau_c$. No tested sequence meets this target at $\tau_c=0.1\tau$, and a single Hahn echo is enough at $\tau_c=10\tau$. In the intermediate case, $\tau_c=\tau$, CPMG-4 is then the sequence with the fewest pulses that meets it, among Hahn echo and CPMG with 2, 4 or 8 pulses. At the same correlation time, with intensities optimized separately for each case, CPMG-4 extends the reach from 127.72 to 140.42~km. In addition, the distinct roles of decoy-state estimation and trusted-memory phase protection are illustrated by complementary PNS-inspired and effective intercept-resend tests. The results are conditional design requirements derived from an asymptotic key-rate bound.

\end{abstract}


\maketitle

\begin{center}
    \small\textit{Submitted to Physica Scripta}
\end{center}

\section{Introduction}

Quantum key distribution (QKD) allows two parties, Alice and Bob, to establish a secret key whose security follows from quantum mechanics~\cite{bennett1984,shor2000}. The security proof takes as input the observed statistics of real devices under specific assumptions about their operation. In practical decoy-state BB84, these devices include a weak coherent source, a lossy fiber and noisy detectors~\cite{scarani2009,lo2005}, so a prediction of protocol performance can be no better than the device model behind it.

Quantum memories are now entering these devices. A node of a quantum repeater or of a memory-assisted link holds a received qubit until a classical signal arrives, for example the herald of a neighboring link or a synchronization trigger~\cite{panayi2014,bhaskar2020,langenfeld2021}. Quantum memories have also been used to synchronize probabilistic photon sources~\cite{nunn2013}. In memory-assisted measurement-device-independent QKD, a stored state waits for its partner before a Bell-state measurement~\cite{panayi2014}, and in the repeater node of Ref.~\cite{langenfeld2021} the state stored in an atom had to stay coherent until a second link was established. Li \emph{et al.}~\cite{li2021memory} studied a heralded memory-assisted decoy-state receiver in which the herald suppresses background detections.

During storage, fluctuations of the environment randomize the phase of the stored qubit. Dynamical decoupling (DD) applies $\pi$ pulses that reverse the sign with which phase accumulates afterwards, so that correlated contributions before and after a pulse can cancel~\cite{hahn1950,carr1954,meiboom1958,viola1999}. How much coherence is recovered depends on how fast the noise decorrelates compared with the pulse spacing. In the language of filter functions, a balanced sequence suppresses low-frequency contributions to dephasing~\cite{cywinski2008,biercuk2011,bylander2011,alvarez2011}. Two memories that lose the same coherence under free evolution can therefore respond very differently to the same sequence.

Villanueva and Montenegro~\cite{villanueva2026intercon} compared quasi-static and independent-increment phase noise in BB84, using a phenomenological residual-time rule for DD and a secret-fraction proxy computed from the quantum bit error rate (QBER). However, knowing how noise correlations affect DD does not by itself determine which memory response meets a given cryptographic target under explicit optical constraints.

We model none of the memory-assisted protocols described above in detail. We consider instead an effective receiving node, a decoy-state BB84 link in which Bob stores each qubit for a fixed time $\tau$ and then measures it (Fig.~\ref{fig:setup}). A stand-alone BB84 receiver could measure on arrival. Here, the wait is part of the problem, imposed by the surrounding network, and we ask what memory such a node needs. Our question is how much residual phase error a node can accumulate during an imposed wait and still exceed a prescribed key rate over the nominal link. For this purpose, the phenomenological residual-time rule is replaced by the exact dephasing of an Ornstein--Uhlenbeck (OU) process, and the proxy by vacuum-plus-weak-decoy estimation.

When DD changes only the memory phase error, the raw decoy-state bound on the single-photon error rate is an affine function of that error, with coefficients independent of the control. We use this property to invert the asymptotic rate functional. Maximized over the source intensities, the inversion gives a phase-error budget, the upper boundary of residual memory errors compatible with exceeding the target rate. The budget depends on the channel, the source domain and the target, and a candidate sequence is judged by comparing its residual error with it. This comparison sorts each operating point into one of four cases, ranging from DD being unnecessary to a target that no phase protection can reach. At 140~km, with $\rho_{\min}=0.002$ and a target of ten bits per million emitted gates, for instance, the budget is $P_{\mathrm{crit}}\approx0.2362\%$, and the target is exceeded only for residual phase errors below it. Memories with equal free-evolution coherence but different noise correlation times can require different sequences to meet this budget.

We also examine source constraints and the statistics available for parameter estimation, and we test the sensitivity of the budget to memory loss and to independent pulse-induced phase errors. Finally, we feed two controlled inputs to the same estimator, a yield profile inspired by photon-number-splitting (PNS) attacks and an effective intercept-resend mixture, to separate the role of decoy-state estimation from that of the memory.

The nominal results assume ideal instantaneous pulses, unit memory efficiency, stationary Gaussian OU noise and independent effective rounds, and the reported rates are predictions of an asymptotic lower bound. Within these assumptions, the phase-error budget provides a quantitative criterion for specifying memory requirements and selecting sufficient control, while distinguishing limitations of the memory from other constraints of the link.

Section~\ref{sec:related} reviews related work. Section~\ref{sec:theory} develops the theory, Sec.~\ref{sec:methodology} describes the numerical procedures and Sec.~\ref{sec:results} presents the results, which Sec.~\ref{sec:discussion} discusses in relation to memory characterization and security.

\section{Related work}
\label{sec:related}

Hahn echo and the Carr--Purcell--Meiboom--Gill (CPMG) sequence suppress slowly varying dephasing by reversing the sign of the accumulated phase~\cite{hahn1950,carr1954,meiboom1958,viola1999}, and the filter-function formalism relates their performance to the noise spectrum and the pulse timing~\cite{cywinski2008,biercuk2011,alvarez2011,bylander2011}. Analytical and experimental studies have also examined dynamical decoupling under Ornstein--Uhlenbeck noise, including sequences with CPMG pulse timing~\cite{wang2012dd}. Our OU calculation applies these results to a noise model whose correlation time can be varied continuously between the quasi-static and the white-noise limits.

Decoy-state estimation bounds the photon-number contributions of a weak coherent source from observations at several intensities~\cite{hwang2003,lo2005,ma2005practical,wang2005}. Security with imperfect devices and finite data needs further assumptions and analysis~\cite{gllp2004,lim2014}, and the choice of decoy intensities has itself been optimized~\cite{attema2021}. Ma \emph{et al.}~\cite{ma2005practical} derived the asymptotic bounds used here and showed that the weak decoy should be close to vacuum. Since the optimal intensities depend on the memory error, we compare protected and unprotected memories after optimizing both over the same optical domain.

Coherence requirements for memory-assisted QKD were derived for measurement-device-independent architectures~\cite{abruzzo2014memory,panayi2014}, also with finite-key effects~\cite{curras2020finitekey}. Li \emph{et al.}~\cite{li2021memory} considered heralded memories in decoy-state BB84, and DD was used in memory-enhanced communication experiments~\cite{bhaskar2020,langenfeld2021}. Hardware requirements for target key rates were studied for repeater architectures~\cite{kamin2023}. A closely related inverse-design study is the work of Ferreira da Silva \emph{et al.}~\cite{ferreiradasilva2024}, who determined hardware requirements, including memory coherence, for prescribed key rates in a repeater chain. Our setting is narrower. The target is a rate per emitted gate of a single effective BB84 receiver, and the control variable is a local DD sequence acting on a memory with temporally correlated noise. What we add is an explicit residual phase-error threshold, optimized over decoy intensities for a prescribed rate, combined with a time-resolved memory response to decide which control is enough.

The circuit-level baseline is that of Villanueva and Montenegro~\cite{villanueva2026intercon}, computed with the stabilizer simulator Stim~\cite{gidney2021}. All results of the present work are evaluated from analytical gate probabilities and from count-level sampling.

\section{Theoretical framework}
\label{sec:theory}

The theory has four parts. Section~\ref{sec:baseline} fixes the setup, the notation and an honest-channel baseline. Sections~\ref{sec:temporal} and~\ref{sec:decoy} each remove one simplification of that baseline: Sec.~\ref{sec:temporal} gives the memory noise a finite correlation time, and Sec.~\ref{sec:decoy} replaces the single QBER by decoy-state bounds on the single-photon contribution. Section~\ref{sec:combined} combines the two.

\subsection{System model and honest-channel baseline}
\label{sec:baseline}

\subsubsection{Setup and error stages}
\label{sec:setup}

\begin{figure*}[tp]
\centering
\includegraphics[width=0.9\textwidth]{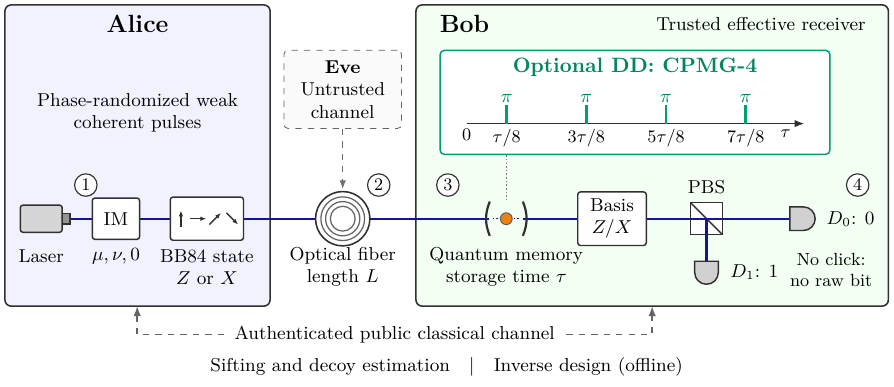}
\caption{Effective receiver model of decoy-state BB84 with an imposed storage interval at Bob's receiver. Alice selects intensity and basis, the optical channel introduces attenuation and depolarization, and the stored state is optionally protected by DD before detection (illustrated with four ideal $\pi$ pulses at $t_j=(j-1/2)\tau/4$). For each gate, Bob records either no click or a click carrying a bit value. Classical processing includes decoy-state estimation and inverse control selection. Eve marks the untrusted part of the link; except for the stress tests of Appendix~\ref{app:eve}, all calculations assume an honest channel.}
\label{fig:setup}
\end{figure*}

Figure~\ref{fig:setup} shows the simulated link. The memory sits between the fiber and the measurement because the receiving node holds the qubit for a fixed time before measuring it. A photon emitted by Alice can be affected at the four stages listed in Table~\ref{tab:stages}. Multiphoton emissions from the source \stage{1} flip no bit by themselves, but they are relevant for security (Sec.~\ref{sec:decoy}). The channel \stage{2} removes photons and disturbs the polarization, and the memory \stage{3} adds phase errors while the qubit waits (Secs.~\ref{sec:memory_baseline} and~\ref{sec:temporal}). Clicks caused only by detector background \stage{4} give outcomes uncorrelated with Alice's bit. The rest of this part describes each stage and how its error reaches the QBER.

The model of Fig.~\ref{fig:setup} is an effective description of the receiver. The trusted boundary lies at Bob's input, and the channel up to that point may be controlled by an adversary. Writing into and reading out of the memory are treated as ideal, so the memory acts only during the storage interval $\tau$, as a phase channel on the stored qubit. We call each time slot in which Alice emits one pulse (possibly empty) and Bob stores whatever arrives an emitted gate. No heralding signal is generated or used, so the receiver waits for the full interval in every gate, whether or not a photon has arrived, and all rates are reported per emitted gate. Converting them into bits per second requires the cycle time of the memory. For $N_{\mathrm{mux}}$ memory modes that can be used in parallel, the gate rate is bounded by
\begin{equation}
f_{\mathrm{eff}}\le\frac{N_{\mathrm{mux}}}{\tau+t_w+t_r+t_{\mathrm{reset}}},\qquad
R_{\mathrm{bits/s}}=R_L^{\mathrm{gate}}\,f_{\mathrm{eff}},
\label{eq:cadence}
\end{equation}
where $t_w$, $t_r$, and $t_{\mathrm{reset}}$ are the write, read, and reset times and $R_L^{\mathrm{gate}}$ is the secret key per emitted gate of Sec.~\ref{sec:decoy}. For an ideal serial architecture in which every emitted gate occupies one memory for the full storage interval, with no overlap and instantaneous write, read, and reset, $f_{\mathrm{eff}}\le1/\tau=100$~kHz, so a rate of ten bits per million gates corresponds to at most about one bit per second. Equation~\eqref{eq:cadence} is thus only a resource estimate, which multiplexing raises and finite operation times lower.

\begin{table*}[t]
\caption{Error stages of the setup in Fig.~\ref{fig:setup}.}
\label{tab:stages}
\begin{ruledtabular}
\begin{tabular}{lllll}
Stage & Physical effect & Model and parameter
& Bits affected & Addressed in \\
\colrule
\stage{1} Source
& Multiphoton pulses
& Poisson, mean $a$
& None (security)
& Decoy states, Sec.~\ref{sec:decoy} \\

\stage{2} Channel
& Loss
& $\eta_{\mathrm{att}}(L)=10^{-\alpha L/10}$
& None (fewer clicks)
& -- \\

\stage{2} Channel
& Polarization disturbance
& Depolarizing, $\pdepol(L)$
& $Z$ and $X$
& -- \\

\stage{3} Memory
& Dephasing
& Pauli-$Z$, $p_Z$
& $X$ only
& DD and $\tau_c$, Sec.~\ref{sec:temporal} \\

\stage{4} Detector
& Dark counts
& Bernoulli, $\pdark$
& $Z$, $X$ (random bit)
& -- \\
\end{tabular}
\end{ruledtabular}
\end{table*}

\subsubsection{BB84 encoding, Pauli operators, and the role of phase errors}

BB84 encodes a classical bit $k\in\{0,1\}$ in one of two mutually unbiased bases, the computational basis $\{\ket{0},\ket{1}\}$ and the Hadamard basis
\begin{equation}
\left|\pm\right\rangle=\frac{\left|0\right\rangle\pm\left|1\right\rangle}{\sqrt{2}}.
\label{eq:xstates}
\end{equation}

The Hadamard gate $\mathsf{H}$ maps $\ket{0}$ and $\ket{1}$ to $\ket{+}$ and $\ket{-}$, respectively. Alice chooses a bit and a basis uniformly at random, Bob independently chooses a measurement basis, and the two keep only the rounds in which the bases agree (sifting). The quantum bit error rate is the fraction of sifted bits on which Alice and Bob disagree, $\qber=N_{\mathrm{err}}/N_{\mathrm{sift}}$. We model an honest noisy channel: the QBER of Part A (Eq.~\eqref{eq:qber_analytic}) is the error rate Alice and Bob would observe before attributing any part of it to an eavesdropper.

In the density-matrix description, needed to describe noisy (mixed) states, the populations $\rho_{00},\rho_{11}$ sit on the diagonal and the coherences $\rho_{01}=\rho_{10}^*$ off the diagonal. The Hadamard-basis states differ only in the sign of the coherence, $\rho_{01}=\pm\tfrac12$ for $\ket{\pm}$. A Pauli-$Z$ operation therefore leaves a computational-basis bit unchanged but flips a Hadamard-basis bit,
\begin{equation}
\begin{gathered}
Z\left|0\right\rangle=\left|0\right\rangle,\\
Z\left|1\right\rangle=-\left|1\right\rangle,\\
Z\left|\pm\right\rangle=\left|\mp\right\rangle.
\end{gathered}
\label{eq:z_flips_x_basis}
\end{equation}

Memory dephasing therefore causes bit errors only in the $X$ basis. In the baseline of this section it enters the QBER averaged over both bases. In the decoy-state analysis of Sec.~\ref{sec:decoy}, where the key is formed from $Z$-basis signal detections, it enters only through the $X$-basis data that bound the single-photon phase error.

Table~\ref{tab:pauli} collects the single-qubit Pauli operators used throughout. Each acts on a state by multiplication, e.g., $X\ket{0}=\ket{1}$, and on a density matrix by conjugation, $\rho\mapsto P\rho P$. An error ``flips'' a sifted bit when it maps one state of the measurement basis onto the other.

\begin{table}[tbp]
\caption{Pauli operators and their action on the BB84 basis
states, up to a global phase.}
\label{tab:pauli}
\renewcommand{\arraystretch}{1.2}
\begin{ruledtabular}
\begin{tabular}{cccccc}
Op. & Matrix & $\ket{0},\ket{1}$ & $\ket{+},\ket{-}$
& $Z$ flip & $X$ flip \\
\colrule

$I$
& $\left(\begin{smallmatrix}1&0\\0&1\end{smallmatrix}\right)$
& $\ket{0},\ket{1}$
& $\ket{+},\ket{-}$
& No & No \\

$X$
& $\left(\begin{smallmatrix}0&1\\1&0\end{smallmatrix}\right)$
& $\ket{1},\ket{0}$
& $\ket{+},\ket{-}$
& Yes & No \\

$Y$
& $\left(\begin{smallmatrix}0&-i\\i&0\end{smallmatrix}\right)$
& $\ket{1},\ket{0}$
& $\ket{-},\ket{+}$
& Yes & Yes \\

$Z$
& $\left(\begin{smallmatrix}1&0\\0&-1\end{smallmatrix}\right)$
& $\ket{0},\ket{1}$
& $\ket{-},\ket{+}$
& No & Yes \\
\end{tabular}
\end{ruledtabular}
\end{table}

\subsubsection{Pauli channels}

We model fiber depolarization and memory dephasing using Pauli channels. The phase-flip channel
\begin{equation}
\mathcal{E}_Z(\rho)=(1-p_Z)\rho+p_Z Z\rho Z
\label{eq:z_channel}
\end{equation}
keeps the populations and, since $Z\rho Z$ flips the sign of the off-diagonal elements, contracts the coherence as
\begin{equation}
\rho_{01}\mapsto(1-2p_Z)\,\rho_{01}.
\label{eq:z_channel_contraction}
\end{equation}

Polarization disturbance in the fiber is modeled by the depolarizing channel
\begin{equation}
\mathcal{E}_{\mathrm{dep}}(\rho)=(1-p)\rho+\frac{p}{3}\left(X\rho X+Y\rho Y+Z\rho Z\right),
\label{eq:depol_channel}
\end{equation}
which shrinks all three Bloch-vector components by the same factor $1-\tfrac43p$. Because $X$ and $Y$ flip a $Z$-basis bit while $Y$ and $Z$ flip an $X$-basis bit, the depolarizing channel flips a sifted bit with probability $\tfrac23p$ in either basis.

\subsubsection{Source: weak coherent states (\stage{1})}

We take the reference link parameters from Villanueva and Montenegro~\cite{villanueva2026intercon}. Alice's source is an attenuated laser whose global phase is randomized (Sec.~\ref{sec:decoy}). For intensity $a$, phase averaging leaves a classical mixture of photon numbers with the Poisson weights
\begin{equation}
P_a(n)=\frac{a^ne^{-a}}{n!}.
\label{eq:poisson}
\end{equation}
The baseline signal intensity is $a=\mu=0.1$, so most gates are empty and a small fraction carry two or more photons. Such emissions flip no bit on the honest channel, but each carries more than one copy of the encoded state, which an adversary could exploit~\cite{wang2005,scarani2009}. The decoy analysis of Sec.~\ref{sec:decoy} gives them no privacy credit, and Appendix~\ref{app:eve} tests a PNS-inspired yield profile separately.

\subsubsection{Channel: attenuation and depolarization (\stage{2})}

Fiber loss and detector efficiency are combined into one survival probability per photon. With attenuation coefficient $\alpha$ in dB/km and detector efficiency $\eta_d$,
\begin{equation}
\eta_{\mathrm{att}}(L)=10^{-\alpha L/10},
\label{eq:attenuation}
\end{equation}
\begin{equation}
{p_{\mathrm{surv}}}(L)=\eta_d\eta_{\mathrm{att}}(L).
\label{eq:survival}
\end{equation}
Because each photon survives independently, the surviving photon number is again Poissonian, with mean $a\psurv$ (Appendix~\ref{app:honest}). A genuine detection occurs unless that thinned distribution is empty, so for the signal
\begin{equation}
{p_{\mathrm{sig}}}(L)=1-e^{-\mu{p_{\mathrm{surv}}}(L)}.
\label{eq:signal_detection_wcs}
\end{equation}
The values $\alpha=0.2$~dB/km and $\eta_d=0.85$ are the benchmark of Ref.~\cite{villanueva2026intercon}. Together with the background and depolarization parameters below, they define a common operating point at which the memory controls are compared, although this combination of values need not correspond to any single demonstrated setup. Loss removes events and leaves the bit of a surviving photon intact, so it affects errors only through the relative weight of background clicks, which grows with distance.

Polarization disturbance is described by the depolarizing channel of Eq.~\eqref{eq:depol_channel}, with a probability that grows linearly with length up to a cap,
\begin{equation}
{p_{\mathrm{depol}}}(L)=\min\left[p_0\left(1+\frac{L}{L_{\mathrm{ref}}}\right),0.5\right],
\label{eq:pdepol}
\end{equation}
with $p_0=0.005$ and $L_{\mathrm{ref}}=10$~km. This linear law is a phenomenological choice. It provides a controlled, distance-dependent channel error without modeling polarization-mode dispersion or active polarization tracking, which keeps the analysis focused on the memory. Since the channel acts on all three Pauli axes, it flips a sifted bit with the same probability $q=\tfrac23\pdepol$ in both bases, and DD leaves it unchanged. Its contribution to the error rate, together with the distance-dependent weight of background clicks, is given by Eq.~\eqref{eq:qber_analytic}.

\subsubsection{Memory: fixed dephasing (\stage{3})}
\label{sec:memory_baseline}

A stationary qubit stored in a quantum memory loses phase coherence during idle time. We model this as exponential $T_{2,\mathrm{ref}}$ dephasing,
\begin{equation}
{p_{\mathrm{deph}}}(\tau)=\frac{1}{2}\left(1-e^{-\tau/T_{2,\mathrm{ref}}}\right),
\label{eq:pdeph}
\end{equation}
which is the probability that the memory applies a Pauli-$Z$ error during the storage interval. Unless stated otherwise, $\tau=10~\mu$s and $T_{2,\mathrm{ref}}=100~\mu$s, so that $\tau/T_{2,\mathrm{ref}}=0.1$ and
\begin{equation}
{p_{\mathrm{deph}}}\approx 4.76\%.
\label{eq:pdeph_value}
\end{equation}
The parameter $T_{2,\mathrm{ref}}$ only calibrates the free-evolution error at this storage time. The actual coherence time of the OU memory of Sec.~\ref{sec:temporal} is in general different (Sec.~\ref{sec:calibration}).

This term describes phase-flip noise in the memory node only. Phase drifts in the fiber and errors in state preparation are not part of it. We keep the two apart because DD acts on the memory alone and leaves photon attenuation, fiber depolarization and detector background untouched. Throughout this work DD therefore enters only through the memory error. It lowers the part of the QBER caused by memory dephasing, while the fiber and detector contributions, and with them the decoy-state gains of Sec.~\ref{sec:combined}, stay the same.

\subsubsection{Detector: dark counts (\stage{4})}
\label{sec:dark_counts}

Clicks not caused by a signal photon (dark counts and other detector background) are represented by one effective probability per gate, $\pdark=10^{-5}$, independent of the optical input, so vacuum gates can also click. This value is a benchmark parameter shared by all compared configurations. When a gate contains both a genuine detection and a background click, our model keeps the genuine outcome (signal priority). A background click alone carries a uniformly random bit and occurs with probability $(1-\psig)\pdark$. Its share of the error rate is
\begin{equation}
{\mathrm{QBER}}_{\mathrm{dark}}(L)=
\frac{0.5(1-{p_{\mathrm{sig}}}(L)){p_{\mathrm{dark}}}}
{{p_{\mathrm{sig}}}(L)+(1-{p_{\mathrm{sig}}}(L)){p_{\mathrm{dark}}}}.
\label{eq:qber_dark_floor}
\end{equation}

The factor $\tfrac12$ is the error probability of the random bit. The weak-coherent detection probability $\psig$ appears in place of the single-photon survival $\psurv$ because the relevant event is whether the gate produced any genuine detection.

The decoy-state analysis does not simulate individual gates. For each intensity and matching basis it computes, from the rules above, the probability of a click and of a wrong click, and the count-level simulations of Sec.~\ref{sec:experiments} sample aggregated counts from these probabilities. For a receiver with two detectors, signal priority is an optimistic simplification: a detector-resolved model would have to assign double clicks explicitly, and the security proof would have to cover that assignment (Sec.~\ref{sec:limitations}).

\subsubsection{QBER and asymptotic secret fraction}
\label{sec:key_rate}

The expected QBER follows from the four stages above, as derived in Appendix~\ref{app:honest}. Let $\psig$ be the probability that an emitted gate yields a signal detection, $d=(1-\psig)\pdark$ the probability of a dark-only click, and $q=\tfrac23\pdepol$ the fiber flip probability. A sifted signal bit in the $Z$ basis is flipped only by the fiber, $e_Z=q$. In the $X$ basis it is flipped by the fiber or by memory dephasing, and is wrong when exactly one of the two occurs, $e_X=q+p_Z(1-2q)$. A dark-only click carries a random bit, wrong with probability $\frac12$. With uniform independent basis choices, the two bases coincide with probability $\frac12$ ($\frac14$ for each basis), and a gate yields a sifted bit only if it also produces a click, which happens with probability $\psig+d$. Thus,
\begin{equation}
{\mathrm{QBER}}=\frac{{p_{\mathrm{sig}}}\left[q+\frac12p_Z(1-2q)\right]+\frac12 d}{{p_{\mathrm{sig}}}+d}.
\label{eq:qber_analytic}
\end{equation}

Distance enters only through $\psig$, $d$ and $q$, whereas the memory, the DD sequence and $\tau_c$ enter only through $p_Z$ [Eq.~\eqref{eq:pz_chi}]. As the distance grows, fiber depolarization increases (until the cap of Eq.~\eqref{eq:pdepol} is reached) and random background clicks gain weight as $\psig$ decays. The memory phase-flip probability itself is independent of distance, but its contribution to the observed QBER is not.

For uniform inputs and a binary symmetric error channel with error rate $e$, asymptotic one-way error correction discloses $\hbin(e)$ bits per sifted bit. For other error models, $\hbin(e)$ is the reconciliation cost we assume. Here
\begin{equation}
{h_2}(q)=-q\log_2q-(1-q)\log_2(1-q)
\label{eq:hbin}
\end{equation}
is the binary entropy~\cite{shannon1948,nielsen2010}, and privacy amplification must remove a further $\hbin(e_{\mathrm{ph}})$ bits to eliminate the information available to an adversary, where $e_{\mathrm{ph}}$ is the phase-error rate. For an ideal single-photon BB84 model with the relevant complementary-basis assumptions, using the overall QBER for both rates gives the Shor--Preskill-type benchmark per sifted bit~\cite{shor2000},
\begin{equation}
{r_{\infty}}=\max\left\{0,1-2{h_2}({\mathrm{QBER}})\right\},
\label{eq:rinf}
\end{equation}
which first vanishes at $\qber\approx11\%$ on the relevant branch $0\le\qber\le1/2$. Because only the $X$ basis suffers memory dephasing, $e_Z\neq e_X$ in our model. Since $\hbin$ is concave, the observed basis errors $E_Z$ and $E_X$ satisfy $\hbin(E_Z)+\hbin(E_X)\leq2\hbin(\qber)$, where $\qber=(E_Z+E_X)/2$, so Eq.~\eqref{eq:rinf} is conservative with respect to the basis-resolved ideal single-photon expression. For a weak coherent source, however, $\rinf$ carries no security guarantee. It is a normalized secret fraction, and a physical key rate would also involve the repetition rate, the detection and sifting probabilities, the reconciliation efficiency, finite-key corrections, authentication and, above all, the decoy-state analysis of Sec.~\ref{sec:decoy}.

\subsubsection{Two assumptions of the baseline}
\label{sec:assumptions}

The baseline rests on two simplifying assumptions that the rest of this work removes. First, the memory error $p_Z$ in stage \stage{3} is a single number fixed by $T_{2,\mathrm{ref}}$, so the model is silent about how the noise evolves in time during the storage interval, which is exactly what determines whether DD pulses can help. Section~\ref{sec:temporal} replaces this number with a function of the noise correlation time. Second, every detection is treated alike: Eq.~\eqref{eq:rinf} computes the secret fraction from a single QBER, as if each detection came from a single photon on an honest channel. With a weak-coherent source \stage{1} and an eavesdropper on the channel \stage{2}, this is no longer justified, and Sec.~\ref{sec:decoy} introduces decoy states to bound the single-photon contribution.

\subsection{Temporal correlations in the memory}
\label{sec:temporal}

Here the frequency noise acting on the stored qubit acquires a finite correlation time $\tau_c$, and the fixed memory error of Sec.~\ref{sec:memory_baseline} becomes a derived quantity. In place of the phenomenological residual-time rule of Ref.~\cite{villanueva2026intercon}, we compute the stored phase by integrating the fluctuating detuning with a sign that alternates at the pulse times of Eq.~\eqref{eq:cpmg_times}~\cite{hahn1950,carr1954,meiboom1958,viola1999,souza2011}, and obtain $p_Z$ for free evolution, Hahn echo and CPMG. Pulses are ideal and instantaneous, so the phase choices that protect CPMG against pulse errors in experiments~\cite{meiboom1958} play no role. Appendix~\ref{app:ou} gives the full derivation.

\subsubsection{Phase accumulation under pulse control}
\label{sec:memory_phase}

While a qubit is stored for an idle time $\tau$, fluctuations of its environment (nuclear or electronic spin baths, charge fluctuators, stray fields) shift its energy splitting by $\hbar\beta(t)$. In the frame rotating with the ideal splitting,
\begin{equation}
\hat{H}(t)=\frac{\hbar}{2}\,\beta(t)\,Z,
\label{eq:hamiltonian}
\end{equation}
where $\beta(t)$ is a zero-mean random frequency shift. Since $\hat{H}(t)$ commutes with itself at all times, free evolution is $U=e^{-i\phi Z/2}$ with accumulated phase $\phi=\int_0^\tau\beta(t)\,dt$, which leaves the populations unchanged and rotates the coherence, $\rho_{01}\mapsto e^{-i\phi}\rho_{01}$.

A $\pi$ pulse about the $x$ axis is represented by $X$ up to a global phase. From $XZX=-Z$ it follows that $e^{-i\theta Z/2}X=X\,e^{+i\theta Z/2}$: moving a pulse past a period of free evolution reverses the sign of the phase acquired during that period. For a Hahn echo (one pulse at $\tau/2$) this gives $U_{\mathrm{Hahn}}=X\,e^{-i(\phi_1-\phi_2)Z/2}$, where $\phi_{1,2}$ are the phases acquired in the two halves, and each further pulse flips the sign of all later contributions. For a sequence of $m$ pulses the net phase is therefore
\begin{equation}
\phi_m=\int_0^\tau y_m(t)\,\beta(t)\,dt,
\label{eq:phi_toggling}
\end{equation}
where the toggling function $y_m(t)=\pm1$ changes sign at every pulse (the residual $X$ for odd $m$ is a known relabeling, not an error). We use the CPMG timing
\begin{equation}
t_j=\left(j-\tfrac12\right)\frac{\tau}{m},\qquad j=1,\dots,m,
\label{eq:cpmg_times}
\end{equation}
so that pulses are separated by $\Delta=\tau/m$ and the two end segments last $\Delta/2$. Hahn echo is the case $m=1$, and free evolution ($m=0$, $y_0\equiv1$) is denoted ``No DD''. For the balanced pulsed sequences ($m\geq1$), $\int_0^\tau y_m\,dt=0$, so a strictly static shift is cancelled exactly. For free evolution the integral equals $\tau$.

\subsubsection{Gaussian averaging and the dephasing exponent}

\label{sec:gaussian_averaging}

Each storage event samples a different realization of $\beta(t)$, and the observed state is the average over realizations, $\bar\rho_{01}=\langle e^{-i\phi_m}\rangle\rho_{01}$. For a Gaussian process $\beta(t)$, the weighted integral \eqref{eq:phi_toggling} is a zero-mean Gaussian variable, and completing the square in its characteristic function gives $\langle e^{-i\phi_m}\rangle=e^{-\mathrm{Var}(\phi_m)/2}$. We therefore define the dephasing exponent
\begin{equation}
\begin{gathered}
\chi_m\equiv\tfrac12\mathrm{Var}(\phi_m),\\
\bar\rho_{01}=e^{-\chi_m}\rho_{01}.
\end{gathered}
\label{eq:chi_def}
\end{equation}

Writing $\mathrm{Var}(\phi_m)=\langle\phi_m^2\rangle$ as the product of two copies of \eqref{eq:phi_toggling} and moving the average inside the integrals,
\begin{equation}
\chi_m=\frac12\int_0^\tau\!\!\int_0^\tau y_m(t)\,y_m(t')\,C(t-t')\,dt\,dt',
\label{eq:chi_double}
\end{equation}
where $C(t-t')=\langle\beta(t)\beta(t')\rangle$ is the autocorrelation of the noise (stationary, so it depends only on the time difference). Equation~\eqref{eq:chi_double} separates control and environment: $y_m$ is set by the pulses and $C$ by the memory. When an odd number of pulses lies between $t$ and $t'$, $y_m(t)y_m(t')=-1$, and a positive correlation $C(t-t')>0$ across the pulse then subtracts from the variance.

Equating the Gaussian contraction \eqref{eq:chi_def} with the Pauli contraction \eqref{eq:z_channel_contraction} gives the effective phase-flip probability used in the combined model,
\begin{equation}
p_Z^{(m)}=\frac12\left(1-e^{-\chi_m}\right).
\label{eq:pz_chi}
\end{equation}

The mapping is exact for the ensemble-averaged coherence under commuting Gaussian phase noise, whereas non-Pauli and coherent error processes would need a separate treatment. The order of the two steps is important. Independently sampled $Z$ errors carry no correlation for a pulse to cancel, so DD cannot be simulated by inserting $X$ gates between such errors in a circuit simulator such as Stim. Refocusing must instead be evaluated in $\chi_m$, on the continuous phase, before the noise is discretized into a Pauli channel.

\subsubsection{Ornstein--Uhlenbeck noise}
\label{sec:ou_noise}

To introduce a tunable environmental correlation time we model $\beta(t)$ as an Ornstein--Uhlenbeck (OU) process~\cite{uhlenbeck1930},
\begin{equation}
d\beta=-\frac{\beta}{\tau_c}\,dt+\sigma_\beta\sqrt{\frac{2}{\tau_c}}\,dW,
\label{eq:ou_sde}
\end{equation}
where $dW$ is a Wiener increment, $\sigma_\beta$ is the noise amplitude (stationary standard deviation of $\beta$), and $\tau_c$ is the correlation time over which the environment rearranges. Its autocorrelation and power spectrum are
\begin{equation}
C(\Delta t)=\sigma_\beta^2\,e^{-|\Delta t|/\tau_c},\qquad
S_\beta(\omega)=\frac{2\sigma_\beta^2\tau_c}{1+\omega^2\tau_c^2}.
\label{eq:ou_corr}
\end{equation}

Here $S_\beta$ is the two-sided spectrum in angular frequency. It is approximately flat for $\omega\tau_c\ll1$, has fallen to half its zero-frequency value at the corner $\omega_c=1/\tau_c$, and decays as $\omega^{-2}$ above it. The two regimes of the previous literature are the limits of this single model: $\tau_c\gg\tau$ is quasi-static (the shift is effectively frozen during storage) and $\tau_c\ll\tau$ approaches independent phase increments. The white-noise limit with nonzero integrated strength requires fixed $\sigma_\beta^2\tau_c$, because at fixed amplitude the integrated strength tends to zero.

In the frequency domain, Eq.~\eqref{eq:chi_double} reads $\chi_m=\frac{1}{2\pi}\int_0^\infty S_\beta(\omega)F_m(\omega)\,d\omega$, with the filter function $F_m(\omega)=|\int_0^\tau y_m(t)e^{i\omega t}dt|^2$ \cite{cywinski2008,biercuk2011}. Every balanced pulsed sequence has $F_m(0)=0$ and thus suppresses the low-frequency part of the noise. How well a sequence works depends on the overlap between $S_\beta$ and $F_m$: for OU noise, refocusing generally improves as the pulse spacing becomes short compared with the correlation time.

\subsubsection{Exact dephasing for Hahn echo and CPMG}
\label{sec:exact_chi}

Because $y_m$ is piecewise constant, the pulses split $[0,\tau]$ into $M_{\mathrm{seg}}=m+1$ segments $I_i$ of length $d_i$ and sign $s_i=(-1)^{i-1}$. With $B_i=\int_{I_i}\beta\,dt$ the phase acquired in segment $i$, $\phi_m=\sum_i s_iB_i$ and
\begin{equation}
\begin{gathered}
\chi_m=\frac{\sigma_\beta^2}{2}\sum_{i,j=1}^{M_{\mathrm{seg}}}s_is_j\,J_{ij},\\
\mathrm{Cov}(B_i,B_j)=\sigma_\beta^2J_{ij}.
\end{gathered}
\label{eq:chi_segments}
\end{equation}

The normalized covariances $J_{ij}$ (units of s$^2$) depend only on the shape of the correlation. For the correlation \eqref{eq:ou_corr}, with $\delta_i=d_i/\tau_c$ and $g_{ij}$ the gap between the end of segment $i$ and the start of segment $j$ for $i<j$, extended by symmetry to $i>j$,
\begin{equation}
\begin{aligned}
J_{ii}&=2\tau_c^2\left(\delta_i-1+e^{-\delta_i}\right),\\
J_{ij}&=\tau_c^2\left(1-e^{-\delta_i}\right)\left(1-e^{-\delta_j}\right)e^{-g_{ij}/\tau_c}\quad(i\neq j).
\end{aligned}
\label{eq:J_entries}
\end{equation}

The diagonal entries are the variance of a single segment, and the off-diagonal entries are the correlations between segments, which enter with the sign $s_is_j$ imposed by the pulses. Writing $\chi_m=\sigma_\beta^2\tau_c^2\,\Phi_m(u)$ with $x=\tau_c/\tau$ and $u=1/x=\tau/\tau_c$, Eqs.~\eqref{eq:chi_segments}--\eqref{eq:J_entries} give, for No DD, Hahn echo, CPMG-2, and CPMG-4, respectively,
\begin{align}
\Phi_0(u)&=u-1+e^{-u}, \label{eq:phi0}\\
\Phi_1(u)&=u-3+4e^{-u/2}-e^{-u}, \label{eq:phi1}\\
\Phi_2(u)&=u-5+4x_4+4x_4^2-4x_4^3+x_4^4, \label{eq:phi2}\\
\Phi_4(u)&=u-9+4x_8+12x_8^2-4x_8^3-8x_8^4 \nonumber\\
&\quad+4x_8^5+4x_8^6-4x_8^7+x_8^8, \label{eq:phi4}
\end{align}
with $x_4\equiv e^{-u/4}$ and $x_8\equiv e^{-u/8}$. Appendix~\ref{app:ou} derives the covariance entries and the four closed forms. For Hahn echo, for example, $\Phi_1=\tfrac12[J_{11}+J_{22}-2J_{12}]/\tau_c^2$: the term $-2J_{12}$ is the correlation between the two halves with its sign reversed by the pulse.

These expressions contain both limiting regimes exactly. For $\tau_c\to0$ every $\Phi_m/u\to1$, so all sequences give the same dephasing as free evolution: in the Markovian limit pulse signs cannot reduce the accumulated phase variance, since $\mathrm{Var}(\sum_j y_j\Delta\phi_j)=\sum_j\mathrm{Var}(\Delta\phi_j)$ for independent increments and $y_j^2=1$. For $\tau_c\to\infty$, $\Phi_0\simeq u^2/2$ whereas $\Phi_{m\geq1}=O(u^3)$ (e.g., $\Phi_1\simeq u^3/12$), so the ratio $\Phi_m/\Phi_0\to0$ and in the ideal quasi-static limit the residual dephasing tends to zero for the balanced sequences considered.

\subsubsection{Calibration of the noise amplitude}
\label{sec:calibration}

The OU memory has two parameters, $\sigma_\beta$ and $\tau_c$, and a single coherence time cannot fix both. For free evolution, Eq.~\eqref{eq:phi0} gives the coherence
\begin{equation}
W_0(t)=\exp\!\left[-\sigma_\beta^2\tau_c^2\,\Phi_0(t/\tau_c)\right],
\label{eq:W0}
\end{equation}
which decays as a Gaussian, $\Phi_0(u)\simeq u^2/2$, for $t\ll\tau_c$ and exponentially, $\Phi_0(u)\simeq u-1$, for $t\gg\tau_c$. A comparison between memories therefore requires an explicit choice of what is held fixed. We use two calibrations and never mix them in one curve.

\emph{(i) Fixed free-evolution error at the storage time.} To compare sequences at fixed memory quality, we fix the free-evolution exponent at $t=\tau$ to the value of the baseline, $\chi_0(\tau)=\chi_{\mathrm{ref}}=\tau/T_{2,\mathrm{ref}}$, which corresponds to $p_Z=\frac12(1-e^{-\tau/T_{2,\mathrm{ref}}})$ without DD. This sets $\sigma_\beta^2\tau_c^2\Phi_0(\tau/\tau_c)=\tau/T_{2,\mathrm{ref}}$ and yields
\begin{equation}
\chi_m(\tau_c)=\frac{\tau}{T_{2,\mathrm{ref}}}\,\frac{\Phi_m(\tau/\tau_c)}{\Phi_0(\tau/\tau_c)},
\label{eq:chi_calibrated}
\end{equation}
and, from Eq.~\eqref{eq:pz_chi},
\begin{equation}
p_Z^{(m)}(\tau_c)=\frac12\left[1-\exp\!\left(-\frac{\tau}{T_{2,\mathrm{ref}}}\frac{\Phi_m(\tau/\tau_c)}{\Phi_0(\tau/\tau_c)}\right)\right].
\label{eq:pz_explicit}
\end{equation}

Here $T_{2,\mathrm{ref}}=100~\mu$s is only a calibration parameter that fixes $\chi_{\mathrm{ref}}=0.1$. The measured Ramsey (free-induction) time of the memory is a different quantity. It is defined by $W_0(T_{2,\mathrm{free}})=1/e$ and follows from
\begin{equation}
\Phi_0\!\left(\frac{T_{2,\mathrm{free}}}{\tau_c}\right)=\frac{T_{2,\mathrm{ref}}}{\tau}\,\Phi_0\!\left(\frac{\tau}{\tau_c}\right),
\label{eq:T2free}
\end{equation}
and depends on $\tau_c$. It approaches $T_{2,\mathrm{ref}}$ only in the Markovian limit (99.1~$\mu$s at $\tau_c=0.01\,\tau$), equals 46.7~$\mu$s at $\tau_c=\tau$, and tends to $\sqrt{\tau\,T_{2,\mathrm{ref}}}=31.6~\mu$s in the quasi-static limit. Calibration (i) therefore holds the unprotected error at the storage time fixed, and the memories compared in this way have different Ramsey times.

Two memories with the same unprotected coherence at the storage time can respond very differently to DD, and what distinguishes them is the ratio $\tau_c/\tau$. With $\tau/T_{2,\mathrm{ref}}=0.1$, Eq.~\eqref{eq:pz_explicit} gives $p_Z=4.76\%$ without DD for every $\tau_c$, while at $\tau_c=\tau$ it gives 0.785\%, 0.268\%, and 0.070\% for Hahn echo, CPMG-2, and CPMG-4.

\emph{(ii) Fixed noise amplitude.} Holding $\sigma_\beta$ fixed instead compares environments of the same RMS amplitude and different correlation times. We take $\sigma_\beta=5.214\times10^{4}$~rad/s, the value of calibration (i) at $\tau_c=\tau$. The free-evolution error then depends on $\tau_c$. It saturates for $\tau_c\gg\tau$ and vanishes as $\tau_c\to0$, because the integrated noise intensity $2\sigma_\beta^2\tau_c$ tends to zero and the phase averages out before it accumulates (motional narrowing), a reduction that requires no pulses. White noise of fixed strength corresponds instead to holding $\Gamma\equiv\sigma_\beta^2\tau_c$ constant, which gives $W_0(t)\to e^{-\Gamma t}$ and a Ramsey time $1/\Gamma$.

The two calibrations answer different questions. Calibration (i) is the design question: among memories with the same unprotected error at the storage time, which ones gain from DD, and by how much? Calibration (ii) isolates the effect of the correlation time at fixed noise amplitude. Figures~\ref{fig:phase} and~\ref{fig:control} show the two calibrations in separate panels.

Experimentally, $\sigma_\beta$ and $\tau_c$ can be obtained by combining the shape of the Ramsey decay with DD noise spectroscopy~\cite{bylander2011,alvarez2011}. A CPMG sequence with $m$ pulses is mainly sensitive to the spectrum near $\omega\approx\pi m/\tau$, so varying $m$ samples the Lorentzian of Eq.~\eqref{eq:ou_corr}, written in the two-sided, angular-frequency convention. Its low-frequency plateau $2\sigma_\beta^2\tau_c$ and its corner frequency $1/\tau_c$ determine both parameters.

For the reason given in Sec.~\ref{sec:gaussian_averaging}, the analysis computes the effective $p_Z$ from the continuous model before evaluating the gate probabilities. A circuit-level simulation could use the resulting Pauli channel once per storage interval.

\subsection{Eavesdropping and decoy states}
\label{sec:decoy}

This part follows the decoy-state treatment of Lo, Ma, and Chen~\cite{lo2005} in its vacuum + weak-decoy form~\cite{ma2005practical}. Here the memory error $p_Z$ is a fixed input taken from the honest-channel model, and the temporal model of Sec.~\ref{sec:temporal} is not needed. The quantity of interest is now what Alice and Bob can infer, from the statistics they observe, about the detections produced by single-photon emissions.

\subsubsection{Why a low QBER is not enough}

With an ideal single-photon source, Alice prepares one of four states, and quantum mechanics prevents Eve from copying them. If instead a pulse carries two photons with the same encoding, Eve can keep one, let the other pass, and measure the stored photon after the public basis announcement. This is the idea behind the photon-number-splitting (PNS) attack~\cite{brassard2000limitations,scarani2009}. In a lossy channel Eve can hide the photons she removes, because Bob expects to receive only a small fraction of the emissions anyway. For weak coherent pulses, then, a low QBER certifies nothing on its own, since the sample may contain multiphoton events whose information has leaked. The decoy extension estimates the fraction of detections due to single photons and bounds their phase error. These constraints hold for any strategy of Eve, provided that the source and the devices satisfy the assumptions listed at the end of this part. The decoy-state argument works on the photon-number statistics and makes no statement about individual detections~\cite{wang2005,gllp2004}. In the adopted tagging treatment, multiphoton contributions receive no privacy credit.

\subsubsection{Phase randomization and three intensities}

The decoy analysis requires that, conditioned on the photon number $n$ and the BB84 state, pulses prepared with different intensities do not reveal which intensity was chosen. A standard condition is to randomize the global optical phase $\theta\in[0,2\pi)$ uniformly. For a coherent state of mean photon number $a$,
\begin{equation}
\begin{aligned}
\rho_{a,b,k}&=\int_0^{2\pi}\frac{d\theta}{2\pi}\,\ket{\sqrt{a}e^{i\theta};\psi_{bk}}\bra{\sqrt{a}e^{i\theta};\psi_{bk}}\\
&=\sum_{n=0}^{\infty}e^{-a}\frac{a^n}{n!}\ket{n_{\psi_{bk}}}\bra{n_{\psi_{bk}}},
\end{aligned}
\label{eq:phase_randomized}
\end{equation}
Here $\psi_{bk}$ is the optical BB84 mode specified by basis $b$ and bit $k$, and $\ket{n_{\psi_{bk}}}$ is the corresponding $n$-photon Fock state. The identity $\int_0^{2\pi}e^{i(n-m)\theta}d\theta/2\pi=\delta_{nm}$ removes the coherences between sectors of different photon number, so the source becomes a classical mixture of photon numbers with the Poisson weights $P_a(n)=e^{-a}a^n/n!$ of Eq.~\eqref{eq:poisson}. The distribution changes with the intensity, but the ideal state conditioned on $n$ does not. For an actual source, this property also requires the optical modes and every other accessible degree of freedom to be indistinguishable at fixed photon number, basis and bit, so phase randomization alone is not enough. Intensity and basis labels are selected privately and independently and revealed after reception. We use three intensities,
\begin{equation}
a\in\{\mu,\nu,0\},\qquad \mu>\nu>0,
\label{eq:intensities}
\end{equation}
where $\mu$ is the signal, $\nu$ the weak decoy, and 0 the vacuum decoy. Three intensities suffice to derive simple analytic bounds, although more decoys can be used.

\subsubsection{Yields, gains, and error gains}

Let $D=1$ denote the event ``Bob registered a detection'' and $\mathcal{W}=1$ the event ``the detected bit was wrong''. Conditioned on both parties using the same basis $b\in\{Z,X\}$, and on an emission with exactly $n$ photons, the \emph{yield} and the single-$n$ error rate are
\begin{equation}
\begin{gathered}
Y_n^b:=\mathbb{P}(D=1\mid n,b),\\
e_n^b:=\mathbb{P}(\mathcal{W}=1\mid D=1,n,b).
\end{gathered}
\label{eq:yields}
\end{equation}

For an intensity $a$, the photon number is unknown to Bob but distributed as $P_a(n)$. By the law of total probability, the \emph{gain} and the \emph{error gain} are
\begin{align}
Q_a^b&:=\mathbb{P}(D=1\mid a,b)=\sum_{n=0}^{\infty}P_a(n)\,Y_n^b, \label{eq:gain}\\
T_a^b&:=Q_a^bE_a^b=\sum_{n=0}^{\infty}P_a(n)\,Y_n^b\,e_n^b, \label{eq:error_gain}
\end{align}
where $E_a^b:=\mathbb{P}(\mathcal{W}=1\mid D=1,a,b)$ is the observed error rate. The last equality in Eq.~\eqref{eq:gain} uses the indistinguishability of components with equal $n$: the yield does not depend on the intensity label. The same indistinguishability and private intensity selection imply common error yields $Y_n^be_n^b$. Eve may infer intensity statistically from $n$, but the conditional state must not reveal an additional intensity label. The gains and error gains are observables, whereas the yields and $e_n^b$ are the unknowns to be bounded. If $Y_n^b=0$, the error yield is zero irrespective of the undefined conditional error. Note that the gain $Q_a^b$ is a detection probability, while the error rate is $E_a^b$.

On the honest channel of Sec.~\ref{sec:baseline}, a pulse of $n$ photons produces a genuine click with probability $1-(1-\psurv)^n$ and, otherwise, a dark count with probability $\pdark$. Averaging over the Poisson distribution with the exponential series,
\begin{equation}
\begin{aligned}
Q_a&=1-(1-{p_{\mathrm{dark}}})\,e^{-a{p_{\mathrm{surv}}}},\\
T_a^b&=e_b^{\mathrm{sig}}\left(1-e^{-a{p_{\mathrm{surv}}}}\right)+\frac{{p_{\mathrm{dark}}}}{2}\,e^{-a{p_{\mathrm{surv}}}},
\end{aligned}
\label{eq:honest_gains}
\end{equation}
where $e_b^{\mathrm{sig}}$ is the error of a genuine detection in basis $b$, i.e., $e_Z$ and $e_X$ of Sec.~\ref{sec:baseline}. These expressions are predictions for the honest channel, and an adversary can change them.

\subsubsection{Single-photon bounds}

Multiplying Eq.~\eqref{eq:gain} by $e^a$ gives $\tilde Q_a^b:=e^aQ_a^b=\sum_n a^nY_n^b/n!$: one equation with infinitely many unknown yields. The vacuum decoy fixes one of them directly, $Q_0^b=Y_0^b$. Combining the signal and weak-decoy equations so that the two-photon term cancels exactly, and subtracting the vacuum term, defines
\begin{equation}
\begin{aligned}
A^b&:=\tilde Q_\nu^b-\frac{\nu^2}{\mu^2}\tilde Q_\mu^b-\left(1-\frac{\nu^2}{\mu^2}\right)Y_0^b\\
&=\nu\left(1-\frac{\nu}{\mu}\right)Y_1^b+\sum_{n\ge3}\frac{\nu^2(\nu^{n-2}-\mu^{n-2})}{n!}Y_n^b .
\end{aligned}
\label{eq:Ab}
\end{equation}

The yields with $n\geq3$ remain unknown, but since $0<\nu<\mu$ every coefficient $\nu^2(\nu^{n-2}-\mu^{n-2})$ is negative and every $Y_n^b\geq0$, so their sum is non-positive. Hence $A^b\le\nu(1-\nu/\mu)Y_1^b$, which gives the lower bound
\begin{equation}
\begin{aligned}
Y_1^{b,L}:=\max\Big\{0,\ &\frac{\mu}{\mu\nu-\nu^2}\Big[e^{\nu}Q_\nu^b-\frac{\nu^2}{\mu^2}e^{\mu}Q_\mu^b\\
&-\Big(1-\frac{\nu^2}{\mu^2}\Big)Q_0^b\Big]\Big\}.
\end{aligned}
\label{eq:Y1L}
\end{equation}

The multiphoton terms are kept in the derivation: because Eve may control them, they are placed on the side of the inequality that makes the estimate of $Y_1$ conservative.

Privacy also requires a bound on the single-photon error in the complementary basis. Expanding $e^{\nu}T_\nu^X$ in the same way, subtracting the vacuum term with $e_0^X=\tfrac12$ for the ideal vacuum and independently chosen bit, and using the non-negativity of the $n\ge2$ terms gives
\begin{equation}
\begin{gathered}
e_1^X\le e_1^{X,U}:=\min\left\{1,\ \frac{e^{\nu}T_\nu^X-\tfrac12Q_0^X}{\nu\,Y_1^{X,L}}\right\},\\
Y_1^{X,L}>0 .
\end{gathered}
\label{eq:e1U}
\end{equation}

If $Y_1^{X,L}=0$, we use $e_1^{X,U}=1$ for the privacy calculation. A negative exact numerator is incompatible with the assumed data model. By design, the two bounds are conservative in opposite directions: the number of single-photon detections is bounded from below and their error from above. Appendix C gives the intermediate steps of both bounds.

\subsubsection{Secret key per emitted gate}

If the key is formed in the $Z$ basis, the $Z$ error rate determines how many bits must be corrected, while the error in the complementary $X$ basis bounds the phase error that determines the privacy of the $Z$ key. In the equivalent entanglement-based representation, the single-photon phase error of the $Z$ key, $e_{1,\mathrm{ph}}^{Z,U}$, can be bounded by $e_1^{X,U}$ under the applicable preparation, receiver and sampling assumptions. The binary entropy then appears twice, once for reconciliation and once for privacy amplification. With $\pi_\mu$ the probability of choosing the signal intensity, $s_Z$ the probability that both parties choose $Z$, and $f_{\mathrm{EC}}\ge1$ the reconciliation inefficiency, the adopted asymptotic secret-key lower bound per emitted gate is
\begin{equation}
\begin{aligned}
R_L^{\mathrm{gate}}:=\pi_\mu s_Z\Big[&\mu e^{-\mu}Y_1^{Z,L}\Big(1-\bar h_2\big(e_{1,\mathrm{ph}}^{Z,U}\big)\Big)\\
&-f_{\mathrm{EC}}\,Q_\mu^Z\,{h_2}\big(E_\mu^Z\big)\Big]_+ ,
\end{aligned}
\label{eq:Rgate}
\end{equation}
with $[x]_+=\max\{0,x\}$ and $\bar h_2(u)=\hbin(\min\{u,1/2\})$. The rate is counted in bits per emitted gate, whereas Eq.~\eqref{eq:rinf} counts bits per sifted bit. The first term bounds the single-photon contribution after privacy amplification, and the second discounts the classical disclosure needed to reconcile all signal detections in the key basis. The vacuum privacy contribution is omitted conservatively in the adopted tagging-based functional~\cite{gllp2004,ma2005practical}. The bound applies whatever strategy Eve used, under the assumptions listed below~\cite{shor2000,scarani2009}. Evaluated with honest-channel gains it gives an idealized prediction, and evaluated with observed frequencies it remains an asymptotic expression without finite-key guarantees.

\paragraph*{Assumptions behind the rate bound.} We use Eq.~\eqref{eq:Rgate} as an adopted asymptotic functional under the following conditions. (i) Alice chooses bit, basis and intensity privately, independently and uniformly where applicable. Pulses are phase randomized, and at fixed photon number, basis and bit no accessible degree of freedom reveals the intensity. Labels are announced after reception over an authenticated channel. (ii) Bob's receiver applies a common, basis-independent acceptance filter followed by a valid effective BB84 measurement after storage, so that the single-photon $X$ statistics bound the phase error of the $Z$ key. We do not derive an optical reduction for the memory receiver~\cite{beaudry2008}. (iii) The signal-priority rule defines the count model used here, and a physical implementation would require a compatible rule for double clicks and a proof covering the resulting measurement. (iv) Multiphoton emissions receive no privacy credit. Predictions in this work are conditional on (i)--(iv).

\subsection{Combined model: temporal correlations and decoy states}
\label{sec:combined}

The two extensions meet through the memory error. In the decoy analysis of Sec.~\ref{sec:decoy}, $p_Z$ enters only through the genuine-detection error in the $X$ basis, $e_X=q+p_Z(1-2q)$ (Sec.~\ref{sec:baseline}), which enters the error gain $T_\nu^X$ of Eq.~\eqref{eq:honest_gains} and, through it, the single-photon error bound of Eq.~\eqref{eq:e1U}. In Sec.~\ref{sec:decoy} this $p_Z$ is fixed at its free-evolution value, and the combined model replaces it by the correlation-time-dependent $p_Z^{(m)}(\tau_c)$ of Eq.~\eqref{eq:pz_chi}.

\subsubsection{Dynamical decoupling leaves the decoy gains unchanged}
\label{sec:gain_invariance}

The pulses act only on the phase of the stored qubit, and by assumption they change neither the survival probability nor the dark-count probability. An optical pulse of $n$ photons produces no click when every photon is lost and no dark count occurs, so summing over the Poisson weights,
\begin{equation}
1-Q_a^b=\sum_{n=0}^{\infty}P_a(n)\,(1-Y_n^b)=(1-{p_{\mathrm{dark}}})\,e^{-a\,{p_{\mathrm{surv}}}},
\label{eq:gain_invariant}
\end{equation}
which contains no memory quantity. The three gains in Eq.~\eqref{eq:Y1L} are therefore the same for every sequence, and so is the yield bound $Y_1^{b,L}$. Under these assumptions, DD affects decoy-state estimation only through the error gains.

\subsubsection{Basis errors and error gains under memory protection}

In the $X$ basis a genuine detection is wrong when exactly one of the two independent flips occurs, fiber (probability $q$) or memory (probability $p_Z^{(m)}$). If both occur, they cancel:
\begin{equation}
\begin{gathered}
e_X^{(m)}=q\,(1-p_Z^{(m)})+(1-q)\,p_Z^{(m)}=q+(1-2q)\,p_Z^{(m)},\\
e_Z=q.
\end{gathered}
\label{eq:eX_m}
\end{equation}

With the genuine gain $g_a=1-e^{-a\,p_{\mathrm{surv}}}$, the error gain of Eq.~\eqref{eq:honest_gains} becomes $T_a^{X,(m)}=g_a e_X^{(m)}+\tfrac12(1-g_a)p_{\mathrm{dark}}$, and the difference between free evolution and sequence $m$ is
\begin{equation}
T_a^{X,(0)}-T_a^{X,(m)}=g_a\,(1-2q)\left(p_Z^{(0)}-p_Z^{(m)}\right).
\label{eq:T_difference}
\end{equation}

The dark-count terms cancel in the difference because only the phase channel has changed.

\subsubsection{Transfer identity}
\label{sec:transfer}

Before clipping at one, the single-photon error bound of Eq.~\eqref{eq:e1U} reads $e_{1,\mathrm{raw}}^{X,U,(m)}=(e^{\nu}T_\nu^{X,(m)}-T_0^X)/(\nu\,Y_1^{X,L})$, with $T_0^X=p_{\mathrm{dark}}/2$. Its denominator does not depend on $m$, so subtracting two sequences and using Eq.~\eqref{eq:T_difference} gives
\begin{equation}
\begin{gathered}
e_{1,\mathrm{raw}}^{X,U,(0)}-e_{1,\mathrm{raw}}^{X,U,(m)}=\kappa\left(p_Z^{(0)}-p_Z^{(m)}\right),\\
\kappa=\frac{e^{\nu}g_\nu\,(1-2q)}{\nu\,Y_1^{X,L}}.
\end{gathered}
\label{eq:transfer}
\end{equation}

The transfer slope $\kappa$ is the change in the raw single-photon error bound per unit change in the physical memory error. It is fixed by the optics, the fiber noise and the estimator, and it is the same for every DD sequence. At $L=49$~km, $\mu=0.1$, $\nu=0.02$, $\kappa=0.980$: lowering $p_Z$ by one percentage point lowers the bound by 0.98 points.

\paragraph*{Random storage times.} The derivation does not require a fixed storage time. If the waiting time $\tau$ varies from round to round with distribution $P(\tau)$, independently of the intensity, encoding, photon number and accepted detection event, and the wait causes no additional loss, the gains and $Y_1^{X,L}$ are unchanged and the observed error gain averages $e_X^{(m)}$ over rounds. This averaging also assumes that the remaining channel-error probabilities and optical parameters entering the transfer coefficients are independent of the storage time. Because Eq.~\eqref{eq:eX_m} is affine in $p_Z^{(m)}$, the error bound then depends only on the mean memory error,
\begin{equation}
\begin{aligned}
e_{1,\mathrm{raw}}^{X,U,(m)}&=e_{\mathrm{base}}+\kappa\,\big\langle p_Z^{(m)}\big\rangle,\\
\big\langle p_Z^{(m)}\big\rangle&=\int_0^\infty p_Z^{(m)}(\tau)\,P(\tau)\,d\tau.
\end{aligned}
\label{eq:random_wait}
\end{equation}
where $e_{\mathrm{base}}$ is the raw error bound in the absence of memory dephasing, Eq.~\eqref{eq:app_transfer_coeffs}. The fixed-$\tau$ results of this work are therefore the conditional case for one waiting time, and the phase-error budget applies to random waits in the form $\langle p_Z^{(m)}\rangle<P_{\mathrm{crit}}$. Three conditions limit this statement. With a fixed number of pulses the pulse spacing scales with $\tau$, so $p_Z^{(m)}$ must be evaluated at each $\tau$ before averaging. Scheduling pulses at fractions of $\tau$ also presupposes that the wait is known when the sequence starts, so a wait that ends at an unpredictable time requires a causal pulse rule. If $q$ varies together with the wait, the average of $q+p_Z-2qp_Z$ differs from its value at the mean arguments by $-2\,\mathrm{Cov}(q,p_Z)$. Finally, if longer waits also lose photons, the gains depend on the wait and the equivalence no longer holds.

\subsubsection{From the error bound to the key rate}

The rate of Eq.~\eqref{eq:Rgate} uses the clipped bound $\bar e^{(m)}=\min\{\tfrac12,e_{1,\mathrm{raw}}^{X,U,(m)}\}$. When both rates are positive, the reconciliation term is identical for every sequence (it depends only on $Q_\mu^Z$ and $E_\mu^Z$) and cancels:
\begin{equation}
\begin{aligned}
R_L^{\mathrm{gate},(m)}-R_L^{\mathrm{gate},(0)}&=w\,\mu e^{-\mu}\,Y_1^{Z,L}\\
&\quad\times\left[h_2\big(\bar e^{(0)}\big)-h_2\big(\bar e^{(m)}\big)\right],\\
w&=\pi_\mu s_Z.
\end{aligned}
\label{eq:R_difference}
\end{equation}

On the positive branch, the chain rule with $dh_2/dx=\log_2[(1-x)/x]$ and Eq.~\eqref{eq:transfer} gives
\begin{equation}
\begin{aligned}
\frac{\partial R_L^{\mathrm{gate}}}{\partial p_Z}&=-w\mu e^{-\mu}Y_1^{Z,L}\,\kappa\log_2\frac{1-e_{1,\mathrm{raw}}^{X,U}}{e_{1,\mathrm{raw}}^{X,U}}<0,\\
\frac{\partial^2 R_L^{\mathrm{gate}}}{\partial p_Z^2}&=\frac{w\mu e^{-\mu}Y_1^{Z,L}\,\kappa^2}{\ln2\;e_{1,\mathrm{raw}}^{X,U}\big(1-e_{1,\mathrm{raw}}^{X,U}\big)}>0.
\end{aligned}
\label{eq:R_derivatives}
\end{equation}

In the positive unclipped interior with nonzero transfer slope, a larger memory error strictly reduces the rate, which is convex in $p_Z$: the same reduction of $p_Z$ yields a larger increase in the key rate when the error is already low. Two measures of the gain are used: the absolute increase $\Delta R$ and the relative increase $G_R=100\,\Delta R/R_L^{\mathrm{gate},(0)}$, defined only when the reference is positive. The reach of each sequence is $L_{\max}^{(m)}(\tau_c)=\sup\{L:R_L^{\mathrm{gate},(m)}(\tau_c,L)>0\}$.

\subsubsection{Re-optimizing the source}
\label{sec:source_opt}

The signal intensity that maximizes the rate depends on the memory error. In the high-loss regime ($\mu\,p_{\mathrm{surv}}\ll1$, background negligible, $\nu\to0^+$) one has $Q_\mu^Z\simeq\mu\,p_{\mathrm{surv}}$, $Y_1^{Z,L}\simeq p_{\mathrm{surv}}$, $E_\mu^Z\simeq q$ and $\bar e^{(m)}\simeq e_X^{(m)}$, so that the signed rate is approximately $S^{(m)}\simeq w\,p_{\mathrm{surv}}\,\mu\{e^{-\mu}[1-h_2(e_X^{(m)})]-f_{\mathrm{EC}}h_2(q)\}$ \cite{ma2005practical}, and the reported rate is its positive part. Setting the derivative in $\mu$ to zero, $e^{-\mu}(1-\mu)=f_{\mathrm{EC}}h_2(q)/[1-h_2(e_X^{(m)})]$, whose solution is
\begin{equation}
\mu^{*,(m)}=1-\mathcal W_0\!\left(\frac{e\,f_{\mathrm{EC}}\,h_2(q)}{1-h_2\big(e_X^{(m)}\big)}\right),
\label{eq:mu_opt}
\end{equation}
where $\mathcal W_0$ is the principal branch of the Lambert function ($\mathcal W_0(x)e^{\mathcal W_0(x)}=x$). An interior maximum exists when $1-h_2(e_X^{(m)})>f_{\mathrm{EC}}h_2(q)>0$. Through $e_X^{(m)}$, Eq.~\eqref{eq:mu_opt} makes the optimal source depend on $\tau_c$: within this approximation, reduced memory dephasing shifts the rate-maximizing signal intensity upward. The approximation explains the trend, but the reported optima come from a grid search on the full rate. Appendix~\ref{app:combined} gives the intermediate steps of this result and of the derivatives above.

The transfer identity and the inverse budget are computed from predicted gains and error gains. With valid observed statistics and a compatible security proof, the decoy bounds apply to the observed data whatever attack produced them, but computing the inverse budget also requires a model for how these statistics change with the memory control. The memory and its control are trusted components of Bob's receiver. The complementary-basis inference assumes an effective basis-independent acceptance map followed by a compatible BB84 qubit measurement, or an equivalent receiver reduction justified by the adopted security proof. Section~\ref{sec:limitations} discusses why such a reduction for arbitrary optical inputs to the memory remains open.

\subsubsection{Inverse phase-error criterion}
\label{sec:inverse_theory}

We now ask the inverse question: for a prescribed target rate $r$, which residual memory errors keep the asymptotic key-rate lower bound above $r$?

Because the raw single-photon error bound is affine in $p_Z$ [Eq.~\eqref{eq:transfer}], the signed (unclipped) rate can be written as

\begin{equation}
S(p_Z)=w\left\{A[1-\hbin(\bar e)]-B\right\},
\label{eq:signed_rate}
\end{equation}
with the entropy argument
\begin{equation}
\bar e=\min\{1/2,e_{\mathrm{base}}+\kappa p_Z\},
\end{equation}
where

\begin{align}
A&=\mu e^{-\mu}Y_1^{Z,L},\\
B&=f_{\mathrm{EC}}Q_\mu^Z\hbin(E_\mu^Z),\\
w&=\pi_\mu s_Z.
\end{align}

Here $e_{\mathrm{base}}$ is the raw single-photon error bound without memory dephasing and $\kappa$ is the transfer slope of Eq.~\eqref{eq:transfer}. Under phase-only control, only $\bar e$ changes with the control sequence.

At fixed distance and intensities, the condition $S>r$ is equivalent to $\hbin(\bar e)<z$, with
\begin{equation}
z=1-\frac{B+r/w}{A}.
\end{equation}
In the regular case, defined by $w>0$, $A>0$, $B\geq0$, $r\geq0$, $Y_1^{X,L}>0$, $e_{\mathrm{base}}\geq0$, $\kappa>0$ and $0<z\leq1$, the binary entropy can be inverted on its increasing branch, $\hbin^{-1}:[0,1]\to[0,1/2]$. The condition then becomes a threshold on the memory error,
\begin{equation}
p_{\mathrm{crit}}(L,\mu,\nu;r)
=
\frac{\hbin^{-1}(z)-e_{\mathrm{base}}}{\kappa},
\label{eq:critical_error}
\end{equation}
\begin{equation}
R_L^{\mathrm{gate}}>r
\quad\Longleftrightarrow\quad
p_Z<p_{\mathrm{crit}}.
\end{equation}
At an attainable regular boundary, $p_Z=p_{\mathrm{crit}}$ gives a rate equal to the target, so equality is excluded. Within the physical range $0\leq p_Z\leq1/2$, a threshold $p_{\mathrm{crit}}\leq0$ admits no phase-flip probability, a threshold equal to $1/2$ excludes only that endpoint, and a threshold greater than $1/2$ admits the entire interval. Appendix~\ref{app:combined} treats the degenerate cases ($z\leq0$, vanishing coefficients, $\kappa=0$) and assigns them the threshold $-\infty$ (no $p_Z$ meets the target) or $+\infty$ (every $p_Z$ does), so that every grid point has a threshold. For $r=0$ the boundary is located with the signed rate $S$, because the clipped rate is zero on a whole interval.

The threshold depends on the source through $A$, $B$, $e_{\mathrm{base}}$ and $\kappa$. Maximizing it over the finite optical grid gives the phase-error budget
\begin{equation}
P_{\mathrm{crit}}(L;r)
=
\max_{(\mu,\nu)\in\mathcal{D}_{\rho_{\min}}^{\mathrm{grid}}}
p_{\mathrm{crit}}(L,\mu,\nu;r),
\label{eq:optimized_budget}
\end{equation}
with $P_{\mathrm{crit}}=-\infty$ for an empty grid. Appendix~\ref{app:combined} shows that, for a nonempty grid,
\begin{equation}
R_{\mathrm{opt}}(L,p_Z)>r
\quad\Longleftrightarrow\quad
p_Z<P_{\mathrm{crit}}(L;r),
\end{equation}
where $R_{\mathrm{opt}}(L,p_Z)$ is the rate maximized over the same grid at fixed $p_Z$. For fixed receiver and protocol parameters, the budget depends on the channel, the optical grid and the target, but not on the residual memory phase error. Once the residual error of a memory is known, a single comparison with $P_{\mathrm{crit}}$ decides whether it meets the target, without a new source optimization. At an attainable regular budget boundary, the source $(\mu_p^*,\nu_p^*)$ that attains the budget maximizes the rate at $p_Z=P_{\mathrm{crit}}$, and it generally differs from the rate-maximizing source $(\mu_R^*,\nu_R^*)$ at the residual error of a particular sequence (Sec.~\ref{sec:res_inverse}). In the figures, the budget is shown only where a feasible error interval exists, and values above $1/2$ are clipped to the physical range.

All coefficients are computed from the predicted gains and error gains of the honest channel. When an adversary changes the channel, the coefficients may change as well (Appendix~\ref{app:eve}), so the budget describes predicted performance under the honest channel.

\subsubsection{Finite statistics}
\label{sec:finite}

The bounds above use exact probabilities. In a block of $N$ emitted gates, each gate falls in one of seven categories (three intensities times two matching bases, plus mismatched bases) with probabilities $\pi_i$, so the category sizes are multinomial. Within a category of size $n$, the number of detections is binomial with probability $Q_a^b$, and summing over detections shows that the number of detected errors is binomial with probability $T_a^b=Q_a^bE_a^b$ (binomial thinning). Each of the twelve probabilities is bounded by a Clopper--Pearson interval~\cite{clopper1934},
\begin{equation}
\begin{gathered}
p^{L}=\mathrm{Beta}^{-1}(\delta;\,k,\,n-k+1),\\
p^{U}=\mathrm{Beta}^{-1}(1-\delta;\,k+1,\,n-k),\\
\delta=\frac{0.01}{24}
\end{gathered}
\label{eq:clopper_pearson}
\end{equation}
where $\mathrm{Beta}^{-1}$ is the quantile of the beta distribution, $k$ the observed count, and $p^L=0$ for $k=0$, $p^U=1$ for $k=n$. With 24 tails, the union bound gives a simultaneous coverage of at least 99\% per block under the iid model. Inserting the worst-case ends into Eqs.~\eqref{eq:Y1L}, \eqref{eq:e1U} and \eqref{eq:Rgate} gives a conservative estimate $\hat R_{\mathrm{cons}}^{(m)}$. The quantity of interest is the probability that a block of size $N$ yields a positive conservative evaluation, $F_+^{(m)}(N)=\mathbb{P}(\hat R_{\mathrm{cons}}^{(m)}>0)$, estimated from $K$ independent blocks. $F_+^{(m)}$ describes the statistical resources of this estimator, whereas composable finite-key security requires a separate analysis~\cite{lim2014}. Appendix~\ref{app:combined} details the construction.

\section{Simulation methodology}
\label{sec:methodology}

\subsection{Computational framework}

We use the receiver model in Fig.~\ref{fig:setup}, which extends the physical noise model of Villanueva and Montenegro~\cite{villanueva2026intercon}, originally implemented using the stabilizer simulator Stim~\cite{gidney2021}. In the present work, we implemented the channel probabilities and error gains of Secs.~\ref{sec:temporal}, \ref{sec:decoy}, and \ref{sec:combined} in Python. We used these expressions to vary the memory correlation time, optimize the source intensities, and solve the inverse problem. The statistical analysis uses Monte Carlo samples of detection and error counts rather than new circuit simulations. A circuit implementation of the ensemble-averaged memory channel could apply a single Pauli-$Z$ error with the probability given by Eq.~\eqref{eq:pz_chi} per storage interval, with the known net control rotation compensated. 

Generative AI assistants were used in developing and reviewing the mathematical and computational implementation, as described in the Acknowledgments. Section~\ref{sec:verification} lists the numerical consistency checks, including comparisons with a separate implementation of the same model. No experimental data were used in these checks.

\subsection{Photon emission, transmission, and detection}

Alice selects an intensity $a\in\{\mu,\nu,0\}$ with probabilities $\pi_\mu$, $\pi_\nu$, and $\pi_0$. The emitted photon number follows the Poisson distribution of Eq.~\eqref{eq:poisson} with mean $a$. Unlike the reference circuit simulations, which use a fixed signal intensity $\mu$, the decoy analysis uses all three intensities. For an emission of $n$ photons, independent photon survival gives the probability of at least one genuine detection as

\begin{equation}
g_n(L)=1-\left[1-\psurv(L)\right]^n,
\label{eq:conditional_detection}
\end{equation}

where $\psurv(L)$ incorporates fiber attenuation and detector efficiency according to Eq.~\eqref{eq:survival}.

The nominal detector model assigns a single binary outcome to each gate with a genuine detection. Its error probability follows from the fiber and memory Pauli channels. Alice and Bob choose their bases independently and uniformly, and the basis-resolved statistics use only events with matching bases. We averaged over the photon-number distribution analytically and sampled the resulting gate statistics, without simulating individual multiphoton states.

Dark counts are modeled as independent events with the same probability in every gate, including vacuum emissions. When a genuine detection and a dark count occur in the same gate, the genuine outcome takes precedence. A dark count alone produces a uniformly random bit. These rules enter the analytical gate probabilities, and dark counts are not sampled as separate events in the count-level calculation.

For each intensity and matching basis, we calculated the gain $Q_a^b$ and error gain $T_a^b$, then applied Eqs.~\eqref{eq:Y1L} and \eqref{eq:e1U} to bound the single-photon contributions. The asymptotic key-rate lower bound follows from Eq.~\eqref{eq:Rgate}.

\subsection{Temporal noise correlations and memory control}
\label{sec:memory_layer}

We calculated the residual phase-error probability from the OU covariance integrals in Sec.~\ref{sec:temporal}. The five controls tested were free evolution, Hahn echo, CPMG-2, CPMG-4, and CPMG-8, with pulse counts

\begin{equation}
\mathcal{M}=\{0,1,2,4,8\}.
\end{equation}

We kept the storage time at $\tau=10~\mu\mathrm{s}$ and varied the normalized correlation time over

\begin{equation}
10^{-2}\leq\frac{\tau_c}{\tau}\leq10^2.
\end{equation}

We used the two calibrations of Sec.~\ref{sec:calibration} to separate the effects of noise amplitude and correlation time.

In the first, we held the free-evolution dephasing exponent at $\chi_{\mathrm{ref}}=0.1$ by adjusting the noise amplitude according to

\begin{equation}
\sigma_\beta(\tau_c)
=
\sqrt{
\frac{\chi_{\mathrm{ref}}}
{\tau_c^2\Phi_0(\tau/\tau_c)}
}.
\label{eq:method_fixed_chi}
\end{equation}

This keeps the unprotected phase-error probability fixed throughout the sweep.

In the second, we fixed the noise amplitude at the value given by Eq.~\eqref{eq:method_fixed_chi} for $\tau_c=\tau$,

\begin{equation}
\sigma_{\beta,\mathrm{ref}}
\simeq
5.214\times10^4~
\mathrm{rad}\,\mathrm{s}^{-1}.
\label{eq:method_fixed_sigma}
\end{equation}

Both the unprotected and protected errors now vary with $\tau_c$. The two calibrations coincide at $\tau_c=\tau$.

In both cases, the OU process is stationary, zero-mean, and Gaussian. We assumed ideal instantaneous pulses and compensated the net rotation for odd pulse counts in the measurement frame. Only the memory phase-error probability $p_Z^{(m)}$ changes with control in the nominal model, while optical transmission, gains, and $Z$-basis error gains remain fixed. The reference exponent is $\chi_{\mathrm{ref}}=\tau/T_{2,\mathrm{ref}}=0.1$, with $T_{2,\mathrm{ref}}=100~\mu\mathrm{s}$. This calibration time is distinct from the OU Ramsey time defined in Eq.~\eqref{eq:T2free}.

We evaluated the dimensionless OU covariance integral using the finite segment sum and checked it against a recursive evaluation of the same covariance function at 1001 logarithmically spaced correlation times for each of the five controls. The numerical discrepancy is reported in Sec.~\ref{sec:verification}.

\subsection{Decoy-state estimation and optical source optimization}
\label{sec:decoy_layer}

For the vacuum and weak-decoy estimation of Sec.~\ref{sec:decoy}, we started with $\mu=0.1$ and $\nu=0.02$, and selected the intensities with probabilities

\begin{equation}
(\pi_\mu,\pi_\nu,\pi_0)
=
(0.8,0.15,0.05).
\end{equation}

We first evaluated the transfer of memory dephasing to the single-photon error bound and the key rate at $L=49~\mathrm{km}$, keeping both intensities fixed.

We then optimized the intensities separately for each control over the same domain,

\begin{equation}
\mathcal{D}_{\rho_{\min}}
=
\left\{
(\mu,\nu):
\begin{array}{l}
0.02\leq\mu\leq1.2,\\
\rho_{\min}\mu\leq\nu\leq0.95\mu
\end{array}
\right\},
\label{eq:optical_domain}
\end{equation}

where $\rho_{\min}$ is the lower bound on the actual intensity ratio $\rho=\nu/\mu$.

The nominal grid contains 600 equally spaced signal intensities and 109 equally spaced intensity ratios, with $\rho_{\min}=0.002$. We repeated the search on a $300\times55$ grid to check convergence and used the finer grid with $\rho_{\min}=0.02$ and 0.10 to assess the effect of the intensity constraints.

For fixed $\mu$ and intensity-independent photon-number yields and error yields, decreasing $\nu$ tightens the informative asymptotic bounds (Appendix~\ref{app:nu_monotonic}). We therefore restricted repeated source searches to $\nu=\rho_{\min}\mu$ and checked this reduction against the complete grid in 36 source configurations and at the distance nodes of the phase-budget maps. The corresponding choice of weak-decoy intensity need not be suitable for finite blocks (Sec.~\ref{sec:disc_source}).

For each distance and control, we calculated the optimized asymptotic key-rate lower bound as

\begin{equation}
R_{\mathrm{opt}}^{(m)}(L,\tau_c)
=
\max_{(\mu,\nu)\in\mathcal{D}_{\rho_{\min}}^{\mathrm{grid}}}
R_L^{\mathrm{gate},(m)},
\label{eq:optimized_rate}
\end{equation}

where the maximum is over the finite optical grid. We report the maximizing intensities $(\mu_R^*,\nu_R^*)$ only when the maximum rate is positive. For the source-optimization curves, we used fixed free-evolution dephasing, setting $L=49~\mathrm{km}$ for the correlation-time sweep and $\tau_c=\tau$ for the distance sweep.

At $\tau_c=\tau$, we compared free evolution and CPMG-4 first at the initial intensities and then at their respective optimal intensities, keeping the selection probabilities and all other physical parameters fixed. For the source maximizing the phase-error budget, we calculated the expected number of weak-decoy $X$ detections as $N\pi_\nu s_X Q_\nu^X$, with $s_X=1/4$.

We evaluated the reach of each configuration for three target rates,

\begin{equation}
r\in\{0,10^{-5},10^{-4}\},
\label{eq:target_rates}
\end{equation}

in bits per emitted gate. The strict condition $R_{\mathrm{opt}}^{(m)}>r$ requires a positive rate for $r=0$ and more than ten or one hundred bits per million emitted gates for the other targets. These illustrative rates can be converted to rates per unit time using Eq.~\eqref{eq:cadence}.

We defined the reach as

\begin{equation}
L_{\mathrm{reach}}^{(m)}(r)
=
\sup
\left\{
L\in[0,200~\mathrm{km}]:
R_{\mathrm{opt}}^{(m)}(L,\tau_c)>r
\right\}.
\label{eq:target_reach}
\end{equation}

For fixed intensities, we used the same definition with the rate at $(\mu,\nu)=(0.1,0.02)$. We located the boundaries with Brent's method, using the signed rate minus $r$ (maximized over the optical grid for the optimized case). The signed rate avoids the zero plateau at $r=0$. We checked the sign on both sides of each root and verified that the nonnegative optimized rate did not increase on the sampled distance grid for the reference comparison. No monotonicity of the signed rate beyond the zero-key boundary was assumed.

\subsection{Inverse problem and control selection}
\label{sec:inverse_method}

We evaluated the inverse criterion of Sec.~\ref{sec:inverse_theory} over the same optical grid.

For the regular branch of Eq.~\eqref{eq:critical_error}, we evaluated the inverse binary entropy by interpolation on 200001 uniformly spaced points in $[0,1/2]$. The nominal channel has a positive transfer coefficient for informative yields, and the constant-rate cases described in Sec.~\ref{sec:inverse_theory} do not occur on the nominal grid. Interpolation can affect the strict classification within about $10^{-11}$ of a tested boundary in absolute probability. We use a direct comparison of the optimized signed rate with $r$ to resolve such cases, increasing precision if the sign remains unresolved. Budgets are rounded downward or given as approximate boundaries.

Using the optimized threshold, we selected the smallest tested pulse count for which the rate exceeds the target,

\begin{equation}
m_{\min}(L,\tau_c;r)
=
\min
\left\{
m\in\mathcal{M}:
p_Z^{(m)}(\tau_c)<P_{\mathrm{crit}}(L;r)
\right\}.
\label{eq:minimum_control}
\end{equation}

If no tested sequence satisfies Eq.~\eqref{eq:minimum_control}, a positive budget indicates that further phase protection could still make the target attainable. A nonpositive budget excludes even perfect phase coherence. We did not optimize pulse timings or control costs. We also evaluated CPMG with three pulses, compensating its net rotation, at $L=140~\mathrm{km}$, $\tau_c=\tau$, and $r=10^{-5}$ using the same covariance integral and optical grid. This sequence was not included in the maps.

To check the inverse criterion, we sampled 300 pairs $(L,p_Z)$ uniformly over $0\leq L\leq170$~km and $0\leq p_Z\leq1/2$ and compared the inverse classification with direct rate evaluation for each of the three targets (900 comparisons). We made another 60 comparisons at offsets of $\pm0.001$ and $\pm0.01$~km from the reach boundaries of the five controls at $\tau_c=\tau$. The random seed was 20261211.

We also compared the optimized thresholds with four roots found by direct inversion of the rate with respect to $p_Z$.

For each calibration and each target $r=0$ and $10^{-5}$, we constructed control maps on 301 equally spaced distances from 90 to 165~km and 161 logarithmically spaced values of $\tau_c/\tau$ from $10^{-2}$ to $10^2$. Using the reduced optical search, we calculated the direct reach boundaries and compared the direct and inverse classifications at every map node. We checked the reduced budgets against the complete optical grid at all map distances and compared reach boundaries with full-grid roots at five correlation times. A further 120 map nodes were sampled for direct full-grid rate comparisons (seed 1212). We evaluated the reach for $p_Z=0$ separately.

\subsection{Monte Carlo sampling and statistical analysis}
\label{sec:experiments}

Villanueva and Montenegro reported a distance sweep from 1 to 77~km, with 50 repetitions of $10^5$ emitted gates~\cite[Table~I and Sec.~VI.D]{villanueva2026intercon}. Their quasi-static and independent-increment noise models differ from the OU model used here. None of their circuit samples enters the present analysis. They characterized the uncertainty of the mean QBER and asymptotic secret fraction by the standard error

\begin{equation}
\mathrm{SE}=\frac{s}{\sqrt{K}},
\label{eq:se}
\end{equation}

where $s$ is the sample standard deviation and $K$ is the number of independent repetitions. In the present correlation-time study (Fig.~\ref{fig:transfer}), we use independently generated count samples at nine correlation times and report the spread across blocks rather than the standard error of the mean.

We sampled detection and error counts using the probabilities in Eq.~\eqref{eq:honest_gains}. For each fixed configuration, emitted gates are independent realizations of the effective channel. The OU correlations within a storage interval enter through $p_Z$, and no OU trajectory is carried from one gate to the next.

For a block of $N$ emitted gates, we sampled the sizes of the six intensity and matching-basis categories and the remaining mismatched-basis category from a multinomial distribution with probability vector

\begin{equation}
\begin{split}
\boldsymbol{\pi}
=
(&0.20,0.20,0.0375,0.0375,\\
 &0.0125,0.0125,0.50).
\end{split}
\end{equation}

The entries correspond, in order, to signal $Z$, signal $X$, weak decoy $Z$, weak decoy $X$, vacuum $Z$, vacuum $X$, and mismatched bases.

Within each category of size $n_a^b$, we sampled the number of detections $D_a^b$ and then the number of erroneous detections $M_a^b$:

\begin{align}
D_a^b
&\sim
\operatorname{Binomial}
\left(n_a^b,Q_a^b\right),\\
M_a^b\mid D_a^b
&\sim
\operatorname{Binomial}
\left(D_a^b,E_a^b\right).
\end{align}

For $n_a^b>0$, the observed gains and error gains are

\begin{equation}
\widehat Q_a^b=\frac{D_a^b}{n_a^b},
\qquad
\widehat T_a^b=\frac{M_a^b}{n_a^b}.
\label{eq:observed_gains}
\end{equation}

The observed QBER is $\widehat E_a^b=M_a^b/D_a^b$ for $D_a^b>0$ and is undefined otherwise. If $n_a^b=0$, neither observed gain is defined and both confidence intervals are set to $[0,1]$. All sampled categories in the point-estimate experiment were nonempty. For this experiment we used the sampled gains and error gains, including the vacuum error gain, rather than the true channel probabilities.

The simulated error counts $M_a^b$ include all detections in the matched class, including signal $Z$ detections used for the key. In a physical protocol, error information must be obtained, for example, from a publicly compared test subset or the reconciliation record. Any information disclosed must be accounted for in the security analysis.

For the correlation-time sweep we fixed the free-evolution dephasing, set $L=49~\mathrm{km}$, and used the initial source intensities. At each of nine logarithmically spaced values of $\tau_c/\tau$ between $10^{-2}$ and $10^2$, we sampled 2000 independent blocks of $2\times10^8$ emitted gates for free evolution, Hahn echo, CPMG-2, and CPMG-4. The markers in Fig.~\ref{fig:transfer} show sample means, and the error bars span the empirical 2.5th and 97.5th percentiles across blocks.

To estimate the number of gates needed for a positive conservative evaluation of the asymptotic rate, we fixed $L=49~\mathrm{km}$, $\mu=0.568$, $\nu=0.08$, and $\tau_c=\tau$.

For free evolution and CPMG-4, we sampled 4000 independent blocks at each of 22 logarithmically spaced block sizes between $2\times10^5$ and $5\times10^7$ emitted gates.

Conditioned on $n_a^b$, the detection and error counts have binomial marginal distributions with probabilities $Q_a^b$ and $T_a^b=Q_a^bE_a^b$, respectively. We bounded the six gains and six error gains using the Clopper--Pearson intervals of Eq.~\eqref{eq:clopper_pearson}. For $k=0$ the lower endpoint is zero, and for $k=n$ the upper endpoint is one (both apply when $n=0$). With $\delta=0.01/24$ per tail, the union bound gives at least 99\% simultaneous coverage within each block under the independent and identically distributed (iid) model, even though detection and error counts are correlated.

We propagated the interval endpoints through the decoy-state bounds, taking the lower endpoint of the weak-decoy gain and the upper endpoints of the signal and vacuum gains:

\begin{equation}
\begin{aligned}
Y_{1,\mathrm{cons}}^{b,L}
=
\Bigg[
\frac{1}{\nu(1-\rho)}
\Big(
&e^\nu Q_\nu^{b,L}
-\rho^2e^\mu Q_\mu^{b,U}\\
&-(1-\rho^2)Q_0^{b,U}
\Big)
\Bigg]_+,
\end{aligned}
\label{eq:conservative_yield}
\end{equation}

where $\rho=\nu/\mu$ is the intensity ratio.

For privacy amplification and reconciliation, we used the following upper estimates of the entropy arguments:

\begin{align}
\bar e_{1,\mathrm{cons}}^{X,U}
&=
\min
\left\{
\frac{1}{2},
\frac{
e^\nu T_\nu^{X,U}-T_0^{X,L}
}{
\nu Y_{1,\mathrm{cons}}^{X,L}
}
\right\},
\label{eq:conservative_phase}\\
\bar E_{\mu,\mathrm{cons}}^{Z,U}
&=
\min
\left\{
\frac{1}{2},
\frac{T_\mu^{Z,U}}{Q_\mu^{Z,L}}
\right\}.
\label{eq:conservative_signal}
\end{align}

The cap at $1/2$ bounds the binary entropy, not the error probability itself: if an error upper bound reaches or exceeds $1/2$, the largest admissible entropy is one. If $Y_{1,\mathrm{cons}}^{X,L}=0$ or the numerator of Eq.~\eqref{eq:conservative_phase} is negative, we set $\bar e_{1,\mathrm{cons}}^{X,U}=1/2$. We likewise set $\bar E_{\mu,\mathrm{cons}}^{Z,U}=1/2$ when its denominator vanishes. These conventions avoid undefined ratios and unjustified privacy contributions.

On the joint coverage event, the following expression is a lower bound on the adopted asymptotic rate functional:

\begin{equation}
\begin{aligned}
\widehat R_{\mathrm{cons}}
=
w\Big[
&\mu e^{-\mu}Y_{1,\mathrm{cons}}^{Z,L}
\left(
1-\hbin(\bar e_{1,\mathrm{cons}}^{X,U})
\right)\\
&-f_{\mathrm{EC}}Q_\mu^{Z,U}
\hbin(\bar E_{\mu,\mathrm{cons}}^{Z,U})
\Big]_+.
\end{aligned}
\label{eq:conservative_rate}
\end{equation}

We estimated the probability of a positive conservative evaluation by the fraction of blocks with a positive rate estimate:

\begin{equation}
\widehat F_+^{(m)}(N)
=
\frac{1}{K}
\sum_{j=1}^{K}
\mathbf{1}
\left\{
\widehat R_{\mathrm{cons},j}^{(m)}>0
\right\},
\label{eq:positive_frequency}
\end{equation}

where $K=4000$ is the number of simulated blocks per configuration.

We calculated pointwise two-sided 95\% Clopper--Pearson intervals using a tail probability of 0.025. For the simultaneous one-sided 95\% lower confidence limits, we used $0.05/44$ per tail to account for the 22 block sizes and two controls. These intervals concern the probability of a positive estimate across independent Monte Carlo blocks, whereas the joint 99\% coverage of Eq.~\eqref{eq:clopper_pearson} concerns the twelve probabilities within a block.

We took the first sampled block size with a simultaneous lower confidence limit of at least 0.90 as the statistical requirement. This threshold is specific to the sampled grid and the fixed source intensities, which were not optimized for finite data.

The random seeds were 2026121203 for the correlation-time sweep and 2026121208 for the block-size study.

\subsection{Simulation parameters and model scope}
\label{sec:scope}

Table~\ref{tab:parameters} lists the nominal parameters and search domains. Throughout the paper, ``nominal'' refers to the honest-channel configuration with the parameters of Table~\ref{tab:parameters}, unit memory efficiency and ideal pulses. For source optimization, the nominal optical grid uses $\rho_{\min}=0.002$. The complementary models below and the stress tests of Appendix~\ref{app:eve} depart from it explicitly.

\begin{table}[tbp]
\caption{Nominal parameters and search domains of the decoy-state BB84 model.}
\label{tab:parameters}
\begin{ruledtabular}
\begin{tabular}{lr}
Parameter & Value \\
\colrule
\multicolumn{2}{l}{\textit{Optical channel and detection}} \\
\quad Fiber attenuation, $\alpha$ & $0.2~\mathrm{dB}\,\mathrm{km}^{-1}$ \\
\quad Detector efficiency, $\eta_d$ & $0.85$ \\
\quad Dark-count probability, $\pdark$ & $10^{-5}$ \\
\quad Reference depolarization, $p_0$ & $0.005$ \\
\quad Reference length, $L_{\mathrm{ref}}$ & $10~\mathrm{km}$ \\[2pt]
\multicolumn{2}{l}{\textit{Memory and control}} \\
\quad Storage time, $\tau$ & $10~\mu\mathrm{s}$ \\
\quad Memory efficiency, $\eta_{\mathrm{mem}}$ & $1$ \\
\quad Calibration time, $T_{2,\mathrm{ref}}$ & $100~\mu\mathrm{s}$ \\
\quad Reference dephasing, $\chi_{\mathrm{ref}}$ & $0.1$ \\
\quad Reference OU amplitude, $\sigma_{\beta,\mathrm{ref}}$ & $5.214\times10^4~\mathrm{rad}\,\mathrm{s}^{-1}$ \\
\quad Correlation ratio, $\tau_c/\tau$ & $[10^{-2},10^2]$ \\
\quad Pulse counts, $\mathcal{M}$ & $\{0,1,2,4,8\}$ \\[2pt]
\multicolumn{2}{l}{\textit{Source and protocol}} \\
\quad Initial signal, $\mu$ & $0.1$ \\
\quad Initial weak decoy, $\nu$ & $0.02$ \\
\quad Selection, $(\pi_\mu,\pi_\nu,\pi_0)$ & $(0.8,0.15,0.05)$ \\
\quad Joint $Z$-basis probability, $s_Z$ & $0.25$ \\
\quad Reconciliation, $f_{\mathrm{EC}}$ & $1.16$ \\[2pt]
\multicolumn{2}{l}{\textit{Optimization and targets}} \\
\quad Signal domain, $\mu$ & $[0.02,1.2]$ \\
\quad Minimum ratio, $\rho_{\min}$ & $\{0.002,0.02,0.10\}$ \\
\quad Upper bound on $\nu/\mu$ & $0.95$ \\
\quad Optical grids, $\mathcal{G}_{\mu,\nu}$ & $300\times55,\ 600\times109$ \\
\quad Target rates, $r$ (bits/gate) & $\{0,10^{-5},10^{-4}\}$ \\
\end{tabular}
\end{ruledtabular}
\end{table}

The analysis uses the phase-randomized source and receiver assumptions of Sec.~\ref{sec:decoy}, including common photon-number yields and error yields across intensities within each basis and the complementary-basis bound on the single-photon phase error. The count-level model includes temporal correlations within a storage interval but assumes independence between gates.

In the nominal model, storage and retrieval are lossless, the pulses are ideal and instantaneous, and the storage time is independent of fiber length. We do not model detector afterpulsing, dead time, detector-resolved double clicks, additional latency, or control overhead.

The inverse-design figures use honest-channel probabilities. We evaluate the stress tests of Appendix~\ref{app:eve} separately, using modified observables, without changing the nominal inverse-design calculations. The statistical analysis concerns the asymptotic rate functional and does not include finite-key penalties for privacy amplification or authentication and provides no composable finite-key guarantee.
\paragraph*{Memory efficiency (complementary model).} To examine storage and retrieval losses, we introduce $\eta_{\mathrm{mem}}$, the product of the write, storage-survival, and read efficiencies. We model them as independent, basis-independent linear losses, with no heralding, additional noise, or saturation. The survival probability becomes
\begin{equation}
\psurv(L;\eta_{\mathrm{mem}})=\eta_d\eta_{\mathrm{mem}}10^{-\alpha L/10}.
\label{eq:etamem}
\end{equation}
This loss is equivalent to an additional fiber length $\Delta L=-10\log_{10}(\eta_{\mathrm{mem}})/\alpha$ in the transmission factor only. The depolarization $q(L)$ is still evaluated at the physical distance $L$. At fixed $L$, we recomputed the gains, error gains, decoy bounds and optimized signed rate for each memory efficiency. We located the threshold by solving $\max_{\mathcal D^{\mathrm{grid}}_{\rho_{\min}}}S-r=0$ over the interval $[0.01,1]$, using the nominal optical grid, and compared CPMG-4 with perfect phase coherence ($p_Z=0$). Photon-number-dependent acceptance could also be compatible with decoy estimation if common to all intensities at fixed photon number, but would require a different receiver model.

\paragraph*{Pulse errors (complementary model).} In a separate sensitivity calculation, we assign each of the $m$ otherwise ideal pulses a stochastic phase flip with probability $\epsilon$ ($0\leq\epsilon\leq1/2$), independent of the other pulse errors and memory dephasing. The total phase-error probability is
\begin{equation}
p_{\mathrm{eff}}^{(m)}=\frac{1-(1-2p_Z^{(m)})(1-2\epsilon)^m}{2}.
\label{eq:pulse_error}
\end{equation}
For $m>0$ and $0\leq p_Z^{(m)}<P_{\mathrm{crit}}<1/2$, the strict target requires
\begin{equation}
\epsilon<\frac12\left[1-\left(\frac{1-2P_{\mathrm{crit}}}{1-2p_Z^{(m)}}\right)^{1/m}\right].
\label{eq:pulse_error_threshold}
\end{equation}
This calculation applies only to independent phase flips, not to general gate infidelity or coherent control errors.

\subsection{Numerical verification and reproducibility}
\label{sec:verification}

We checked the OU segment integral against a recursive evaluation of the same covariance, the photon-number averages against explicit Poisson sums, and the inverse criterion against direct signed-rate calculations. Table~\ref{tab:validation} summarizes the recorded numerical checks, including a separate deterministic implementation of the nominal model and the iid count-level campaign. These are checks of numerical consistency, not experimental validation.

\begin{table}[tbp]
\caption{Numerical verification of the nominal model.
The comparisons assess the consistency of the analytical
expressions, numerical implementations, and optical optimization.}
\label{tab:validation}
\begin{ruledtabular}
\begin{tabular}{lr}
Verification & Result \\
\colrule
OU integral vs.\ recursive evaluation
    & $5.55\times10^{-17}$ \\
Direct vs.\ inverse feasibility
    & 960/960 \\
Independent implementation
    & 960/960 \\
Reduced vs.\ full-grid optimization
    & 36/36 \\
Reproduction of reach boundaries
    & 30 roots \\
Closed-form OU expressions
    & $1.37\times10^{-15}$ \\
Control-map classification
    & 193\,844/193\,844 \\
Full-grid verification of map nodes
    & 120/120 \\
Reach sensitivity to grid resolution
    & $<0.001$ km \\
\end{tabular}
\end{ruledtabular}
\end{table}

The grid refinement assesses stability between the two tested resolutions, and we did not compute the optimum over a continuous domain. The nominal numerical checks and the 176\,000-block campaign preceded the adversarial tests. The checks in Appendix~\ref{app:eve} were run separately and did not alter the nominal calculations.

\section{Results}
\label{sec:results}

\subsection{Residual memory error and noise correlation time}
\label{sec:res_temporal}
\label{sec:res_baseline}

\begin{figure*}[t]
\centering
\includegraphics[width=0.8\textwidth]{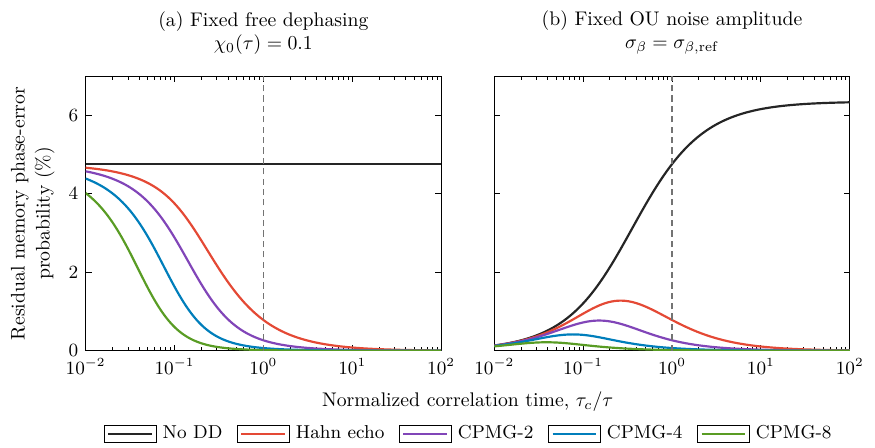}
\caption{Residual memory phase-error probability as a function of normalized noise correlation time for free evolution, Hahn echo, CPMG-2, CPMG-4, and CPMG-8. (a) Calibration (i): fixed free-evolution dephasing exponent $\chi_{\mathrm{ref}}=0.1$. (b) Calibration (ii): fixed OU noise amplitude $\sigma_\beta=\sigma_{\beta,\mathrm{ref}}$. The storage time is $\tau=10~\mu\mathrm{s}$ in both panels. The fixed free-dephasing label denotes $\chi_0(\tau)=\chi_{\mathrm{ref}}$.}
\label{fig:phase}
\end{figure*}

In the nominal phase-only model, the memory enters the decoy-state analysis through the residual phase-flip probability $p_Z$ at the end of the storage interval. Figure~\ref{fig:phase} shows this residual error as a function of the ratio $\tau_c/\tau$ between the noise correlation time and the storage time, for free evolution and for the four DD sequences. The two panels use the two calibrations of Sec.~\ref{sec:calibration}. In panel (a), the noise amplitude is adjusted at each $\tau_c$ so that every memory has the same error without DD, $p_Z=4.76\%$. In panel (b), all memories have the same noise amplitude $\sigma_\beta$, and their error without DD changes with $\tau_c$.

Panel (a) isolates the effect of the pulses, since the free-evolution curve is flat at 4.76\% by the choice of calibration. Its main message is that the same sequence can be almost useless or almost perfect, depending on $\tau_c/\tau$. When the noise is fast ($\tau_c\ll\tau$), all curves approach the free-evolution value. In this limit, the phases acquired between consecutive pulses become effectively uncorrelated, so reversing their signs provides little cancellation (Sec.~\ref{sec:exact_chi}). When the noise is slow ($\tau_c\gg\tau$), it is almost constant during storage, and every tested DD sequence refocuses it nearly completely. Between these limits the suppression grows with $\tau_c$ and with the number of pulses, because a shorter pulse spacing $\tau/m$ cancels noise that decorrelates faster (Sec.~\ref{sec:ou_noise}). At $\tau_c=\tau$, the reference case for the rest of the paper, the residual error is 0.785\% for Hahn echo, 0.268\% for CPMG-2, 0.070\% for CPMG-4 and 0.018\% for CPMG-8. CPMG-4 thus removes 98.5\% of the free-evolution error at this correlation time.

Panel (b) shows what happens when the noise amplitude, instead of the unprotected error, is held fixed. The error without DD now grows with the correlation time, from 0.13\% at $\tau_c/\tau=0.01$ to 6.33\% at $\tau_c/\tau=100$. Fast noise produces little dephasing even without pulses, because its contributions average out during storage, an effect known as motional narrowing. As a result, the curves with DD pass through a maximum, which is 0.42\% for CPMG-4 near $\tau_c/\tau\approx0.08$ and 0.22\% for CPMG-8 near $\tau_c/\tau\approx0.04$. At shorter correlation times motional narrowing keeps the error small, and at longer ones the pulses do. The maximum of CPMG-8 lies at about half the correlation time of the maximum of CPMG-4, in line with its pulse spacing being half as long. Panel (b) therefore shows that a small residual error does not by itself prove that DD is effective, since in this calibration it can come from motional narrowing alone. For this reason the two calibrations are always shown separately, and Secs.~\ref{sec:res_combined} and~\ref{sec:res_finite} use calibration (i).

\subsection{Transfer of memory phase errors to decoy-state key bounds}
\label{sec:res_combined}
\label{sec:res_decoy}

\begin{figure*}[t]
\centering
\includegraphics[width=0.8\textwidth]{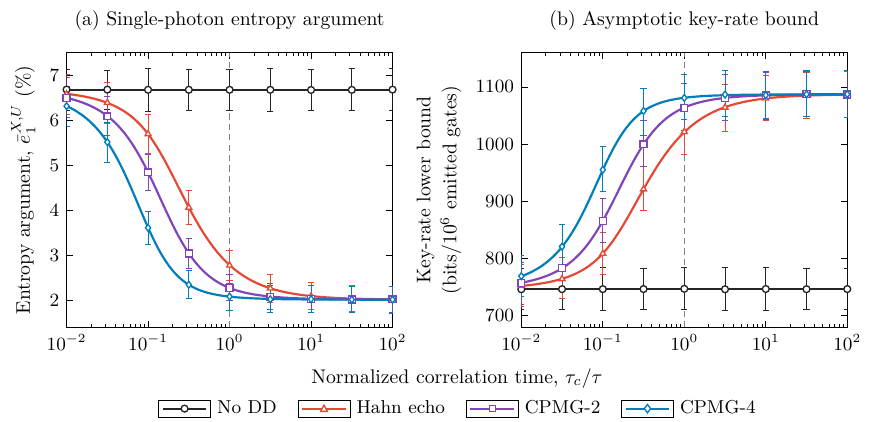}
\caption{Decoy-state performance at $L=49~\mathrm{km}$, $(\mu,\nu)=(0.1,0.02)$, and $\chi_{\mathrm{ref}}=0.1$. (a) Entropy argument $\bar e_1^{X,U}$. (b) Asymptotic key-rate lower bound. Curves are analytical predictions; markers are means of plug-in estimates from 2000 independent count-level blocks of $2\times10^8$ emitted gates each. Error bars span the central 95\% of the block estimates.}
\label{fig:transfer}
\label{fig:ab1}
\end{figure*}

We now follow these residual errors through the decoy-state analysis. Figure~\ref{fig:transfer} shows, at $L=49$~km and as a function of $\tau_c/\tau$, the single-photon phase-error bound that enters the privacy term of Eq.~\eqref{eq:Rgate} [panel (a)] and the resulting key-rate lower bound [panel (b)]. The source is fixed at the initial intensities $\mu=0.1$ and $\nu=0.02$, so the memory is the only quantity that differs between curves.

The error bound in panel (a) has the same shape as the residual error in Fig.~\ref{fig:phase}(a). This is expected, because the bound is an affine function of $p_Z$ [Eq.~\eqref{eq:transfer}]. At $\tau_c=\tau$, CPMG-4 lowers the bound from 6.67\% to 2.08\%. The drop of 4.59 percentage points is approximately the 4.69-point drop in $p_Z$ multiplied by the transfer slope $\kappa=0.980$, as Eq.~\eqref{eq:transfer} predicts. In relative terms, however, the bound falls by only 69\% while $p_Z$ falls by 98.5\%. The reason is that most of the remaining 2.08\% is the intercept $e_{\mathrm{base}}=2.01\%$ of Eq.~\eqref{eq:app_transfer_coeffs}, which comes from fiber depolarization, background detections and the looseness of the decoy-state estimator. Phase-only control cannot reduce this part of the bound.

Panel (b) shows the effect on the key. At $\tau_c=\tau$, the key-rate lower bound increases from 747 to 1081 bits per million gates, a gain of 45\%. Since the gains, the yield bound and the $Z$-basis error do not depend on the sequence, the reconciliation term is the same for all curves, and the whole increase comes from a smaller privacy-amplification cost.

The markers in both panels are count-level Monte Carlo estimates, and they reproduce the analytical curves. At $\tau_c=\tau$ the mean bounds are 6.674\% and 2.083\%, and the mean rates are 747 and 1081 bits per million gates. For all 36 combinations of sequence and correlation time, the analytical value lies within the central 95\% of the block estimates.

\subsection{Optical source optimization and key-rate performance}
\label{sec:res_finite}

\subsubsection{Dependence of signal intensity on memory dephasing}

\begin{figure*}[t]
\centering
\includegraphics[width=0.8\textwidth]{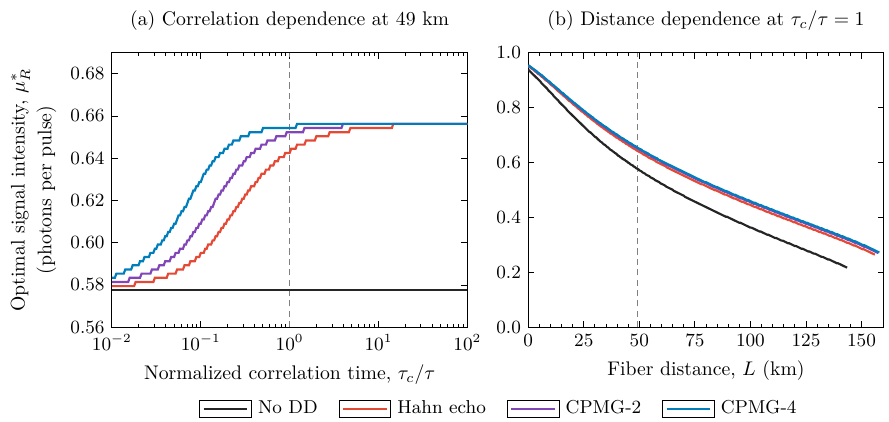}
\caption{Signal intensity $\mu_R^*$ maximizing the asymptotic key-rate lower bound on the common optical grid with $\rho_{\min}=0.002$. (a) Correlation-time dependence at $L=49~\mathrm{km}$. (b) Distance dependence at $\tau_c=\tau$. The vertical scales differ between panels. Only configurations with a positive optimized lower bound are shown. Some curves overlap because the grid optima coincide.}
\label{fig:source}
\label{fig:ab3}
\end{figure*}

The comparison of Fig.~\ref{fig:transfer} uses the same source for all control sequences, isolating the effect of DD. Since the optimal signal intensity depends on the memory error [Eq.~\eqref{eq:mu_opt}], we also optimize the intensities separately for each memory. Figure~\ref{fig:source} shows the signal intensity $\mu_R^*$ that maximizes the rate on the common optical grid, as a function of the correlation time at 49~km [panel (a)] and of the distance at $\tau_c=\tau$ [panel (b)].

Both panels show that a smaller memory error raises the optimal signal intensity. At 49~km and $\tau_c=\tau$, the optimum increases from 0.5775 without DD to 0.6425, 0.6524 and 0.6543 with Hahn echo, CPMG-2 and CPMG-4. In panel (a), the curves merge at short correlation times, where all sequences leave almost the same error [Fig.~\ref{fig:phase}(a)], and CPMG-2 and CPMG-4 also coincide at $\tau_c/\tau=100$, where both errors are negligible. Panel (b) shows that the optimum decreases with distance. Between 100 and 140~km, for example, it falls from 0.363 to 0.231 without DD and from 0.459 to 0.335 with CPMG-4. Both trends are consistent with the approximation in Eq.~\eqref{eq:mu_opt}. A smaller memory error increases the single-photon privacy term and favors a larger $\mu$, whereas the fiber depolarization, which grows with distance, increases the reconciliation cost and favors a smaller one.

For the reported positive-rate optima, the weak decoy lies at the lower edge of the allowed ratio, $\nu_R^*=0.002\,\mu_R^*$. This follows from the monotonicity of the asymptotic bounds in $\nu$ (Appendix~\ref{app:nu_monotonic}). Such a weak decoy is optimal only for the asymptotic rate, and Sec.~\ref{sec:disc_source} discusses why it may be a poor choice for finite blocks.

\subsubsection{Comparison under matched source optimization}

\begin{figure*}[t]
\centering
\includegraphics[width=0.8\textwidth]{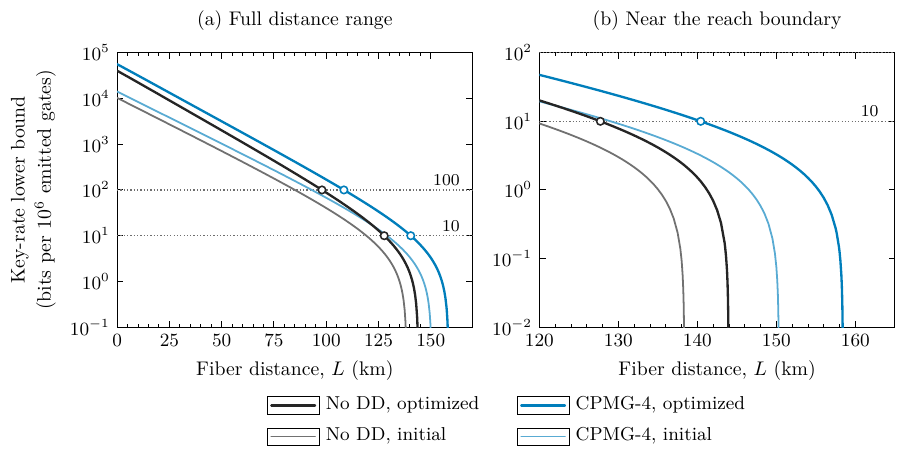}
\caption{Asymptotic key-rate lower bound as a function of fiber length for free evolution and CPMG-4 at $\tau_c=\tau=10~\mu\mathrm{s}$ and $\chi_{\mathrm{ref}}=0.1$. The darker curves represent independently optimized source intensities over the common optical domain, and the lighter curves represent the initial intensities $\mu=0.1$ and $\nu=0.02$. Horizontal dotted lines indicate target rates of ten and one hundred bits per million emitted gates. (a) Full distance range. (b) Region near the reach boundaries. Zero rates are omitted from the logarithmic representation.}
\label{fig:rate}
\label{fig:ab2}
\end{figure*}

Figure~\ref{fig:rate} shows the key rate as a function of distance for free evolution and CPMG-4 at $\tau_c=\tau$, both with the initial intensities (lighter curves) and with intensities optimized separately for each memory (darker curves).

Source optimization raises the rate at 49~km from 747 to 2127 bits per million gates without DD and from 1081 to 3344 with CPMG-4. The relative advantage of CPMG-4 therefore grows from 45\% to 57\% when each memory uses its own best source. The advantage persists at long distance, where the optimized rates are 87 and 168 bits per million gates at 100~km and 1.5 and 10.4 at 140~km. For a strictly positive rate, CPMG-4 extends the reach from 138.3 to 150.3~km with the initial intensities and from 144.0 to 158.4~km with optimized ones.

Table~\ref{tab:ab2} extends this comparison to the three target rates and to four source constraints. These are the fixed initial source and optimized sources with three different lower bounds $\rho_{\min}$ on the intensity ratio $\nu/\mu$.

\begin{table}[tbp]
\caption{Reach boundaries under different optical constraints. Fixed denotes $(\mu,\nu)=(0.1,0.02)$; otherwise, both sources are independently optimized with $\nu/\mu\geq\rho_{\min}$. Targets $10^6r$ are in bits per million emitted gates. Distances are in kilometers and rounded independently.}
\label{tab:ab2}
\begin{ruledtabular}
\begin{tabular}{lrrrr}
$\rho_{\min}$ & $10^6r$ & No DD & CPMG-4 & $\Delta L$ \\
\colrule
Fixed & 0 & 138.34 & 150.32 & 11.97 \\
& 10 & 119.18 & 129.02 & 9.84 \\
& 100 & 85.01 & 93.07 & 8.07 \\[2pt]
0.002 & 0 & 143.95 & 158.42 & 14.47 \\
& 10 & 127.72 & 140.42 & 12.70 \\
& 100 & 97.96 & 108.45 & 10.49 \\[2pt]
0.02 & 0 & 143.77 & 158.27 & 14.51 \\
& 10 & 127.52 & 140.26 & 12.75 \\
& 100 & 97.74 & 108.28 & 10.54 \\[2pt]
0.10 & 0 & 142.97 & 157.64 & 14.67 \\
& 10 & 126.66 & 139.59 & 12.92 \\
& 100 & 96.81 & 107.57 & 10.77 \\
\end{tabular}
\end{ruledtabular}
\end{table}

With the nominal bound $\rho_{\min}=0.002$, CPMG-4 adds 14.5~km for a positive rate, 12.7~km for ten bits per million gates and 10.5~km for one hundred. A stricter bound on the ratio shortens both reaches only slightly. With $\nu/\mu\geq0.10$, for example, the reaches for ten bits per million gates are 126.7 and 139.6~km. The gain from memory control thus remains positive for every constraint and every target, even when the unprotected memory is optimized over the same domain. These reaches are also stable under grid refinement, since going from a $300\times55$ to a $600\times109$ grid changes the six reach boundaries for $\rho_{\min}=0.002$ (two controls, three targets) by less than $4\times10^{-4}$~km.

\subsection{Cryptographic phase-error budget and inverse control selection}
\label{sec:res_inverse}

\subsubsection{Residual phase-error threshold}

\begin{figure*}[t]
\centering
\includegraphics[width=0.8\textwidth]{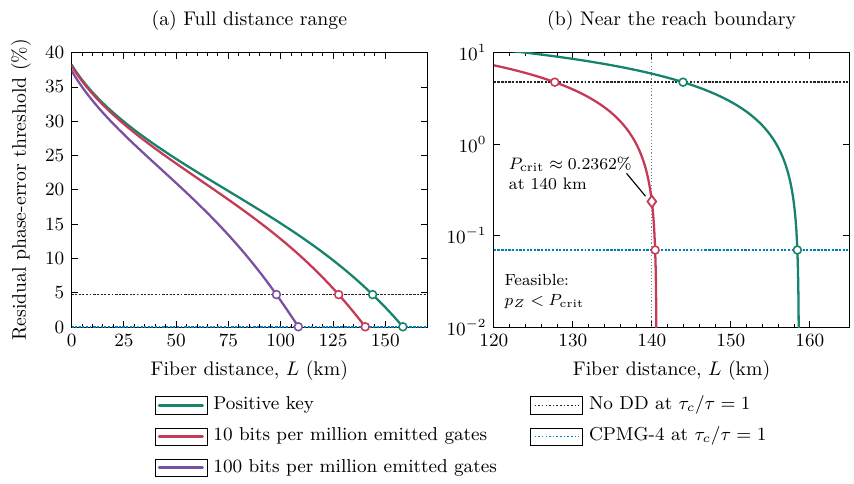}
\caption{Residual memory phase-error threshold after optical source optimization for targets of zero, ten, and one hundred bits per million emitted gates. Horizontal dotted lines indicate the residual phase errors obtained under free evolution and CPMG-4 at $\tau_c=\tau$. (a) Full distance range. (b) Region near the long-distance reach boundaries with a logarithmic vertical scale. Open circles mark equality between the residual error of a control sequence and the budget. The open diamond marks the ten-bit target budget at 140~km, distinct from a reach boundary. Strict feasibility requires $p_Z<P_{\mathrm{crit}}$. The curves end at the limits of positive phase-error budgets; panel (b) displays only the visible positive thresholds on its logarithmic scale.}
\label{fig:budget}
\end{figure*}

The previous sections ask how much a given sequence improves the key. The inverse question is how small the residual error must be for a prescribed target rate. Figure~\ref{fig:budget} answers it by showing the phase-error budget $P_{\mathrm{crit}}(L;r)$ of Eq.~\eqref{eq:optimized_budget} as a function of distance, for target rates of zero, ten and one hundred bits per million emitted gates. A memory meets the target when its residual error lies below the budget curve. The horizontal lines mark the residual errors of free evolution and CPMG-4 at $\tau_c=\tau$, so the distance at which a line crosses a budget curve is the reach of that memory for that target.

The budget decreases with distance over the sampled range, and it is nonincreasing in the target rate, because a higher target leaves less room for the privacy penalty caused by phase errors. Table~\ref{tab:phasebudget} lists the values at selected distances. At 120~km the budget is 10.9\% for a positive rate and 7.3\% for ten bits per million gates, and at 140~km these values fall to 5.9\% and 0.236\%. For one hundred bits per million gates no budget exists at 140~km, because even with perfect phase coherence the rate stays below that target.

\begin{table}[tbp]
\caption{Optimized phase-error budgets $P_{\mathrm{crit}}(L;r)$ expressed as percentages. Targets $10^6r$ are in bits per million emitted gates. The symbol $\varnothing$ denotes the absence of a strictly feasible physical phase-error probability.}
\label{tab:phasebudget}
\begin{ruledtabular}
\begin{tabular}{rrrr}
 & \multicolumn{3}{c}{Target $10^6r$} \\
$L$ (km) & 0 & 10 & 100 \\
\colrule
49  & 24.721 & 24.066 & 21.290 \\
80  & 18.917 & 17.507 & 11.728 \\
100 & 15.134 & 12.851 & 3.878 \\
120 & 10.930 & 7.276 & $\varnothing$ \\
130 & 8.546 & 3.967 & $\varnothing$ \\
140 & 5.895 & 0.236 & $\varnothing$ \\
150 & 2.905 & $\varnothing$ & $\varnothing$ \\
\end{tabular}
\end{ruledtabular}
\end{table}

The source that attains the budget is not, in general, the source that maximizes the rate of a particular sequence. At 140~km and ten bits per million gates, the budget is attained at $\mu=0.331$ and $\nu=6.6\times10^{-4}$, whereas the rate with CPMG-4 is maximized at $\mu_R^*=0.335$. The two optima differ because they refer to different memory errors. The budget-maximizing source is the best source for a memory whose error equals the budget, since at that error its rate is exactly $r$ and any source with a higher rate would have a larger threshold. The CPMG-4 optimum refers to the smaller error of 0.070\%, for which Eq.~\eqref{eq:mu_opt} favors a slightly larger $\mu$. Like the rate optima, this source is optimal only for the asymptotic rate. With it, one million emitted gates give only about 0.41 expected weak-decoy detections in the $X$ basis, of which about 0.03 are genuine in the model, and the probability of observing no weak-decoy detection in the \(X\) basis at all is about 0.66. The block sizes found at 49~km in Sec.~\ref{sec:res_statistics} therefore do not apply to this operating point.

The budget can also be written as a requirement on the coherence of the memory. For $0<P_{\mathrm{crit}}<1/2$, inverting Eq.~\eqref{eq:pz_chi} gives the critical dephasing exponent
\begin{equation}
\chi_{\mathrm{crit}}
=
-\ln\left(1-2P_{\mathrm{crit}}\right),
\label{eq:critical_dephasing}
\end{equation}
and the coherence at the end of the storage interval must satisfy
\begin{equation}
e^{-\chi_m}
>
1-2P_{\mathrm{crit}}.
\label{eq:coherence_requirement}
\end{equation}
For $P_{\mathrm{crit}}>1/2$ the entire physical phase-error interval is feasible, and at $P_{\mathrm{crit}}=1/2$ only the endpoint is excluded. For $P_{\mathrm{crit}}\le0$ no physical phase error satisfies the target. At 140~km and ten bits per million gates, $\chi_{\mathrm{crit}}=4.74\times10^{-3}$, so the coherence factor must exceed about 0.9953. For OU noise with $\tau_c=\tau$, Eq.~\eqref{eq:app_sigma_max} turns this condition into an upper bound on the RMS noise amplitude, which must stay below about $1.135\times10^4$~rad/s without DD and $9.601\times10^4$~rad/s with CPMG-4. The four pulses therefore raise the tolerable noise amplitude by a factor of 8.46.

The inverse criterion was checked against a direct calculation of the rate. It agrees in all 960 test configurations of the main code and in 960 further seeded comparisons made with a separate implementation, and four direct numerical inversions of the rate reproduce the threshold within $10^{-8}$.

\subsubsection{Minimum tested pulse count}

\begin{figure*}[t]
\centering
\includegraphics[width=0.8\textwidth]{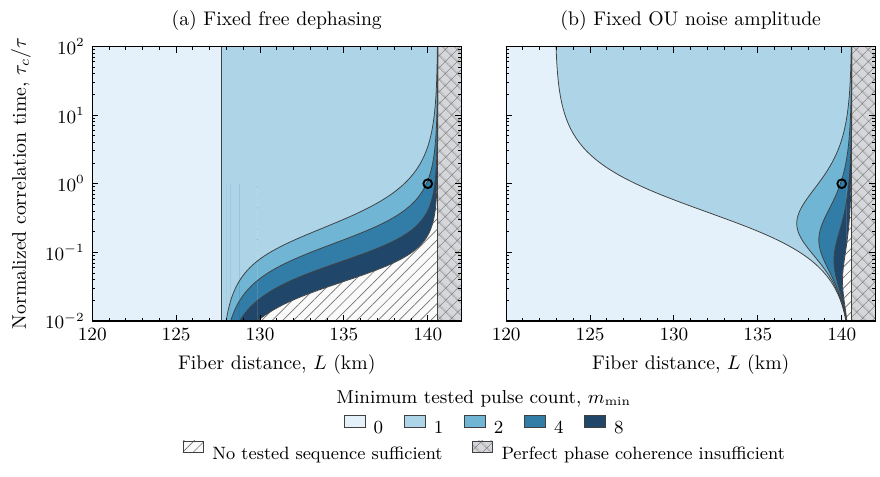}
\caption{Minimum tested pulse count $m_{\min}$ sufficient to exceed $r=10^{-5}$ bits per emitted gate within $\mathcal{M}=\{0,1,2,4,8\}$. (a) Calibration (i), fixed free-evolution dephasing. (b) Calibration (ii), fixed OU noise amplitude. The additional categories distinguish insufficient tested control from infeasibility even at $p_Z=0$. Open markers indicate $L=140~\mathrm{km}$ and $\tau_c=\tau$.}
\label{fig:control}
\end{figure*}

Once the budget is known, choosing a control reduces to comparing its residual error with the budget. The smallest number of pulses whose error lies below the budget is the minimum tested pulse count $m_{\min}$ of Eq.~\eqref{eq:minimum_control}. Figure~\ref{fig:control} maps $m_{\min}$ over distance and correlation time for a target of ten bits per million gates, in calibration (i) [panel (a)] and calibration (ii) [panel (b)].

In calibration (i), fewer pulses are needed as the correlation time grows, and at short correlation times DD extends the reach only slightly beyond free evolution, as expected from Fig.~\ref{fig:phase}(a). Table~\ref{tab:controlselection} gives the residual errors and optimized rates at the point marked in both maps, $L=140$~km and $\tau_c=\tau$. Free evolution, Hahn echo and CPMG-2 exceed the budget of 0.236\% there, whereas CPMG-4 and CPMG-8 stay below it. Among the mapped sequences, CPMG-4 is therefore the one with the fewest pulses that meets the target, with a phase-error margin of approximately 0.17 percentage points.

\begin{table}[tbp]
\caption{Residual phase errors and optimized key-rate lower bounds at $L=140~\mathrm{km}$, $\tau_c=\tau$, and $\rho_{\min}=0.002$. Feasibility requires $R_{\mathrm{opt}}^{(m)}>10^{-5}$ bits per emitted gate, equivalently $p_Z^{(m)}<P_{\mathrm{crit}}\simeq0.2362\%$. CPMG-3 is a complementary configuration with net-rotation compensation.}
\label{tab:controlselection}
\begin{ruledtabular}
\begin{tabular}{lrrc}
Sequence & $p_Z^{(m)}$ (\%) & $10^6R_{\mathrm{opt}}^{(m)}$ & Feasible \\
\colrule
No DD & 4.75813 & 1.517 & No \\
Hahn & 0.78537 & 8.739 & No \\
CPMG-2 & 0.26756 & 9.926 & No \\
CPMG-3 & 0.12081 & 10.274 & Yes \\
CPMG-4 & 0.06978 & 10.397 & Yes \\
CPMG-8 & 0.01763 & 10.522 & Yes \\
\end{tabular}
\end{ruledtabular}
\end{table}

This answer depends on which sequences are admitted. CPMG-3 with compensated net rotation, which is not included in the maps, leaves 0.121\% and gives 10.27 bits per million gates, so it also meets the budget. The required control also changes with the correlation time. At the same distance, no tested sequence suffices at $\tau_c/\tau=0.1$, whereas a single Hahn echo suffices at $\tau_c/\tau=10$.

Calibration (ii) gives a different picture at short correlation times. A region appears there in which no control is needed, because motional narrowing already makes the unprotected error small. At $\tau_c/\tau=0.01$, for instance, free evolution gives 10.24 bits per million gates at 140~km. At $\tau_c/\tau=0.1$, CPMG-8 is the first sequence that meets the target, with 10.21 bits per million gates. At $\tau_c=\tau$ the two maps coincide, because the two calibrations agree there.

The maps also show where better phase protection stops helping. At $\tau_c=\tau$, the reach for this target is 140.42~km with CPMG-4, 140.55~km with CPMG-8 and 140.60~km with perfect phase coherence ($p_Z=0$). Beyond 140.60~km, no reduction of $p_Z$ can reach the target. The optical constraints impose a limit of the same kind, since with $\nu/\mu\geq0.10$, even with $p_Z=0$ the optimized rate is only 9.785 bits per million gates at 140~km. Each point of the maps therefore falls into one of four classes, namely no control needed, control needed, tested controls insufficient, and target out of reach even with perfect phase coherence.

These classifications agree with a direct calculation of the reach at all 193\,844 map nodes (both calibrations and both targets), and a check with the full optical grid at 120 nodes found no discrepancy. Once computed at a given distance and target, the budget can thus be reused to assess each sequence and correlation time without repeating the source optimization.

\subsubsection{Complementary memory requirements}
\label{sec:memory_screening}

The nominal calculations assume a lossless memory and ideal pulses. We relax each assumption separately at the same operating point ($L=140~\mathrm{km}$, $r=10^{-5}$, $\tau_c=\tau$, nominal optical domain). With the linear memory loss of Eq.~\eqref{eq:etamem}, the full rate is recomputed at fixed physical distance. The target then requires a memory efficiency above $97.4848\%$ with CPMG-4, and above $96.4567\%$ even with perfect phase coherence. At $\eta_{\mathrm{mem}}=0.9$, even with $p_Z=0$, the optimized rate is only 8.972 bits per million gates. With unit efficiency, the independent pulse errors of Eq.~\eqref{eq:pulse_error_threshold} must stay below a phase-flip probability of $\epsilon=0.04172\%$ per pulse for CPMG-4. Each threshold assumes that the other imperfection is absent, so the two cannot be combined into a joint tolerance to loss and pulse errors.

For a memory described by the effective phase channel, the budget can also be applied directly to a measured or assumed coherence envelope, without fitting OU parameters. For a memory operated without DD whose free-induction envelope is $W(t)=\exp[-(t/T_2^*)^\gamma]$, with $\gamma>0$ and $1/e$ time $T_2^*$, the target requires $T_2^*>\tau\chi_{\mathrm{crit}}^{-1/\gamma}$. For the same target and unit memory efficiency, this condition becomes $T_2^*>2.112$~ms for an exponential envelope ($\gamma=1$) and $T_2^*>145.31~\mu$s for a Gaussian envelope ($\gamma=2$).

\subsection{Statistical resources for positive key-rate estimation}
\label{sec:res_statistics}

\begin{figure*}[tbp]
\centering
\includegraphics[width=0.6\textwidth]{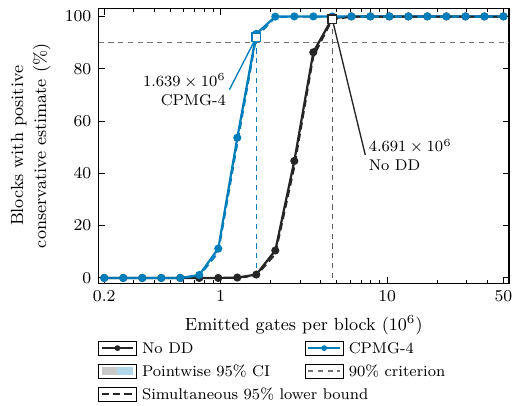}
\caption{Frequency of positive conservative evaluations at $L=49~\mathrm{km}$, $\tau_c=\tau$, $\mu=0.568$, and $\nu=0.08$. Each point represents 4000 independent count-level blocks. Shading denotes pointwise 95\% Clopper--Pearson intervals; dashed curves denote simultaneous 95\% lower confidence bounds over the 44 configurations. The horizontal dashed line indicates the 90\% criterion. Square markers identify the first sampled sizes satisfying that criterion with the simultaneous lower bound.}
\label{fig:statistics}
\label{fig:ab4}
\end{figure*}

The rates above are asymptotic. In a block of finite size the gains are estimated from counts, and the conservative estimate of Sec.~\ref{sec:finite} can be zero even when the asymptotic rate is positive. Figure~\ref{fig:statistics} shows the fraction of blocks that give a positive conservative estimate as a function of the block size, at 49~km and $\tau_c=\tau$, with the same fixed source ($\mu=0.568$, $\nu=0.08$) for both memories.

The fraction of positive blocks generally grows with the block size, and the protected memory reaches the 90\% criterion at a smaller size. Without DD, the first sampled block size whose simultaneous lower confidence bound reaches 90\% is $4.69\times10^6$ gates, with 3974 of 4000 blocks positive. With CPMG-4 it is $1.64\times10^6$ gates, with 3733 of 4000 blocks positive, a reduction of approximately 65\% on the sampled grid (Table~\ref{tab:statisticalresources}).

\begin{table}[tbp]
\caption{First sampled block sizes for which the simultaneous 95\% lower confidence bound on the probability of a positive conservative rate estimate reaches 90\%. Each configuration uses 4000 independent blocks.}
\label{tab:statisticalresources}
\begin{ruledtabular}
\begin{tabular}{lrr}
Quantity & No DD & CPMG-4 \\
\colrule
Emitted gates ($10^6$) & 4.691 & 1.639 \\
Positive blocks & 3974 & 3733 \\
Observed frequency (\%) & 99.35 & 93.33 \\
Simultaneous lower bound (\%) & 98.86 & 92.04 \\
\end{tabular}
\end{ruledtabular}
\end{table}

Since the source, the detectors, the intensity probabilities and the distance are the same for both memories, the difference comes from the memory alone. A larger asymptotic rate leaves more margin above zero when the gains are estimated from finite counts. These block sizes characterize this particular estimator under the iid model. They are not the minimum block length for composable finite-key security (Sec.~\ref{sec:disc_hw}).

\section{Discussion}
\label{sec:discussion}

\subsection{Temporal correlations and memory characterization}

Figures~\ref{fig:phase} and~\ref{fig:control} show that the control needed for a cryptographic target depends on more than the unprotected coherence at the storage time. In calibration (i), every memory has the same $p_Z^{(0)}$ at $\tau$, yet the residual errors under DD differ because the accumulated phase depends on how the noise is correlated in time. This spectral dependence of DD is well known~\cite{cywinski2008,biercuk2011}. At fixed pulse count, the suppression weakens as the noise correlation time drops below the pulse spacing, while slowly varying fluctuations are refocused efficiently. Calibration (ii) adds a caution for experiments: a small residual error may come from motional narrowing of fast noise, with DD contributing little.

For memory characterization, the parameter $T_{2,\mathrm{ref}}$ fixes $\chi_0(\tau)=\chi_{\mathrm{ref}}$ at the storage time, not the $1/e$ time of the OU coherence envelope. A single free-evolution coherence measurement is therefore insufficient to predict the response to a pulse sequence. Noise spectroscopy with DD filter functions~\cite{alvarez2011,bylander2011} provides the missing information. When the memory admits the effective phase-flip description used here, a simpler option is to measure the coherence factor $W_m(\tau)=1-2p_Z^{(m)}$ of the candidate sequence and compare it directly with the budget. The criterion then requires no OU fit, provided the other rate parameters remain unchanged by the control.

\subsection{Coupling between memory control and decoy-state estimation}\label{sec:disc_source}

Memory dephasing affects the key through the asymmetry between the two BB84 bases: an effective $Z$ error flips outcomes in the $X$ basis and leaves $Z$ outcomes intact. Under the nominal channel assumptions, Eq.~\eqref{eq:transfer} is then an affine relation between $p_Z^{(m)}$ and the raw single-photon error bound at fixed source intensities. The gains and the $Z$-basis reconciliation term are then the same for every sequence. The rate itself responds nonlinearly, through the binary entropy of the privacy term. The different reductions in memory error and single-photon error bound in Fig.~\ref{fig:transfer} reflect a nonzero error floor. Fiber depolarization, background detections and the looseness of the decoy-state estimator contribute to this floor even when $p_Z=0$.

Figures~\ref{fig:source} and~\ref{fig:rate} separate the benefit of memory control from that of changing the optical intensities. The rate-maximizing signal intensity depends on the residual phase error, so a comparison with an unoptimized free-evolution reference would mix the two effects. With both sources optimized over the same domain, the advantage of CPMG-4 at 49~km grows from $44.78\%$ at the initial intensities to $57.20\%$, and the gain in reach remains for each of the three lower bounds on $\nu/\mu$ in Table~\ref{tab:ab2}. The benefit of control is therefore measured against an equally optimized receiver with the same storage requirement.

The asymptotic optimum places the weak decoy at the lower edge of the allowed domain, as expected from vacuum-plus-weak-decoy estimation~\cite{ma2005practical}. For a finite acquisition block this choice can be poor. At the budget-maximizing configuration at 140~km, fewer than one weak-decoy $X$ detection is expected per million emitted gates, most of them background clicks, and the block-size estimates at 49~km cannot be extrapolated to this operating point. Operational intensities have to be chosen with the statistical uncertainty in view. The rate-maximizing and budget-maximizing sources also differ in general, because the first optimization fixes the memory error and the second fixes the target rate.

\subsection{Inverse design and control feasibility}

The combined model turns the choice of a control sequence into a feasibility problem. For a distance $L$ and a target $r$, the optimized budget of Eq.~\eqref{eq:optimized_budget} sets an upper boundary on the admissible residual phase error without reference to any particular sequence. Equation~\eqref{eq:minimum_control} compares each candidate with that boundary. The separation rests on the invariance of the gains and of the $Z$-basis error under phase-only control, and on the domain of the inverse criterion stated in Sec.~\ref{sec:inverse_theory}.

Figures~\ref{fig:budget} and~\ref{fig:control} illustrate the resulting control requirements. At 140~km and $r=10^{-5}$ bits per emitted gate, the residual phase error has to stay below $P_{\mathrm{crit}}\simeq0.2362\%$. With the unprotected error fixed at $4.7581\%$, the decision changes with the correlation time: no sequence of the main family meets the budget at $\tau_c/\tau=0.1$, CPMG-4 is the lowest-pulse-count option in the main family that meets the budget at $\tau_c=\tau$, and a Hahn echo is enough at $\tau_c/\tau=10$. The unprotected coherence alone could not have predicted these decisions. The CPMG-3 calculation of Sec.~\ref{sec:res_inverse} shows that the minimum pulse count also depends on which sequences are admitted. It is a minimum over the tested family, with pulse timings and control energy left out of the optimization.

The criterion also distinguishes insufficient phase suppression from a target that phase control alone cannot reach. At the same distance and target, the constraint $\nu/\mu\geq0.10$ lowers the best rate with $p_Z=0$ to 9.785 bits per million emitted gates, so in that optical domain even perfect phase coherence is insufficient. Without a positive budget, reducing memory dephasing may improve the rate but cannot make it exceed the target. Other system parameters or the allowed optical domain must change, or a different justified rate bound must be used.

Memory-coherence requirements were derived earlier for memory-assisted QKD, including measurement-device-independent architectures~\cite{abruzzo2014memory,panayi2014}, and Li \emph{et al.}~\cite{li2021memory} analyzed decoy-state BB84 with a heralded memory. The present formulation links an optically optimized budget for a prescribed, possibly nonzero rate to the choice of control according to the temporal structure of the memory noise. The result is a test of whether a given phase protection is enough under a common optical model.

\subsection{Implications for hardware and statistical resources}
\label{sec:disc_hw}

For a budget in the range $0<P_{\mathrm{crit}}<1/2$, Eq.~\eqref{eq:coherence_requirement} sets a strict lower bound on the coherence at the end of the storage interval and, for a characterized OU environment, an upper bound on the noise amplitude. If the coherence envelope of a memory is known as a function of storage time, the same criterion gives the admissible storage intervals, as long as the other terms of the rate functional do not change with the storage time. A maximum network latency is a different quantity, since it depends also on the timing and architecture of the network.

The sensitivity calculations in Sec.~\ref{sec:memory_screening} show why phase protection alone is not a sufficient hardware specification. At 140~km, CPMG-4 meets the ten-bit target in the nominal model, yet a memory efficiency of 90\% makes that target unattainable even at $p_Z=0$. The efficiency and per-pulse phase-error thresholds were obtained separately and do not define a joint tolerance to loss and control errors.

In our model, storage is imposed on the receiver before the final measurement, and the heralding or synchronization operation that would require it is left unspecified. A conventional BB84 receiver that can measure on arrival has no reason to store the state. The rate and reach improvements reported here therefore compare control strategies for a receiver that must store, and they are no argument for adding a memory to a memoryless link. Converting them to bits per second needs a timing model for emission, memory occupancy, loading, retrieval and control overhead, because the storage interval alone does not fix the emission rate.

Figure~\ref{fig:statistics} shows a second consequence of phase protection. A larger privacy term raises the asymptotic rate further above zero, so a positive conservative estimate becomes more likely when the gains are estimated from finite counts. Under the iid model, CPMG-4 lowers the first sampled block size that meets the statistical criterion by $65.07\%$. This number refers to the chosen estimator and block-size grid. Establishing a minimum finite-key block length would require a finite-key proof. Translating block sizes into acquisition times would also require a timing model.

\subsection{Security interpretation and limitations}
\label{sec:limitations}

The asymptotic vacuum-plus-weak-decoy bounds of Sec.~\ref{sec:decoy} rest on established security arguments~\cite{lo2005,ma2005practical,shor2000,scarani2009}. Applying them to observed data requires the hypotheses of the chosen proof: a phase-randomized source, states that are indistinguishable across intensity settings at fixed photon number, authenticated classical communication, and a receiver for which the complementary-basis estimate of the single-photon phase error holds. We treat the memory and its control as trusted parts of Bob's receiver. The phase-error inference assumes a basis-independent acceptance map followed by a BB84 qubit measurement, or another receiver reduction justified by the proof. Beaudry \emph{et al.}~\cite{beaudry2008} constructed such reductions for specific measurements with post-processing. For an optical memory with arbitrary inputs, including multiphoton detections and the signal-priority rule for simultaneous background and genuine clicks, we have not established such a reduction.

The nominal observables are generated without an explicit eavesdropping strategy. Eve can reduce the key rate or prevent key generation by disrupting the channel, and a low error rate or an anomalous gain proves neither her presence nor her absence. A key can be extracted only when an applicable security analysis of the observed data allows it, and that analysis needs no model of the attack. The inverse problem differs in this respect. Its coefficients $e_{\mathrm{base}}$ and $\kappa$ are computed for the nominal channel and may change when an adversary changes the gains and error gains, so the budgets describe predicted performance under that channel. Composable finite-key security would require a dedicated treatment of finite-sample phase estimation, reconciliation, privacy amplification and authentication~\cite{curras2020finitekey}, which we do not attempt here.

The physical model assumes unit storage and retrieval efficiency, ideal instantaneous pulses and a stationary Gaussian OU environment with one correlation time. Memory loss can change the gains and yields, and pulse-induced bit errors can change the reconciliation term. If these effects depend on the control sequence, a common phase-only budget is not generally valid. Detector afterpulsing, dead time, basis-dependent detection efficiency and detector-resolved double clicks are absent from the model, and the fiber is described by effective attenuation and depolarization, without polarization-mode dispersion or tracking. Correlations in time enter within a storage interval through the OU calculation, while the count-level Monte Carlo treats successive gates as independent. Its agreement with the analytical probabilities therefore checks internal statistical consistency. A multi-round noise trajectory, or a specific experimental platform, would need its own test.

The memory model describes a receiver with an imposed wait and leaves out the operation that imposes it, such as a herald or a Bell-state measurement. A heralded memory can lower the error rate by rejecting background clicks in empty gates~\cite{li2021memory}, while the wait itself adds phase errors. Our model contains only the second effect and cannot predict the balance between the two. Energy relaxation ($T_1$), which also produces errors in the $Z$ basis, and coherent pulse errors, which add in amplitude, are outside the phase-channel description, so $p_Z$ measures phase loss and not the full infidelity of the memory. The linear-loss model of Eq.~\eqref{eq:etamem} changes the optical transmission at fixed physical distance, and random storage times enter only through the mean memory error under the conditions of Eq.~\eqref{eq:random_wait}.

\subsection{Adversarial stress tests and operational interpretation}
\label{sec:eve_discussion}

The two scenarios of Appendix~\ref{app:eve} and Fig.~\ref{fig:eve_tests} separate the roles of decoy-state estimation and memory control. At 77~km, a PNS-inspired common photon-number yield profile leaves the signal gain and both signal-basis errors unchanged and lowers the weak-decoy gain from $5.00160\times10^{-4}$ to $1.13273\times10^{-4}$ (77.35\%). The lower bound on the single-photon yield falls from 2.4499\% to zero, and with it the predicted rate, which was 158.63 bits per million emitted gates. A diagnostic based on the signal alone would see no change. The weak-decoy statistics reveal that the estimator can no longer certify a positive single-photon yield, although they identify neither PNS as such nor individual compromised detections.

In the second scenario, a basis-symmetric intercept-resend-type disturbance acts on the effective genuine qubit at 49~km. At an effective mixture weight of 0.25 the predicted rate is zero without DD and 122.02 bits per million gates with CPMG-4. The signed functional crosses zero at effective mixture weights of 0.2209 and 0.2903, respectively. Strictly between these roots, CPMG-4 retains a positive predicted rate while the unprotected rate vanishes. This interval is specific to the mixture, fixed intensities and receiver assumptions, and the roots are not general limits on tolerable fractions of attacked pulses. Because both the error intercept and the reconciliation cost change with the mixture weight, the nominal budget cannot be carried over to this channel.

Operationally, Alice and Bob work with the numbers of emitted gates, detections and wrong detections in each announced intensity and basis class. The wrong-detection counts come from a specified sampling or reconciliation procedure, and the information it discloses must be accounted for. From these counts Alice and Bob estimate $Q_a^b$ and $T_a^b$ and bound the single-photon contribution and its phase error conservatively, without needing to know which interaction took place. A deviation from a calibrated reference may justify an investigation, but attenuation drift, imperfect modulation, changes in the memory and detector noise also produce deviations, and the absence of a deviation does not exclude an adversary. An applicable security proof turns the conservative estimates into an extractable key length, with authenticated reconciliation, verification and privacy amplification, and the protocol aborts when no positive secure length can be justified.

Local DD in Bob's trusted receiver cannot remove information that Eve already holds. For any local completely positive trace-preserving map $\mathcal E_B$ on Bob's subsystem, the unconditional marginal $\mathrm{Tr}_B[(\mathcal E_B\otimes\mathcal I_E)(\rho_{BE})]=\rho_E$ is unchanged (Appendix~\ref{app:eve}), whereas conditional states after measurement and public announcements are a separate question. In this model DD reduces the phase noise that Bob's receiver adds, and with it the privacy penalty in the estimator, and the two stress tests illustrate this distinction. Security against general optical attacks, side channels, detector manipulation, memory leakage or denial of service is outside their scope~\cite{xu2020realistic}.

\subsection{Extensions of the inverse criterion}

Extensions beyond the present sensitivity models include finite-duration pulses, coherent control errors, sequence-dependent memory loss, and correlations between rounds. If the control changes the gains or the $Z$-basis reconciliation term, the rate functional must be recomputed for each sequence, and a common phase-only budget is then not generally available. A composable finite-key analysis and a model of a complete network are further steps.

\section{Conclusion}
\label{sec:conclusion}

We derived a phase-error budget for a prescribed asymptotic decoy-state BB84 rate at a receiver that stores each qubit for a fixed time. Under phase-only memory control, dephasing enters the raw single-photon error bound affinely, while the gains and the key-basis reconciliation cost stay fixed. Inverting the rate functional on its informative branch and maximizing the resulting threshold over a common optical grid separates the cryptographic requirement from the physical response of a candidate control sequence.

At 140~km, with $\rho_{\min}=0.002$, a rate above ten bits per million emitted gates requires $p_Z<P_{\mathrm{crit}}$, with $P_{\mathrm{crit}}\approx0.2362\%$. For memories with the same free-evolution error of $4.7581\%$, no sequence of the main tested family meets this budget at $\tau_c/\tau=0.1$, CPMG-4 is the first that does at $\tau_c=\tau$, and a Hahn echo is enough at $\tau_c/\tau=10$. Free-evolution coherence at one storage time therefore does not determine the required control. At $\tau_c=\tau$, with source intensities optimized separately over the same domain, CPMG-4 extends the reach for this target by 12.70~km relative to free evolution.

Phase protection alone, however, does not guarantee that the target can be reached. With the constraint $\nu/\mu\geq0.10$, the optimized rate at 140~km is only 9.785 bits per million gates even with perfect phase coherence. Under the nominal optical constraints, the complementary sensitivity calculations require a memory efficiency above approximately $97.48\%$ for CPMG-4 or, at unit efficiency, an independent phase-flip probability below approximately $0.04172\%$ per pulse. At 49~km, CPMG-4 also reduces the first sampled block size satisfying the adopted statistical criterion by $65.07\%$.

The PNS-inspired and effective intercept-resend stress tests distinguish the roles of decoy-state estimation and trusted-memory phase protection. Neither test constitutes a general adversarial security analysis.

The phase-error budget thus provides a quantitative criterion for specifying memory requirements, selecting sufficient control, and identifying operating conditions in which further phase protection cannot meet the prescribed key rate. These requirements remain conditional on the effective receiver model, the adopted asymptotic security assumptions, and the modeled observables. The count-level analysis assumes independent rounds and does not establish composable finite-key security. Applying the criterion to a physical device requires characterization of its memory and receiver, together with a security analysis of its actual data.

\begin{acknowledgments}

\paragraph*{Generative AI disclosure.}
ChatGPT (OpenAI) and Claude (Anthropic) were
used to assist with manuscript preparation,
preliminary mathematical derivations, and
code development.
The authors critically reviewed the AI-assisted
material, verified the mathematical derivations
and numerical results, and take full
responsibility for the scientific content
of this work.

\end{acknowledgments}

\section*{Data and code availability}

The source code and numerical data underlying
Figs.~1--9 are available in the GitHub repository
at \url{https://github.com/researchqhub/bb84-decoy-dynamical-decoupling}, with an archived version
deposited in Zenodo~\cite{bb84repository2026}.
No experimental data were collected in this study.

\appendix
\onecolumngrid

\section{Detection probabilities and QBER of the honest channel}
\label{app:honest}

The detection probabilities of Eqs.~\eqref{eq:signal_detection_wcs}, \eqref{eq:honest_gains} and \eqref{eq:gain_invariant} and the QBER of Eq.~\eqref{eq:qber_analytic} all follow from the photon-number generating function of the source.

\subsection{Generating function of the photon number}

Because the source randomizes the optical phase of every pulse (Eq.~\eqref{eq:phase_randomized}), a pulse of intensity $a$ contains $n$ photons with probability $P_a(n)=e^{-a}a^n/n!$ (Eq.~\eqref{eq:poisson}). For any number $z$, the exponential series gives
\begin{equation}
\sum_{n=0}^{\infty}P_a(n)\,z^n=e^{-a}\sum_{n=0}^{\infty}\frac{(az)^n}{n!}=e^{-a}e^{az}=e^{-a(1-z)}.
\label{eq:app_pgf}
\end{equation}

This identity is used below with $z$ equal to the probability that one photon is lost.

\subsection{Probability of a signal detection}

Each photon reaches Bob and is detected independently with probability $p_{\mathrm{surv}}$ (Eq.~\eqref{eq:survival}). A pulse with $n$ photons gives no signal detection only if all $n$ photons are lost, which happens with probability $(1-p_{\mathrm{surv}})^n$. The events ``the pulse has $n$ photons'' are disjoint and cover all cases, so the law of total probability and Eq.~\eqref{eq:app_pgf} with $z=1-p_{\mathrm{surv}}$ give
\begin{equation}
1-p_{\mathrm{sig}}=\sum_{n=0}^{\infty}P_\mu(n)\,(1-p_{\mathrm{surv}})^n=e^{-\mu p_{\mathrm{surv}}}.
\end{equation}

This is Eq.~\eqref{eq:signal_detection_wcs}. For a general intensity $a$, the same steps give the genuine gain $g_a=1-e^{-a\,p_{\mathrm{surv}}}$ used in Sec.~\ref{sec:combined}.

\subsection{Gains and error gains with dark counts}

A dark count occurs in a gate with probability $p_{\mathrm{dark}}$, independently of the photons. A gate with $n$ photons gives no click only if no photon is detected and no dark count occurs, so its yield is $Y_n=1-(1-p_{\mathrm{dark}})(1-p_{\mathrm{surv}})^n$. Averaging over $n$ with Eq.~\eqref{eq:app_pgf},
\begin{equation}
1-Q_a=\sum_{n=0}^{\infty}P_a(n)\,(1-p_{\mathrm{dark}})(1-p_{\mathrm{surv}})^n=(1-p_{\mathrm{dark}})\,e^{-a\,p_{\mathrm{surv}}}.
\end{equation}

This is the first line of Eq.~\eqref{eq:honest_gains} and Eq.~\eqref{eq:gain_invariant}. Under the signal-priority rule, a click is wrong in two disjoint ways. Either a signal photon is detected and its bit is flipped, with probability $e_b^{\mathrm{sig}}$, or no signal photon is detected and a dark count assigns a random bit, which is wrong with probability $\tfrac12$. Therefore
\begin{equation}
\begin{aligned}
T_a^b&=e_b^{\mathrm{sig}}\sum_{n=0}^{\infty}P_a(n)\left[1-(1-p_{\mathrm{surv}})^n\right]+\frac{p_{\mathrm{dark}}}{2}\sum_{n=0}^{\infty}P_a(n)\,(1-p_{\mathrm{surv}})^n\\
&=e_b^{\mathrm{sig}}\left(1-e^{-a\,p_{\mathrm{surv}}}\right)+\frac{p_{\mathrm{dark}}}{2}\,e^{-a\,p_{\mathrm{surv}}},
\end{aligned}
\end{equation}
which is the second line of Eq.~\eqref{eq:honest_gains}. For the vacuum decoy ($a=0$) these expressions reduce to $Q_0=p_{\mathrm{dark}}$ and $T_0=p_{\mathrm{dark}}/2$.

\subsection{The QBER}

In each gate exactly one of three disjoint events occurs: a signal detection, with probability $p_{\mathrm{sig}}$; a dark-only click, with probability $d=(1-p_{\mathrm{sig}})\,p_{\mathrm{dark}}$; or no click. Alice and Bob choose the same basis with probability $\tfrac12$, independently of the click, so a click enters the sifted key with probability $\tfrac12$.

A sifted signal detection belongs to the $Z$ or the $X$ basis with equal probability. In the $Z$ basis only the fiber flips the bit, so $e_Z=q$. In the $X$ basis the fiber flips it with probability $q$ and the memory with probability $p_Z$, independently. If both flip it, the second flip undoes the action of the first and the bit is correct again. Therefore, the bit is wrong when only one of them occurs, which gives
\begin{equation}
e_X=q\,(1-p_Z)+(1-q)\,p_Z=q+p_Z(1-2q).
\end{equation}

The mean error of a sifted signal detection is therefore $e_{\mathrm{sig}}=\tfrac12(e_Z+e_X)=q+\tfrac12p_Z(1-2q)$. A sifted dark-only click is wrong with probability $\tfrac12$. The probabilities that a gate gives a sifted click, and that it gives a wrong sifted click, are
\begin{equation}
P_{\mathrm{sift}}=\tfrac12\left(p_{\mathrm{sig}}+d\right),\qquad
P_{\mathrm{err}}=\tfrac12\left(p_{\mathrm{sig}}\,e_{\mathrm{sig}}+\tfrac12\,d\right).
\end{equation}

For $N$ emitted gates the expected counts are $N P_{\mathrm{sift}}$ and $N P_{\mathrm{err}}$, so the QBER $N_{\mathrm{err}}/N_{\mathrm{sift}}$ tends to
\begin{equation}
\mathrm{QBER}=\frac{P_{\mathrm{err}}}{P_{\mathrm{sift}}}=\frac{p_{\mathrm{sig}}\left[q+\tfrac12p_Z(1-2q)\right]+\tfrac12\,d}{p_{\mathrm{sig}}+d},
\end{equation}
which is Eq.~\eqref{eq:qber_analytic}. It is a weighted mean of $e_{\mathrm{sig}}$, with weight $p_{\mathrm{sig}}/(p_{\mathrm{sig}}+d)$, and of $\tfrac12$, with weight $d/(p_{\mathrm{sig}}+d)$. Setting $q=p_Z=0$ keeps only the second term and gives the dark-count floor of Eq.~\eqref{eq:qber_dark_floor}.

\section{Exact dephasing under Ornstein--Uhlenbeck noise}
\label{app:ou}

Sections B1 and B2 hold for any stationary Gaussian noise with zero mean. The Ornstein--Uhlenbeck correlation enters in Sec. B3 and leads to the closed forms of Eqs.~\eqref{eq:phi0}--\eqref{eq:phi4} for the dephasing exponent of Sec.~\ref{sec:temporal}.

\subsection{Net phase under a pulse sequence}

The Hamiltonian of Eq.~\eqref{eq:hamiltonian} is a number times $Z$ at every time, so its values at different times commute. The evolution over an interval in which no pulse is applied is therefore
\begin{equation}
U=\exp\!\left(-\frac{i}{\hbar}\int \hat{H}(t)\,dt\right)=e^{-i\theta Z/2}=\begin{pmatrix}e^{-i\theta/2}&0\\0&e^{i\theta/2}\end{pmatrix},\qquad \theta=\int\beta(t)\,dt,
\end{equation}
where the matrix form follows by replacing $Z$ with its eigenvalue $\pm1$ in the Taylor series of the exponential. Applied to $\rho$, it leaves $\rho_{00}$ and $\rho_{11}$ unchanged and multiplies the coherence by a phase, $\rho_{01}\mapsto e^{-i\theta}\rho_{01}$.

A $\pi$ pulse about the $x$ axis is represented by $X$ up to a global phase. Multiplying the matrices gives $XZX=-Z$, and inserting $XX=I$ between the factors of $Z^k$ gives $XZ^kX=(-Z)^k$. Applied term by term to the Taylor series,
\begin{equation}
X\,e^{-i\theta Z/2}\,X=e^{+i\theta Z/2}\qquad\Longrightarrow\qquad e^{-i\theta Z/2}\,X=X\,e^{+i\theta Z/2}.
\label{eq:app_swap}
\end{equation}

Moving a pulse past an interval of free evolution therefore reverses the sign of the phase acquired in that interval. Operators act from right to left in time order. For a Hahn echo, with phases $\phi_1$ and $\phi_2$ acquired in the two halves, Eq.~\eqref{eq:app_swap} and the addition of commuting exponents give
\begin{equation}
U_{\mathrm{Hahn}}=e^{-i\phi_2Z/2}\,X\,e^{-i\phi_1Z/2}=X\,e^{+i\phi_2Z/2}\,e^{-i\phi_1Z/2}=X\,e^{-i(\phi_1-\phi_2)Z/2}.
\end{equation}

For CPMG-2, with phases $\phi_1$, $\phi_2$ and $\phi_3$ in the three segments, the same identity is applied twice and the two pulses combine into $XX=I$:
\begin{equation}
U_{\mathrm{CPMG}\text{-}2}=e^{-i\phi_3Z/2}\,X\,e^{-i\phi_2Z/2}\,X\,e^{-i\phi_1Z/2}=X\,e^{-i(\phi_2-\phi_3)Z/2}\,X\,e^{-i\phi_1Z/2}=e^{-i(\phi_1-\phi_2+\phi_3)Z/2}.
\end{equation}

Each pulse switches the sign with which subsequent phase is accumulated in the toggling frame. The noise at time $t$ therefore enters the net phase with sign $+1$ if an even number of pulses precedes $t$ and $-1$ if the number is odd. This sign is the toggling function $y_m(t)$, and summing the contributions gives Eq.~\eqref{eq:phi_toggling}. For an odd number of pulses a known net $X$ remains; Bob compensates it in the measurement frame (relabeling the $Z$ outcome, with no bit relabeling in $X$).

\subsection{Gaussian average and the double integral for the dephasing exponent}

Each storage event samples a different realization of $\beta(t)$, and the state seen by Bob is the average over realizations. Only the coherence depends on the phase, so $\bar\rho_{01}=\mathbb{E}[e^{-i\phi_m}]\,\rho_{01}$. The noise has zero mean, $\mathbb{E}[\beta(t)]=0$, so $\mathbb{E}[\phi_m]=\int_0^\tau y_m(t)\,\mathbb{E}[\beta(t)]\,dt=0$. Because $\phi_m$ is a weighted integral of a Gaussian process, it is itself a Gaussian variable, with zero mean and variance $v=\mathrm{Var}(\phi_m)$. Its average phase factor follows by completing the square in the exponent:
\begin{equation}
\begin{aligned}
\mathbb{E}\left[e^{-i\phi_m}\right]&=\int_{-\infty}^{\infty}\frac{1}{\sqrt{2\pi v}}\exp\!\left(-\frac{\phi^2}{2v}-i\phi\right)d\phi\\
&=e^{-v/2}\int_{-\infty}^{\infty}\frac{1}{\sqrt{2\pi v}}\exp\!\left(-\frac{(\phi+iv)^2}{2v}\right)d\phi=e^{-v/2},
\end{aligned}
\end{equation}
since $-\phi^2/2v-i\phi=-(\phi+iv)^2/2v-v/2$ and the shifted Gaussian integrates to one. Defining $\chi_m=v/2$ gives Eq.~\eqref{eq:chi_def}.

The variance is computed next. Since $\phi_m$ has zero mean, $\mathrm{Var}(\phi_m)=\mathbb{E}[\phi_m^2]$. We write $\phi_m^2$ as the product of two copies of Eq.~\eqref{eq:phi_toggling}, the second with integration variable $t'$, and combine them into one double integral:
\begin{equation}
\phi_m^2=\int_0^\tau\!\!\int_0^\tau y_m(t)\,y_m(t')\,\beta(t)\,\beta(t')\,dt\,dt'.
\end{equation}

The average is linear and $y_m$ is a fixed function, not a random one, so only the product $\beta(t)\beta(t')$ is averaged:
\begin{equation}
\mathrm{Var}(\phi_m)=\int_0^\tau\!\!\int_0^\tau y_m(t)\,y_m(t')\,\mathbb{E}\left[\beta(t)\beta(t')\right]dt\,dt'=\int_0^\tau\!\!\int_0^\tau y_m(t)\,y_m(t')\,C(t-t')\,dt\,dt'.
\end{equation}

The last step uses the definition of the autocorrelation, $C(t-t')=\mathbb{E}[\beta(t)\beta(t')]$, which depends only on the time difference because the noise is stationary. Dividing by two gives Eq.~\eqref{eq:chi_double}.

Finally, the phase-flip channel of Eq.~\eqref{eq:z_channel} multiplies the coherence by $1-2p_Z$ (Eq.~\eqref{eq:z_channel_contraction}), because $Z\rho Z$ reverses the sign of $\rho_{01}$. Requiring the same contraction as the Gaussian average, $1-2p_Z=e^{-\chi_m}$, gives Eq.~\eqref{eq:pz_chi}.

\subsection{Autocorrelation of the Ornstein--Uhlenbeck process}

Multiplying Eq.~\eqref{eq:ou_sde} by the integrating factor $e^{t/\tau_c}$ and integrating from $t$ to $t+\Delta t$ gives
\begin{equation}
\beta(t+\Delta t)=\beta(t)\,e^{-\Delta t/\tau_c}+I_W,\qquad I_W=\sigma_\beta\sqrt{\frac{2}{\tau_c}}\int_t^{t+\Delta t}e^{-(t+\Delta t-s)/\tau_c}\,dW(s).
\end{equation}

The term $I_W$ contains only Wiener increments after time $t$. It is therefore independent of $\beta(t)$ and has zero mean, so multiplying by $\beta(t)$ and averaging gives $C(\Delta t)=e^{-\Delta t/\tau_c}\,\mathbb{E}[\beta^2]$ for $\Delta t\ge0$.

The stationary variance follows from Itô's rule, $d(\beta^2)=2\beta\,d\beta+(d\beta)^2$, with $(dW)^2=dt$:
\begin{equation}
d(\beta^2)=-\frac{2}{\tau_c}\,\beta^2\,dt+2\sigma_\beta\sqrt{\frac{2}{\tau_c}}\,\beta\,dW+\frac{2\sigma_\beta^2}{\tau_c}\,dt.
\end{equation}

Averaging removes the middle term, and in the stationary state the time derivative of $\mathbb{E}[\beta^2]$ vanishes:
\begin{equation}
0=-\frac{2}{\tau_c}\,\mathbb{E}[\beta^2]+\frac{2\sigma_\beta^2}{\tau_c}\qquad\Longrightarrow\qquad\mathbb{E}[\beta^2]=\sigma_\beta^2.
\end{equation}

The factor $\sqrt{2/\tau_c}$ in Eq.~\eqref{eq:ou_sde} is chosen precisely so that the stationary standard deviation equals $\sigma_\beta$. With $C(-\Delta t)=C(\Delta t)$ this gives the correlation of Eq.~\eqref{eq:ou_corr}. Its Fourier transform, $\int_{-\infty}^{\infty}\sigma_\beta^2e^{-|\Delta t|/\tau_c}e^{-i\omega\Delta t}d\Delta t=2\sigma_\beta^2\tau_c/(1+\omega^2\tau_c^2)$, is the spectrum quoted in the same equation.

\subsection{Segment decomposition and the covariance entries}

The $m$ pulses of Eq.~\eqref{eq:cpmg_times} divide $[0,\tau]$ into $M_{\mathrm{seg}}=m+1$ segments $I_i=[t_{i-1},t_i]$, with $t_0=0$ and $t_{M_{\mathrm{seg}}}=\tau$. On segment $I_i$ the toggling function is constant and equal to $s_i=(-1)^{i-1}$. The segments of the four sequences are listed in Table~\ref{tab:segments}.

\begin{table}[tbp]
\caption{Segment durations and modulation signs for the four sequences. For $m\geq1$, the interpulse spacing is $\Delta=\tau/m$.}
\label{tab:segments}
\begin{ruledtabular}
\begin{tabular}{lcll}
Sequence & $m$ & Segment durations $d_i$ & Signs $s_i$ \\
\colrule
No DD & 0 & $\tau$ & $+$ \\
Hahn echo & 1 & $\tau/2,\ \tau/2$ & $+,-$ \\
CPMG-2 & 2 & $\tau/4,\ \tau/2,\ \tau/4$ & $+,-,+$ \\
CPMG-4 & 4 & $\tau/8,\ \tau/4,\ \tau/4,\ \tau/4,\ \tau/8$ & $+,-,+,-,+$ \\
\end{tabular}
\end{ruledtabular}
\end{table}

Let $B_i=\int_{I_i}\beta(t)\,dt$ be the phase that the noise would produce in segment $i$ alone. Since $y_m=s_i$ on $I_i$, Eq.~\eqref{eq:phi_toggling} splits into $\phi_m=\sum_{i=1}^{M_{\mathrm{seg}}}s_iB_i$. Every $B_i$ has zero mean, so
\begin{equation}
\mathrm{Var}(\phi_m)=\mathbb{E}\Big[\Big(\sum_i s_iB_i\Big)\Big(\sum_j s_jB_j\Big)\Big]=\sum_{i,j=1}^{M_{\mathrm{seg}}}s_is_j\,\mathrm{Cov}(B_i,B_j),\qquad \mathrm{Cov}(B_i,B_j)=\int_{I_i}\!\int_{I_j}C(t-t')\,dt\,dt'\equiv\sigma_\beta^2J_{ij}.
\end{equation}

This is the rule $\mathrm{Var}(A\pm B)=\mathrm{Var}\,A+\mathrm{Var}\,B\pm2\,\mathrm{Cov}(A,B)$ extended to $M$ terms. With $\chi_m=\tfrac12\mathrm{Var}(\phi_m)$ it gives Eq.~\eqref{eq:chi_segments}, which can also be written as $\chi_m=\tfrac12\sigma_\beta^2\big[\sum_iJ_{ii}+2\sum_{i<j}s_is_jJ_{ij}\big]$ because $J_{ij}=J_{ji}$. Only two kinds of entry are needed.

\textbf{Diagonal entries.} For a segment of length $d_i$ and $\delta_i=d_i/\tau_c$, the integrand $e^{-|t-t'|/\tau_c}$ is symmetric under $t\leftrightarrow t'$. The square of integration splits into two equal triangles, and on the triangle $t'<t$ the absolute value is $t-t'$. Stationarity allows the segment to be shifted to $[0,d_i]$:
\begin{equation}
\begin{aligned}
J_{ii}&=2\int_0^{d_i}dt\int_0^{t}e^{-(t-t')/\tau_c}\,dt'=2\tau_c\int_0^{d_i}\left(1-e^{-t/\tau_c}\right)dt\\
&=2\tau_c\left[d_i-\tau_c\left(1-e^{-d_i/\tau_c}\right)\right]=2\tau_c^2\left(\delta_i-1+e^{-\delta_i}\right).
\end{aligned}
\end{equation}

The inner integral uses the substitution $u=t-t'$, which gives $\int_0^te^{-u/\tau_c}du=\tau_c(1-e^{-t/\tau_c})$.

\textbf{Off-diagonal entries.} Let $I_i=[a_i,b_i]$ and $I_j=[a_j,b_j]$ with $i<j$. Every $t'\in I_i$ precedes every $t\in I_j$, so $|t-t'|=t-t'$ and the exponential factorizes as $e^{-t/\tau_c}e^{t'/\tau_c}$. The double integral becomes a product of two single integrals:
\begin{equation}
J_{ij}=\int_{a_j}^{b_j}e^{-t/\tau_c}dt\int_{a_i}^{b_i}e^{t'/\tau_c}dt'=\tau_ce^{-a_j/\tau_c}\left(1-e^{-\delta_j}\right)\cdot\tau_ce^{b_i/\tau_c}\left(1-e^{-\delta_i}\right)=\tau_c^2\left(1-e^{-\delta_i}\right)\left(1-e^{-\delta_j}\right)e^{-g_{ij}/\tau_c},
\end{equation}
with $g_{ij}=a_j-b_i$ the gap between the end of segment $i$ and the start of segment $j$. Adjacent segments touch, so $g_{i,i+1}=0$. These two results are Eq.~\eqref{eq:J_entries}. The factor $e^{-g_{ij}/\tau_c}$ is the correlation lost across the gap.

\subsection{Closed forms for the four sequences}

In every case we write $\chi_m=\sigma_\beta^2\tau_c^2\,\Phi_m(u)$ with $u=\tau/\tau_c$, so that $\Phi_m=\tfrac12\sum_{i,j}s_is_jJ_{ij}/\tau_c^2$.

\textbf{No DD.} There is one segment, of length $\tau$, so $\delta_1=u$ and
\begin{equation}
\Phi_0=\frac{J_{11}}{2\tau_c^2}=u-1+e^{-u}.
\end{equation}

\textbf{Hahn echo.} Two segments of length $\tau/2$ ($\delta_1=\delta_2=u/2$), adjacent ($g_{12}=0$), with signs $(+,-)$. The matrix of entries is
\begin{equation}
\frac{J}{\tau_c^2}=\begin{pmatrix}2\left(\frac u2-1+e^{-u/2}\right)&\left(1-e^{-u/2}\right)^2\\\left(1-e^{-u/2}\right)^2&2\left(\frac u2-1+e^{-u/2}\right)\end{pmatrix}.
\end{equation}

The signed sum is $J_{11}+J_{22}-2J_{12}$, and expanding $(1-e^{-u/2})^2=1-2e^{-u/2}+e^{-u}$ gives
\begin{equation}
\Phi_1=2\left(\frac u2-1+e^{-u/2}\right)-\left(1-e^{-u/2}\right)^2=u-3+4e^{-u/2}-e^{-u}.
\end{equation}

The term $-2J_{12}$ is the covariance between the two halves, with the minus sign introduced by the pulse; it is the cancellation that makes the echo work.

\textbf{CPMG-2.} Three segments with $\delta=(u/4,\,u/2,\,u/4)$, signs $(+,-,+)$, gaps $g_{12}=g_{23}=0$ and $g_{13}=\tau/2$. With $x_4=e^{-u/4}$, so that $e^{-u/2}=x_4^2$, the entries are
\begin{equation}
\frac{J_{11}}{\tau_c^2}=\frac{J_{33}}{\tau_c^2}=2\left(\frac u4-1+x_4\right),\quad \frac{J_{22}}{\tau_c^2}=2\left(\frac u2-1+x_4^2\right),\quad \frac{J_{12}}{\tau_c^2}=\frac{J_{23}}{\tau_c^2}=(1-x_4)(1-x_4^2),\quad \frac{J_{13}}{\tau_c^2}=(1-x_4)^2x_4^2.
\end{equation}

The signed sum is $J_{11}+J_{22}+J_{33}-2J_{12}-2J_{23}+2J_{13}$. Dividing by $2\tau_c^2$,
\begin{equation}
\Phi_2=\left(\frac u2-2+2x_4\right)+\left(\frac u2-1+x_4^2\right)-2(1-x_4)(1-x_4^2)+(1-x_4)^2x_4^2.
\end{equation}

Expanding $(1-x_4)(1-x_4^2)=1-x_4-x_4^2+x_4^3$ and $(1-x_4)^2x_4^2=x_4^2-2x_4^3+x_4^4$ and collecting powers of $x_4$,
\begin{equation}
\Phi_2=u-5+4x_4+4x_4^2-4x_4^3+x_4^4,\qquad x_4=e^{-u/4}.
\end{equation}

\textbf{CPMG-4.} Five segments with $\delta=(u/8,\,u/4,\,u/4,\,u/4,\,u/8)$, alternating signs and $x_8=e^{-u/8}$. The segment boundaries are $0,\tau/8,3\tau/8,5\tau/8,7\tau/8,\tau$, so the nonzero gaps are $g_{13}=g_{24}=g_{35}=\tau/4$, $g_{14}=g_{25}=\tau/2$ and $g_{15}=3\tau/4$, giving the factors $x_8^2$, $x_8^4$ and $x_8^6$. The end segments contribute $1-e^{-\delta}=1-x_8$ and the inner ones $1-x_8^2=(1-x_8)(1+x_8)$. Table~\ref{tab:cpmg4} lists the 15 distinct entries with their weight in $\sum_{i,j}s_is_jJ_{ij}$; each off-diagonal pair appears twice.

\begin{table}[tbp]
\caption{Normalized covariance entries for CPMG-4 with $x_8=e^{-u/8}$. The weight applies to each listed entry separately and includes the symmetry $J_{ij}=J_{ji}$ for $i\neq j$.}
\label{tab:cpmg4}
\begin{ruledtabular}
\begin{tabular}{lcl}
Entries & Weight & $J_{ij}/\tau_c^2$ \\
\colrule
$J_{11},J_{55}$ & $+1$ & $2(u/8-1+x_8)$ \\
$J_{22},J_{33},J_{44}$ & $+1$ & $2(u/4-1+x_8^2)$ \\
$J_{12},J_{45}$ & $-2$ & $(1-x_8)^2(1+x_8)$ \\
$J_{23},J_{34}$ & $-2$ & $(1-x_8)^2(1+x_8)^2$ \\
$J_{13},J_{35}$ & $+2$ & $x_8^2(1-x_8)^2(1+x_8)$ \\
$J_{24}$ & $+2$ & $x_8^2(1-x_8)^2(1+x_8)^2$ \\
$J_{14},J_{25}$ & $-2$ & $x_8^4(1-x_8)^2(1+x_8)$ \\
$J_{15}$ & $+2$ & $x_8^6(1-x_8)^2$ \\
\end{tabular}
\end{ruledtabular}
\end{table}

The diagonal entries contribute, after division by $2\tau_c^2$, $(u/4-2+2x_8)+(3u/4-3+3x_8^2)=u-5+2x_8+3x_8^2$. The off-diagonal entries contribute
\begin{equation}
\begin{aligned}
&-2(1-x_8)^2(1+x_8)-2(1-x_8)^2(1+x_8)^2+2x_8^2(1-x_8)^2(1+x_8)\\
&\quad+x_8^2(1-x_8)^2(1+x_8)^2-2x_8^4(1-x_8)^2(1+x_8)+x_8^6(1-x_8)^2\\
&=(-2+2x_8+2x_8^2-2x_8^3)+(-2+4x_8^2-2x_8^4)+(2x_8^2-2x_8^3-2x_8^4+2x_8^5)\\
&\quad+(x_8^2-2x_8^4+x_8^6)+(-2x_8^4+2x_8^5+2x_8^6-2x_8^7)+(x_8^6-2x_8^7+x_8^8)\\
&=-4+2x_8+9x_8^2-4x_8^3-8x_8^4+4x_8^5+4x_8^6-4x_8^7+x_8^8,
\end{aligned}
\end{equation}
where $(1-x_8)^2(1+x_8)=1-x_8-x_8^2+x_8^3$ and $(1-x_8)^2(1+x_8)^2=(1-x_8^2)^2=1-2x_8^2+x_8^4$ were used. Adding the diagonal contribution gives
\begin{equation}
\Phi_4=u-9+4x_8+12x_8^2-4x_8^3-8x_8^4+4x_8^5+4x_8^6-4x_8^7+x_8^8,\qquad x_8=e^{-u/8}.
\end{equation}

The four results are Eqs.~\eqref{eq:phi0}--\eqref{eq:phi4}. We checked them symbolically against a direct evaluation of the segment sum of Eq.~\eqref{eq:chi_segments}; the simulation code evaluates that sum for any $m$.

\subsection{Limits}

\textbf{Markovian limit ($\tau_c\ll\tau$, $u\to\infty$).} All exponentials vanish and $\Phi_m=u-(2m+1)+O(e^{-u/(2m)})$ for every pulsed sequence, so $\Phi_m/\Phi_0\to1$: every sequence gives the dephasing of free evolution. The reason is that the phase increments in different segments become independent. The variance of a sum of independent terms is the sum of their variances, and the signs disappear because $s_i^2=1$.

\textbf{Quasi-static limit ($\tau_c\gg\tau$, $u\to0$).} Taylor expansion of the closed forms gives
\begin{equation}
\Phi_0=\frac{u^2}{2}+O(u^3),\qquad \Phi_1=\frac{u^3}{12}+O(u^4),\qquad \Phi_2=\frac{u^3}{48}+O(u^5),\qquad \Phi_4=\frac{u^3}{192}+O(u^5),
\end{equation}
that is, $\Phi_m\simeq u^3/(12m^2)$ for $m\ge1$. The $u^2$ term vanishes for every pulsed sequence because it describes a frozen shift $\beta$, for which $\phi_m=\beta\int_0^\tau y_m\,dt=0$. Hence $\Phi_m/\Phi_0\simeq u/(6m^2)\to0$, and the residual dephasing tends to zero in this ideal quasi-static limit for balanced sequences.

\subsection{Calibration}

Fixing the free-evolution exponent to $\chi_0(\tau)=\chi_{\mathrm{ref}}=\tau/T_{2,\mathrm{ref}}$ gives $\sigma_\beta^2\tau_c^2\,\Phi_0(u)=\tau/T_{2,\mathrm{ref}}$, that is, $\sigma_\beta^2=(\tau/T_{2,\mathrm{ref}})/[\tau_c^2\Phi_0(u)]$. Substituting in $\chi_m=\sigma_\beta^2\tau_c^2\Phi_m(u)$ removes both $\sigma_\beta$ and the units and gives Eq.~\eqref{eq:chi_calibrated}; Eq.~\eqref{eq:pz_chi} then gives Eq.~\eqref{eq:pz_explicit}. At $\tau_c=\tau$ and $\tau/T_{2,\mathrm{ref}}=0.1$, $\sigma_\beta=(1/\tau)\sqrt{0.1/\Phi_0(1)}=5.214\times10^{4}$~rad/s, and the root of Eq.~\eqref{eq:T2free}, $\Phi_0(u)=10\,\Phi_0(1)$, gives $u=4.669$ and a Ramsey time $T_{2,\mathrm{free}}=46.69~\mu$s, not $T_{2,\mathrm{ref}}$.

\section{Decoy-state bounds}
\label{app:decoy}

The bounds of Eqs.~\eqref{eq:Y1L} and \eqref{eq:e1U} are those of the vacuum + weak decoy method~\cite{lo2005,ma2005practical}. Their derivation is written out in the notation of Sec.~\ref{sec:decoy} because the combined model of Sec.~\ref{sec:combined} depends on their structure, in particular on the fact that the denominator of the error bound does not contain the memory error.

\subsection{Lower bound on the single-photon yield}

Multiplying Eq.~\eqref{eq:gain} by $e^a$ removes the common factor of the Poisson weights, $\tilde Q_a^b=e^aQ_a^b=\sum_{n\ge0}a^nY_n^b/n!$. Written out for the weak decoy and for the signal multiplied by $\nu^2/\mu^2$,
\begin{equation}
\begin{aligned}
\tilde Q_\nu^b&=Y_0^b+\nu Y_1^b+\frac{\nu^2}{2}Y_2^b+\sum_{n\ge3}\frac{\nu^n}{n!}Y_n^b,\\
\frac{\nu^2}{\mu^2}\tilde Q_\mu^b&=\frac{\nu^2}{\mu^2}Y_0^b+\frac{\nu^2}{\mu}Y_1^b+\frac{\nu^2}{2}Y_2^b+\sum_{n\ge3}\frac{\nu^2\mu^{n-2}}{n!}Y_n^b.
\end{aligned}
\end{equation}

The factor $\nu^2/\mu^2$ is chosen so that the two-photon terms are equal. Subtracting the two lines, and replacing $Y_0^b$ by the vacuum gain $Q_0^b$, gives Eq.~\eqref{eq:Ab}:
\begin{equation}
A^b=\tilde Q_\nu^b-\frac{\nu^2}{\mu^2}\tilde Q_\mu^b-\left(1-\frac{\nu^2}{\mu^2}\right)Q_0^b=\nu\left(1-\frac{\nu}{\mu}\right)Y_1^b+\sum_{n\ge3}\frac{\nu^2\left(\nu^{n-2}-\mu^{n-2}\right)}{n!}Y_n^b.
\end{equation}

The cancellation is algebraic: the two-photon emissions are still present, but they do not appear in $A^b$. The remaining terms with $n\ge3$ are unknown, but their sign is known. Since $0<\nu<\mu$, $\nu^{n-2}<\mu^{n-2}$ for every $n\ge3$, so each coefficient is negative, and each yield is non-negative. The sum is therefore non-positive and
\begin{equation}
A^b\le\nu\left(1-\frac{\nu}{\mu}\right)Y_1^b=\frac{\mu\nu-\nu^2}{\mu}\,Y_1^b\qquad\Longrightarrow\qquad Y_1^b\ge\frac{\mu}{\mu\nu-\nu^2}\,A^b.
\end{equation}

The division keeps the direction of the inequality because $\mu\nu-\nu^2>0$. Writing $A^b$ in terms of the observed gains, and using $Y_1^b\ge0$, gives Eq.~\eqref{eq:Y1L}. The multiphoton terms are kept and bounded in the direction that can only lower the estimate of $Y_1^b$.

\subsection{Upper bound on the single-photon error}

The error gain has the same structure as the gain, with $Y_n^b$ replaced by $Y_n^be_n^b$ (Eq.~\eqref{eq:error_gain}). For the weak decoy in the $X$ basis,
\begin{equation}
e^{\nu}T_\nu^X=Y_0^Xe_0^X+\nu\,Y_1^Xe_1^X+\sum_{n\ge2}\frac{\nu^n}{n!}\,Y_n^Xe_n^X.
\end{equation}

The vacuum term is measured directly, $T_0^X=Y_0^Xe_0^X$. A vacuum click carries no information about the bit, so $e_0^X=\tfrac12$ and $T_0^X=\tfrac12Q_0^X$. Every term with $n\ge2$ is a product of probabilities and is therefore non-negative. Dropping these terms can only lower the right-hand side:
\begin{equation}
e^{\nu}T_\nu^X-\tfrac12Q_0^X\ge\nu\,Y_1^Xe_1^X\ge\nu\,Y_1^{X,L}e_1^X.
\end{equation}

The second inequality follows from Eq.~\eqref{eq:Y1L}. Dividing by $\nu Y_1^{X,L}>0$, and using $e_1^X\le1$, gives Eq.~\eqref{eq:e1U}. The yield bound enters the denominator, so the two bounds act in the same conservative direction: a lower yield bound produces a higher error bound.

\subsection{Privacy term and the clipped entropy}

Under a compatible BB84 source and receiver model and asymptotic random sampling, the phase error of the single-photon key formed in the $Z$ basis is estimated by the error of single-photon detections in the conjugate $X$ basis~\cite{shor2000,scarani2009}. We use this standard result without proof, so $e_{1,\mathrm{ph}}^{Z,U}=e_1^{X,U}$. The privacy term $1-h_2(e_{1,\mathrm{ph}}^Z)$ must then be bounded from below with only the knowledge that $e_{1,\mathrm{ph}}^Z\le e_1^{X,U}$. The binary entropy has derivatives
\begin{equation}
h_2'(x)=\log_2\frac{1-x}{x},\qquad h_2''(x)=-\frac{1}{x(1-x)\ln2}<0,
\end{equation}
so it is concave, increases on $[0,\tfrac12]$ and reaches its maximum $h_2(\tfrac12)=1$. The largest entropy compatible with $0\le e\le e_1^{X,U}$ is therefore $h_2(\min\{e_1^{X,U},\tfrac12\})=\bar h_2(e_1^{X,U})$. An error bound above one half certifies no privacy; it does not allow the use of $h_2(e)<1$ for $e>\tfrac12$. Since $Y_1^Z\ge Y_1^{Z,L}\ge0$ and $1-h_2(e_{1,\mathrm{ph}}^Z)\ge1-\bar h_2(e_1^{X,U})\ge0$, the product of the two lower bounds is a lower bound on the single-photon privacy, which is the first term of Eq.~\eqref{eq:Rgate}.

\section{Combined model}
\label{app:combined}

The results of Sec.~\ref{sec:combined} that go beyond direct substitution, and the phase-error budget, rest on one property proved in D1: the memory error enters the key rate only through the single-photon error bound, and it enters that bound linearly.

\subsection{Transfer of the memory error to the decoy-state bounds}

We first write the observables of Appendix C as functions of the memory error. For intensity $a$, a signal photon produces a click with probability $g_a=1-e^{-a\,p_{\mathrm{surv}}}$, and a dark count produces a click on its own with probability $(1-g_a)\pdark$. The gain is therefore
\begin{equation}
Q_a^b=g_a+(1-g_a)\,\pdark
\end{equation}
in both bases. The memory acts on the stored qubit and changes the measurement outcome, not the presence of a click. As a result, the gains, the yield bounds $Y_1^{b,L}$ and the signal gain $Q_\mu^Z$ are the same for every DD sequence.

The error gains do depend on the memory. A genuine click in the $Z$ basis is wrong when the fiber flips the bit, with probability $q$, because a Pauli-Z error leaves a $Z$ outcome unchanged. A genuine click in the $X$ basis is wrong when exactly one of the two channels flips the bit, with probability $e_X^{(m)}=q+(1-2q)\,p_Z^{(m)}$. A dark-only click is wrong with probability one half in either basis. Hence
\begin{equation}
T_a^Z=g_a\,q+(1-g_a)\frac{\pdark}{2},\qquad T_a^X=T_a^Z+g_a(1-2q)\,p_Z^{(m)}.
\end{equation}

The vacuum intensity gives only dark counts, so $Q_0^X=\pdark$ and $T_0^X=\pdark/2$. Substituting these expressions in Eq.~\eqref{eq:e1U} before clipping gives
\begin{equation}
e_{1,\mathrm{raw}}^{X,U,(m)}=\frac{e^{\nu}T_\nu^X-T_0^X}{\nu\,Y_1^{X,L}}=e_{\mathrm{base}}+\kappa\,p_Z^{(m)},
\end{equation}
with
\begin{equation}
e_{\mathrm{base}}=\frac{e^{\nu}\big[g_\nu q+(1-g_\nu)\pdark/2\big]-\pdark/2}{\nu\,Y_1^{X,L}},\qquad \kappa=\frac{e^{\nu}\,g_\nu\,(1-2q)}{\nu\,Y_1^{X,L}}.
\label{eq:app_transfer_coeffs}
\end{equation}

Neither coefficient contains $p_Z^{(m)}$, because $Y_1^{X,L}$ is built from gains only. This proves Eq.~\eqref{eq:transfer}. The slope is positive for $q<\tfrac12$. It depends on the fiber length and on the intensities through $g_\nu$, $q$ and $Y_1^{X,L}$, and not on the DD sequence. The intercept $e_{\mathrm{base}}$ is the raw error bound in the absence of memory dephasing and should not be confused with the vacuum error $e_0^X=\tfrac12$. With the baseline parameters at $L=49$~km, $\mu=0.1$ and $\nu=0.02$, Eq.~\eqref{eq:app_transfer_coeffs} gives $\kappa=0.980$ and $e_{\mathrm{base}}=0.0201$.

From here on, the unclipped rate of Eq.~\eqref{eq:Rgate} is written as
\begin{equation}
S^{(m)}=wA\big[1-h_2\big(\bar e^{(m)}\big)\big]-wB,\qquad R_L^{\mathrm{gate},(m)}=\max\{0,S^{(m)}\},
\label{eq:app_S}
\end{equation}
with $A=\mu e^{-\mu}Y_1^{Z,L}$ and $B=f_{\mathrm{EC}}Q_\mu^Z h_2(E_\mu^Z)$. By the argument above, $A$, $B$, $e_{\mathrm{base}}$ and $\kappa$ are the same for every sequence. Only $\bar e^{(m)}$ carries the memory.

\subsection{First and second derivatives of the rate}

By Eq.~\eqref{eq:transfer}, the unclipped error bound is an affine function of the memory error, $e_{1,\mathrm{raw}}^{X,U}(p_Z)=e_{\mathrm{base}}+\kappa\,p_Z$, where $e_{\mathrm{base}}$ and $\kappa$ do not depend on $p_Z$. On the positive branch, and for $0<e_{1,\mathrm{raw}}^{X,U}<\tfrac12$, Eq.~\eqref{eq:R_difference} shows that the rate depends on $p_Z$ only through $-wA\,h_2(e_{1,\mathrm{raw}}^{X,U})$, with $wA>0$. The chain rule and the derivatives of Appendix C3 give
\begin{equation}
\frac{\partial R_L^{\mathrm{gate}}}{\partial p_Z}=-wA\kappa\,h_2'\big(e_{1,\mathrm{raw}}^{X,U}\big)=-wA\kappa\log_2\frac{1-e_{1,\mathrm{raw}}^{X,U}}{e_{1,\mathrm{raw}}^{X,U}},\qquad
\frac{\partial^2 R_L^{\mathrm{gate}}}{\partial p_Z^2}=-wA\kappa^2h_2''\big(e_{1,\mathrm{raw}}^{X,U}\big)=\frac{wA\kappa^2}{\ln2\;e_{1,\mathrm{raw}}^{X,U}\big(1-e_{1,\mathrm{raw}}^{X,U}\big)}.
\end{equation}

The logarithm is positive for an error below one half, so the first derivative is negative. The second derivative is positive because $h_2$ is concave. These are the two statements of Eq.~\eqref{eq:R_derivatives}.

\subsection{Advantage with fixed and re-optimized sources}

\textbf{Fixed source.} Consider two sequences $m$ and $m'$ with $p_Z^{(m')}\le p_Z^{(m)}$, used with the same source $(\mu,\nu)$ and the same channel. By D1 the two rates share $A$, $B$, $e_{\mathrm{base}}$ and $\kappa$. Since $\kappa>0$, the clipped bounds satisfy $\bar e^{(m')}\le\bar e^{(m)}$. The binary entropy increases on $[0,\tfrac12]$, so
\begin{equation}
S^{(m')}-S^{(m)}=wA\big[h_2\big(\bar e^{(m)}\big)-h_2\big(\bar e^{(m')}\big)\big]\ge0.
\label{eq:app_fixed_adv}
\end{equation}

The clipping $R=\max\{0,S\}$ keeps this order. Equation~\eqref{eq:app_fixed_adv} extends Eq.~\eqref{eq:R_difference} to any pair of sequences, including rates clipped to zero.

\textbf{Re-optimized source.} Now each sequence chooses its own source from the same finite grid $\mathcal D$ of intensity pairs. Let $\boldsymbol a$ maximize $S^{(m)}$ and $\boldsymbol a'$ maximize $S^{(m')}$ on $\mathcal D$. Optimality gives two inequalities,
\begin{equation}
S^{(m')}(\boldsymbol a')\ge S^{(m')}(\boldsymbol a),\qquad S^{(m)}(\boldsymbol a)\ge S^{(m)}(\boldsymbol a').
\end{equation}

The gain after re-optimization is $\max_{\mathcal D}S^{(m')}-\max_{\mathcal D}S^{(m)}=S^{(m')}(\boldsymbol a')-S^{(m)}(\boldsymbol a)$. The first inequality bounds it from below by $S^{(m')}(\boldsymbol a)-S^{(m)}(\boldsymbol a)$, which is non-negative by Eq.~\eqref{eq:app_fixed_adv}. The second inequality bounds it from above by $S^{(m')}(\boldsymbol a')-S^{(m)}(\boldsymbol a')$. Together,
\begin{equation}
0\le S^{(m')}(\boldsymbol a)-S^{(m)}(\boldsymbol a)\le\max_{\mathcal D}S^{(m')}-\max_{\mathcal D}S^{(m)}\le S^{(m')}(\boldsymbol a')-S^{(m)}(\boldsymbol a').
\label{eq:app_matched_adv}
\end{equation}

Under the stated assumptions, the better-protected memory remains at least as good after both sources are re-optimized. A strictly positive gain is observed in the numerical configurations reported in Sec.~\ref{sec:res_finite}. The gain after re-optimization lies between the fixed-source gains at the two optimal sources. The proof assumes that DD changes neither the gains, nor the $Z$ error, nor the sifting weight $w$, and that both maxima are taken on the same grid. The initial source $(\mu,\nu)=(0.1,0.02)$ need not be a grid node, so the comparison of the grid maxima with the initial source is a numerical check, not part of the proof.

\subsection{Optimal signal intensity in the high-loss regime}

For $\mu\,p_{\mathrm{surv}}\ll1$, the expansion $1-e^{-\mu p_{\mathrm{surv}}}=\mu p_{\mathrm{surv}}+O\big((\mu p_{\mathrm{surv}})^2\big)$ gives $Q_\mu^Z\simeq\mu\,p_{\mathrm{surv}}$ when the background is negligible. In the limit $\nu\to0^+$ the decoy bounds approach their limiting values (Appendix~\ref{app:nu_monotonic}), so $Y_1^{Z,L}\simeq p_{\mathrm{surv}}$, $e_{1}^{X,U}\simeq e_X^{(m)}$ and $E_\mu^Z\simeq q$. Substituting in the signed rate of Eq.~\eqref{eq:app_S},
\begin{equation}
S^{(m)}\simeq w\,p_{\mathrm{surv}}\,\mu\left(\mathcal P e^{-\mu}-C_{\mathrm{EC}}\right),\qquad \mathcal P=1-h_2\big(e_X^{(m)}\big),\qquad C_{\mathrm{EC}}=f_{\mathrm{EC}}h_2(q).
\label{eq:app_S_approx}
\end{equation}
This expression approximates the signed rate and can be negative; the reported rate is its positive part, $R\simeq\max\{0,S\}$. For instance, with $\mathcal P=0.4$, $C_{\mathrm{EC}}=0.3$ and $\mu=1$ the bracket is negative and $R=0$. The derivatives below refer to $S$.

Within this approximation, and with the other parameters fixed, the multiplicative transmission factor $p_{\mathrm{surv}}$ does not shift the optimum. Differentiating with respect to $\mu$,
\begin{equation}
\frac{\partial S}{\partial\mu}=w\,p_{\mathrm{surv}}\left[\mathcal P(1-\mu)e^{-\mu}-C_{\mathrm{EC}}\right],\qquad \frac{\partial^2S}{\partial\mu^2}=w\,p_{\mathrm{surv}}\,\mathcal P\,(\mu-2)\,e^{-\mu}.
\end{equation}

The stationary condition is $(1-\mu)e^{-\mu}=C_{\mathrm{EC}}/\mathcal P$. The substitution $v=1-\mu$ turns it into $v\,e^{v-1}=C_{\mathrm{EC}}/\mathcal P$, that is,
\begin{equation}
v\,e^{v}=\frac{e\,C_{\mathrm{EC}}}{\mathcal P}\qquad\Longrightarrow\qquad v=\mathcal W_0\!\left(\frac{e\,C_{\mathrm{EC}}}{\mathcal P}\right)\qquad\Longrightarrow\qquad \mu^{*}=1-\mathcal W_0\!\left(\frac{e\,C_{\mathrm{EC}}}{\mathcal P}\right),
\end{equation}
which is Eq.~\eqref{eq:mu_opt}, with $\mathcal W_0$ the principal branch of the Lambert function~\cite{corless1996}. The function $g(\mu)=(1-\mu)e^{-\mu}$ equals 1 at $\mu=0$, decreases on $[0,1]$ because $g'(\mu)=(\mu-2)e^{-\mu}<0$, vanishes at $\mu=1$ and is negative for $\mu>1$. For $0<C_{\mathrm{EC}}/\mathcal P<1$ the root is therefore unique and lies in $(0,1)$, and the second derivative is negative there, so it is a maximum. At the maximum, $C_{\mathrm{EC}}=\mathcal P(1-\mu^*)e^{-\mu^*}$ gives $S\simeq w\,p_{\mathrm{surv}}\mathcal P\,\mu^{*2}e^{-\mu^*}>0$, so the positive part coincides with $S$ there. If $C_{\mathrm{EC}}=0$ and $\mathcal P>0$, the optimum is $\mu^*=1$; if $C_{\mathrm{EC}}\ge\mathcal P$, no intensity gives a positive rate within this approximation.

A better-protected memory has a smaller $e_X^{(m)}$, hence a larger $\mathcal P$ and a smaller ratio $C_{\mathrm{EC}}/\mathcal P$. Because $g$ decreases, a smaller value of $g(\mu^*)=C_{\mathrm{EC}}/\mathcal P$ requires a larger $\mu^*$. This monotonicity pertains to the high-loss approximation with other parameters fixed.

The implicit derivative of the stationary condition makes this statement quantitative. At fixed $q$, only $\mathcal P$ depends on the memory error, through $e_X^{(m)}=q+(1-2q)p_Z^{(m)}$. Differentiating $g(\mu^*)=C_{\mathrm{EC}}/\mathcal P$ with respect to $p_Z$ gives
\begin{equation}
g'(\mu^*)\,\frac{\partial\mu^*}{\partial p_Z}=-\frac{C_{\mathrm{EC}}}{\mathcal P^2}\frac{\partial \mathcal P}{\partial p_Z},\qquad \frac{\partial \mathcal P}{\partial p_Z}=-(1-2q)\,h_2'\big(e_X^{(m)}\big),
\end{equation}
and, with $g'(\mu)=(\mu-2)e^{-\mu}$,
\begin{equation}
\frac{\partial\mu^*}{\partial p_Z}=\frac{C_{\mathrm{EC}}\,(1-2q)\,h_2'\big(e_X^{(m)}\big)\,e^{\mu^*}}{\mathcal P^2\,(\mu^*-2)}<0.
\label{eq:app_dmu}
\end{equation}

The numerator is positive for $q<\tfrac12$ and $e_X^{(m)}<\tfrac12$, and the denominator is negative because $\mu^*<1$. The same reasoning applies to the fiber length at fixed $p_Z$. On the unsaturated branch of $\pdepol(L)$, a longer fiber increases $q$, which increases $C_{\mathrm{EC}}$ and decreases $\mathcal P$, so $\mu^*$ decreases with distance. Dark counts and the exact decoy bounds also move the full optimum. For this reason Eq.~\eqref{eq:mu_opt} serves only as a check of the grid maxima.

\subsection{Monotonicity of the bounds in the weak-decoy intensity}\label{app:nu_monotonic}

In Sec.~\ref{sec:res_finite} the optimum of $\nu/\mu$ lies at the lower edge of every grid. This follows from the asymptotic bounds, for fixed $\mu$ and a fixed channel. Dividing Eq.~\eqref{eq:Ab} by $\nu(1-\nu/\mu)=\nu(\mu-\nu)/\mu$ and using $\mu^{k}-\nu^{k}=(\mu-\nu)\sum_{j=0}^{k-1}\mu^{k-1-j}\nu^{j}$, the unclipped yield bound becomes
\begin{equation}
Y_1^b-\frac{\mu\,A^b}{\mu\nu-\nu^2}=\sum_{n\ge3}\frac{\nu\mu}{n!}\,\frac{\mu^{n-2}-\nu^{n-2}}{\mu-\nu}\,Y_n^b=\sum_{n\ge3}\frac{\mu\,Y_n^b}{n!}\sum_{j=0}^{n-3}\mu^{n-3-j}\nu^{j+1}\ \ge0.
\end{equation}

Every term on the right is nondecreasing with $\nu$, so the clipped yield bound is nonincreasing as $\nu$ increases, and the gap vanishes as $\nu\to0^+$. For the error bound, the quantity $J(\nu)=(e^{\nu}T_\nu^X-T_0^X)/\nu=Y_1^Xe_1^X+\sum_{n\ge2}\nu^{n-1}Y_n^Xe_n^X/n!$ increases with $\nu$ and tends to $Y_1^Xe_1^X$. When $Y_1^{X,L}>0$, the ratio $J(\nu)/Y_1^{X,L}(\nu)$ has a nondecreasing numerator and a nonincreasing denominator, so it is nondecreasing in $\nu$. If $Y_1^X>0$, it tends to $e_1^X$ as $\nu\to0^+$. With a larger yield bound and a smaller error bound, the rate of Eq.~\eqref{eq:Rgate} can only increase as $\nu$ decreases. The limiting supremum at fixed signal intensity is approached as $\nu\to0^+$, which is not an operational decoy setting: at vanishing intensity the genuine decoy detections disappear, and finite background counts alone cannot resolve the single-photon contribution.

\subsection{Phase-error budget}

For a target $r\ge0$, we now find the memory errors that give $R_L^{\mathrm{gate}}>r$. First take the regular case $w>0$, $A>0$, $B\geq0$, $Y_1^{X,L}>0$, $e_{\mathrm{base}}\geq0$ and $\kappa>0$.

\textbf{Fixed source.} Since $r\ge0$, the condition $\max\{0,S\}>r$ is equivalent to $S>r$. Using Eq.~\eqref{eq:app_S},
\begin{equation}
S>r\iff A\big[1-h_2(\bar e)\big]>B+r/w\iff h_2(\bar e)<z,\qquad z=1-\frac{B+r/w}{A}.
\end{equation}

If $z\le0$, no error satisfies the inequality, because $h_2\ge0$. The clipped value $\bar e=\tfrac12$ gives $h_2=1\ge z$, so a solution must lie on the unclipped branch $\bar e=e_{\mathrm{base}}+\kappa p_Z<\tfrac12$. On $(0,\tfrac12)$ the derivative $h_2'(u)=\log_2[(1-u)/u]$ is positive. The entropy is therefore strictly increasing there and has a unique inverse $h_2^{-1}$ from $[0,1]$ to $[0,\tfrac12]$. For $0<z\le1$,
\begin{equation}
h_2(\bar e)<z\iff e_{\mathrm{base}}+\kappa p_Z<h_2^{-1}(z)\iff p_Z<p_{\mathrm{crit}}=\frac{h_2^{-1}\!\big(1-(B+r/w)/A\big)-e_{\mathrm{base}}}{\kappa}.
\label{eq:app_pcrit}
\end{equation}

The first equivalence uses the clipped argument $\bar e$, not the raw bound: a raw bound of 0.8 with $z=0.9$ would give $h_2(0.8)<z$, whereas $h_2(\bar e)=h_2(\tfrac12)=1>z$ correctly excludes it. The inequality is strict. If $Y_1^{X,L}=0$, the entropy is set to one; if $w=0$ or $A=0$, the rate is zero. These cases cannot exceed a nonnegative target. When $\kappa=0$ with otherwise valid coefficients the rate is constant; all physical errors are admissible if that constant exceeds $r$, and none otherwise. For $z\leq0$ or a nonpositive regular threshold the feasible set is empty. For the finite grid we assign $-\infty$ to infeasible configurations and $+\infty$ to feasible constant-rate configurations, as in Sec.~\ref{sec:inverse_theory}. Values $z>1$ or negative transfer coefficients are outside the stated hypotheses. At an attainable regular boundary $p_Z=p_{\mathrm{crit}}$, the rate equals the target, which does not satisfy $R>r$. If $p_{\mathrm{crit}}\le0$, even perfect phase coherence fails. If $p_{\mathrm{crit}}>\tfrac12$, every residual phase-flip probability in the assumed physical domain satisfies the condition, and a threshold equal to $\tfrac12$ excludes only the endpoint $p_Z=\tfrac12$. Thresholds are classified in this way before any clipping to the physical range. Admissible source intensities satisfy $0<\nu<\mu$. Nonfinite inputs and observables incompatible with a common photon-number source (for instance, exact data giving $Y_1^{b,L}>1$) must be rejected before evaluation.

\textbf{Optimized source.} Each grid point $(\mu,\nu)\in\mathcal D$ has its own coefficients and its own threshold, including the extended-real conventions above. Here $\mathcal D$ denotes the nonempty finite grid $\mathcal D_{\rho_{\min}}^{\mathrm{grid}}$. If one grid point satisfies $p_Z<p_{\mathrm{crit}}(\mu,\nu)$, then $p_Z$ is also below the maximum over the grid. Conversely, if $p_Z$ is below the maximum, the grid point that attains it satisfies the inequality. Hence
\begin{equation}
\max_{\mathcal D}R_L^{\mathrm{gate}}>r\iff p_Z<P_{\mathrm{crit}}(L;r)=\max_{(\mu,\nu)\in\mathcal D}p_{\mathrm{crit}}(L,\mu,\nu;r).
\label{eq:app_Pcrit}
\end{equation}

For fixed optical and non-phase parameters, the budget $P_{\mathrm{crit}}$ depends on the channel, the source grid and the target, not on the residual phase response of the memory. Any memory admitting the assumed effective phase-channel description can be evaluated against this budget once its residual phase error is known.

\textbf{Dependence on the target.} At a fixed source with $0<z<1$, we differentiate the identity $h_2\big(h_2^{-1}(z)\big)=z$ with respect to $r$, using $\partial z/\partial r=-1/(wA)$,
\begin{equation}
h_2'\big(h_2^{-1}(z)\big)\,\frac{\partial h_2^{-1}(z)}{\partial r}=-\frac{1}{wA}\qquad\Longrightarrow\qquad \frac{\partial p_{\mathrm{crit}}}{\partial r}=-\frac{1}{\kappa\,wA\,h_2'\big(h_2^{-1}(z)\big)}<0.
\end{equation}

A higher target leaves a smaller budget, and the maximum over the grid keeps this order. The fiber length changes $A$, $B$, $e_{\mathrm{base}}$, $\kappa$ and possibly the best grid point at the same time. The decrease of $P_{\mathrm{crit}}$ with distance is therefore a numerical result, not a consequence of this proof.

\textbf{Reach and minimum pulse count.} For a sequence $m$, the reach $L_{\mathrm{reach}}^{(m)}(r)$ is the boundary of the strictly feasible distance set and, on the continuous branch studied here, is obtained from a root of $\max_{\mathcal D}S\big(L,p_Z^{(m)}\big)-r=0$. On the regular boundary it is also the distance at which $P_{\mathrm{crit}}(L;r)=p_Z^{(m)}$. We locate it with the unclipped rate, because the clipped rate is zero on a whole interval and has no isolated root. For a finite family $\mathcal M$ of tested sequences, Eq.~\eqref{eq:app_Pcrit} gives the set of sequences that reach the target, $\{m\in\mathcal M\,|\,p_Z^{(m)}<P_{\mathrm{crit}}\}$. If this set is not empty, its smallest element is the minimum tested pulse count. No monotonicity in $m$ is needed, since every element is checked. If the set is empty, two cases differ. When $\max_{\mathcal D}S(L,0)\le r$, perfect phase coherence also fails, and no phase protection can reach the target. When $P_{\mathrm{crit}}>0$ and every tested sequence fails, a better control sequence or a better memory could still reach it.

\textbf{Physical requirement.} For $0<P_{\mathrm{crit}}<\tfrac12$, the relation $p_Z=\tfrac12(1-e^{-\chi})$ of Appendix B inverts to $\chi<\chi_{\mathrm{crit}}=-\ln(1-2P_{\mathrm{crit}})$. For Ornstein--Uhlenbeck noise, Appendix B gives $\chi_m=\sigma_\beta^2\tau_c^2\,\Phi_m(\tau/\tau_c)$, so the boundary for the admissible noise amplitude (which must be strictly below it) is
\begin{equation}
\sigma_{\beta,\max}^{(m)}=\frac{1}{\tau_c}\sqrt{\frac{-\ln(1-2P_{\mathrm{crit}})}{\Phi_m(\tau/\tau_c)}}.
\label{eq:app_sigma_max}
\end{equation}

A memory characterized by a free-evolution coherence envelope $W(\tau)=\exp[-(\tau/T_2^*)^\gamma]$ satisfies the requirement when $(\tau/T_2^*)^\gamma<\chi_{\mathrm{crit}}$, that is, when $T_2^*>\tau\,\chi_{\mathrm{crit}}^{-1/\gamma}$. A single value of $T_2^*$ fixes neither $\sigma_\beta$ nor $\tau_c$, so the test is a screening criterion; characterizing the memory requires both parameters.

\textbf{Worked example.} At $L=140$~km and $r=10^{-5}$ bits per gate (ten bits per million gates), the grid maximum of Eq.~\eqref{eq:app_Pcrit} is reached at $\mu=0.3313$ and $\nu=6.63\times10^{-4}$, with $wA=6.455\times10^{-5}$, $wB=3.459\times10^{-5}$, $e_{\mathrm{base}}=0.05335$ and $\kappa=0.8941$. Then $z=0.3092$, $h_2^{-1}(z)=0.05546$ and $P_{\mathrm{crit}}\approx0.236236\%$ (direct root of the signed rate, $2.3623593\times10^{-3}$). At $\tau_c=\tau$, CPMG-4 ($p_Z=0.070\%$) satisfies the budget and CPMG-2 ($p_Z=0.268\%$) does not. The critical exponent is $\chi_{\mathrm{crit}}=4.74\times10^{-3}$, so with $\tau=10$ $\mu$s the screening test requires $T_2^*>2.11$ ms for $\gamma=1$ and $T_2^*>145$ $\mu$s for $\gamma=2$.

\subsection{Finite-statistics construction}

\textbf{Counts.} In a block of $N$ gates, the numbers of gates in the seven categories (three intensities times two matching bases, plus the mismatched bases) follow a multinomial distribution with probabilities $\pi_as_b$ and $\tfrac12$. Consider one category of size $n_a^b$ (denoted $n$ locally in this counting derivation). Each of its gates gives, independently, a wrong click with probability $T$, a correct click with probability $Q-T$, or no click with probability $1-Q$, with $Q=Q_a^b$ and $T=T_a^b$. The number $M$ of wrong clicks has the distribution
\begin{equation}
\begin{aligned}
\mathbb{P}(M=j)&=\sum_{k=j}^{n}\frac{n!}{j!\,(k-j)!\,(n-k)!}\,T^j(Q-T)^{k-j}(1-Q)^{n-k}\\
&=\binom{n}{j}T^j\sum_{\ell=0}^{n-j}\binom{n-j}{\ell}(Q-T)^{\ell}(1-Q)^{n-j-\ell}=\binom{n}{j}T^j(1-T)^{n-j},
\end{aligned}
\end{equation}
where the last step is the binomial theorem with $(Q-T)+(1-Q)=1-T$. The error count is therefore binomial with probability $T$, and in the same way the click count $D$ is binomial with probability $Q$. The two counts are correlated, but the construction below does not require their independence.

In the simulations we draw the two counts in sequence, first $D\sim\mathrm{Bin}(n,Q)$ and then $M\,|\,D\sim\mathrm{Bin}(D,T/Q)$. When $Q=0$ both counts are zero. Otherwise a click is wrong with conditional probability $T/Q$, so this two-step draw has the same joint law as the multinomial above. It also guarantees $M\le D\le n$.

\textbf{Clopper--Pearson limits.} For $X\sim\mathrm{Bin}(n,p)$ and $1\le k\le n$, the tail $S_k(p)=\mathbb{P}_p(X\ge k)$ satisfies
\begin{equation}
\frac{dS_k}{dp}=n\binom{n-1}{k-1}p^{k-1}(1-p)^{n-k}=\frac{p^{k-1}(1-p)^{n-k}}{\mathrm{B}(k,\,n-k+1)},\qquad S_k(p)=I_p(k,\,n-k+1),
\end{equation}
where the derivative follows from $r\binom nr=n\binom{n-1}{r-1}$ and $(n-r)\binom nr=n\binom{n-1}{r}$, which make the sum telescope. Integration from $S_k(0)=0$ then gives the regularized incomplete beta function $I_p$. The lower limit solves $S_k(p^L)=\delta$ and the upper limit solves $\mathbb{P}_{p^U}(X\le k)=\delta$, which gives the beta quantiles of Eq.~\eqref{eq:clopper_pearson} \cite{clopper1934}. Because $S_k(p)$ increases with $p$ and decreases with $k$, each one-sided limit fails with probability at most $\delta$.

\textbf{Simultaneous coverage.} The construction bounds twelve probabilities, a gain and an error gain for each of the six intensity--basis categories, each with two one-sided limits. By the union bound, the probability that at least one of the 24 limits fails is at most $24\delta=0.01$. This holds whatever the correlations between the counts.

\textbf{Conservative propagation.} On the event that all limits hold, each bound of Appendix C is evaluated at the end of each interval that makes it worst. The yield bound of Eq.~\eqref{eq:Y1L} has a positive coefficient for $Q_\nu^b$ and negative coefficients for $Q_\mu^b$ and $Q_0^b$, so it uses $Q_\nu^{b,L}$, $Q_\mu^{b,U}$ and $Q_0^{b,U}$. The error bound of Eq.~\eqref{eq:e1U} uses the upper limit $T_\nu^{X,U}$ and the lower limit $T_0^{X,L}$ in its numerator and the conservative yield bound in its denominator. The reconciliation term uses $Q_\mu^{Z,U}$ and the error $\min\{T_\mu^{Z,U}/Q_\mu^{Z,L},\tfrac12\}$. If a denominator vanishes, the corresponding entropy is set to one; an incompatible negative numerator in the phase bound is also assigned entropy one. For valid inputs each substitution can only lower the rate, so the resulting estimate satisfies $\hat R_{\mathrm{cons}}\le R_L^{\mathrm{gate}}$ with probability at least 99\%. The statement is a confidence bound on the asymptotic rate of the iid model.

\textbf{Share of positive estimates.} For each block size $N$ and each sequence we simulate $K$ independent blocks and record $J_j=\mathbb 1\{\hat R_{\mathrm{cons},j}>0\}$. By linearity of expectation, the share $\hat F_+(N)=K^{-1}\sum_jJ_j$ is an unbiased estimate of the probability $F_+(N)$ that a block gives a positive estimate. The count $\sum_jJ_j$ is binomial, so a one-sided Clopper--Pearson limit bounds $F_+(N)$ from below. With $c$ comparisons (block sizes times sequences), we use the level $\delta_s=0.05/c$ for each limit. By the union bound, all lower limits then hold together with probability at least 95\%. The reference block size is the first sampled $N$ whose lower limit reaches 0.90. It is a sampled point, not a continuous root, and the sampled shares need not increase with $N$.


\section{Illustrative adversarial profiles and estimator response}
\label{app:eve}

Both tests use the initial intensities $(\mu,\nu)=(0.1,0.02)$, the selection probabilities and detector parameters of Table~\ref{tab:parameters}, and calibration (i) at $\tau_c=\tau$. The memory is unprotected in the first test; the second compares free evolution and CPMG-4. All rates use Eq.~\eqref{eq:Rgate} with exact model-generated observables. For these tests write $d_0\equiv\pdark$ for the background probability per gate, distinct from the dark-only probability $d$ of Sec.~\ref{sec:key_rate}. The tests probe the estimator under the adopted receiver assumptions and leave the design maps of Sec.~\ref{sec:res_inverse} unchanged.

\subsection{PNS-inspired photon-number-dependent yield profile}

\begin{figure}[htbp]
\centering
\includegraphics[width=0.9\textwidth]{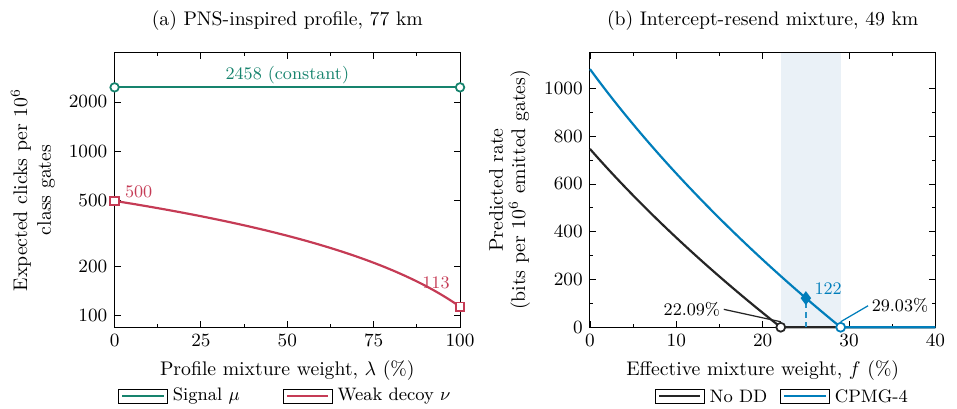}
\caption{Estimator stress tests, separate from the inverse-design calculations of Sec.~\ref{sec:res_inverse}. (a) Expected detections per $10^6$ gates \emph{of the indicated intensity and matching-basis class} versus the profile mixture weight $\lambda$, for a PNS-inspired mixture of common photon-number profiles at 77~km. The signal class stays at 2458 detections per $10^6$ class gates, whereas the weak-decoy class falls from 500 to 113. (b) Predicted asymptotic key-rate lower bound per $10^6$ \emph{emitted gates in total} versus the effective mixture weight $f$ at 49~km, with fixed gains and the initial intensities; the horizontal axis covers part of the interval $[0,1]$. The shaded interval, from 22.09\% (included) to 29.03\% (excluded), identifies where CPMG-4 alone gives a positive predicted rate; open circles mark the zeros of each signed rate (Table~\ref{tab:eve_ir}), and the diamond shows the CPMG-4 result at $f=0.25$ (122.02). The two panels use different normalizations, and both weights are model parameters.}
\label{fig:eve_tests}
\end{figure}

A low signal QBER alone cannot resolve the photon-number origin of detections. To isolate that ambiguity, define the genuine detection probability of the honest channel, $g_a=1-e^{-a\psurv(L)}$, and the Poisson multiphoton probability
\begin{equation}
P_{\geq2}(a)=\sum_{n=2}^{\infty}e^{-a}\frac{a^n}{n!}=1-e^{-a}(1+a).
\end{equation}
Consider at $L=77$~km an effective profile of genuine photon-number-resolved detection probabilities $g_n^{\mathrm{PNS}}=0$ for $n=0,1$ and $g_n^{\mathrm{PNS}}=s_{\mathrm{PNS}}$ for $n\geq2$, where
\begin{equation}
s_{\mathrm{PNS}}=\frac{g_\mu}{P_{\geq2}(\mu)}\simeq0.523297<\eta_d.
\label{eq:pns_s}
\end{equation}
The construction therefore stays within the probability range for forwarding a single photon to an idealized detector. How Eve would realize this photon-number operation, load a memory or manipulate the detector is left unspecified. The profile depends on $n$, and Alice's intensity label does not enter it. The signal gain is preserved by design. For a profile-mixture weight $\lambda\in[0,1]$, the common genuine detection probability at photon number $n$ and its Poisson average are
\begin{align}
g_n(\lambda)&=(1-\lambda)[1-(1-\psurv)^n]+\lambda g_n^{\mathrm{PNS}},\\
g_a(\lambda)&=(1-\lambda)g_a+\lambda s_{\mathrm{PNS}}P_{\geq2}(a).
\label{eq:pns_ga}
\end{align}
The signal-priority background convention gives
\begin{align}
Y_n(\lambda)&=g_n(\lambda)+d_0[1-g_n(\lambda)],\\
Q_a(\lambda)&=g_a(\lambda)+d_0[1-g_a(\lambda)],\\
T_a^b(\lambda)&=g_a(\lambda)e_b^{\mathrm{sig}}+\tfrac12 d_0[1-g_a(\lambda)].
\label{eq:pns_observables}
\end{align}
The genuine basis errors $e_b^{\mathrm{sig}}$ are held fixed at their honest-channel values for free evolution to isolate the change in photon-number weights. The weight $\lambda$ parameterizes a convex mixture of profiles and has no direct interpretation as a fraction of attacked pulses. In particular,
\begin{equation}
Y_1(\lambda)=d_0+(1-d_0)(1-\lambda)\psurv(L).
\label{eq:pns_trueyield}
\end{equation}
At the extreme profile ($\lambda=1$), the true yield of single-photon emissions is the background probability $d_0$, not zero. A single-photon click in this profile is a random background event. The lower bound obtained from Eq.~\eqref{eq:Y1L} is zero, and the adopted privacy term vanishes. For the weak intensity the difference in genuine gains is
\begin{equation}
g_\nu(0)-g_\nu(1)=g_\nu-g_\mu\frac{P_{\geq2}(\nu)}{P_{\geq2}(\mu)}.
\end{equation}
At the stated parameters this is positive; the weak gain changes substantially even though the signal gain and signal error gains remain identical. These observations constrain the admissible single-photon yield, although many different channels could produce them. Table~\ref{tab:eve_pns} gives both endpoints, and Fig.~\ref{fig:eve_tests}(a) displays the gain dependence on the profile weight. In the table, the model value of the single-photon yield equals the background probability at $\lambda=1$, while its decoy-state lower bound is zero.

The PNS-inspired profile is a photon-number-dependent yield model with intensity-independent conditional yields. By construction, it leaves the signal observables unchanged and alters the weak-decoy gain, and at \(\lambda=1\) the lower bound on the single-photon yield falls to zero. The example shows the constraint that the decoy measurements add. It is a yield model and specifies no optical attack.

\begin{table}[htbp]
\caption{PNS-inspired common-yield test at 77~km with free memory evolution. Gains, conditional signal errors, and yields are percentages. Rates are bits per million total emitted gates. Values are model predictions for the stated profile.}
\label{tab:eve_pns}
\begin{ruledtabular}
\begin{tabular}{lrr}
Quantity & Honest channel & Extreme profile\\
\colrule
$100Q_\mu$ & 0.245840 & 0.245840\\
$100Q_\nu$ & 0.050016 & 0.011327\\
$100E_\mu^Z$ & 3.091119 & 3.091119\\
$100E_\mu^X$ & 7.555089 & 7.555089\\
Signal QBER (\%) & 5.323104 & 5.323104\\
$100Y_1$ (model value) & 2.452402 & 0.001000\\
$100Y_1^{Z,L}$ & 2.449913 & 0\\
$10^6 R_L^{\mathrm{gate}}$ & 158.633 & 0\\
\end{tabular}
\end{ruledtabular}
\end{table}

\subsection{Effective intercept-resend perturbation}

For an ideal qubit measured and resent in a uniformly random BB84 basis, an error occurs in the matched basis when the wrong basis was used (probability $1/2$) and the resulting outcome is wrong (probability $1/2$). The error probability is $1/4$. Equivalently, letting $\Pi_{bk}$ be the projectors of the two BB84 bases, the measure-and-prepare channel is
\begin{equation}
\mathcal I_{\mathrm{IR}}(\rho)=\tfrac12\sum_{b\in\{X,Z\}}\sum_{k=0}^1\Pi_{bk}\rho\Pi_{bk}.
\end{equation}
A mixture with the identity, $\mathcal E_f(\rho)=(1-f)\rho+f\mathcal I_{\mathrm{IR}}(\rho)$, gives the matched-basis disturbance $f/4$ for $0\le f\le1$. The mixture acts on the effective genuine qubit; we do not model how such an operation acts on all the photons of an optical pulse. We assume its independence of the fiber and memory channels, with the same genuine gains and background probability as in the honest channel. Composing the two independent bit-flip probabilities in either basis gives
\begin{equation}
q_f=q(1-f/4)+(1-q)f/4=q+(1-2q)f/4.
\label{eq:ir_q}
\end{equation}
The memory contributes a further independent phase flip, giving
\begin{align}
e_Z^{\mathrm{sig}}(f)&=q_f,\\
e_X^{\mathrm{sig},(m)}(f)&=q_f+(1-2q_f)p_Z^{(m)},\\
T_a^{b,(m)}(f)&=g_a e_b^{\mathrm{sig},(m)}(f)+\tfrac12 d_0(1-g_a).
\label{eq:ir_T}
\end{align}
The gain $Q_a=g_a+d_0(1-g_a)$ and thus the lower yield estimates remain fixed within this specific test. The change in $T_\nu^X$ affects privacy, while that in $T_\mu^Z$ affects reconciliation. At a fixed $f$ the transfer identity still holds with $q$ replaced by $q_f$; as $f$ varies, $e_{\mathrm{base}}$, $\kappa$, and $B$ are not fixed. The appropriate rate is recomputed from Eq.~\eqref{eq:Rgate} at each $f$.

At $L=49$~km, the signed rate is continuous and decreases through a single zero for each tested control on the interval $0\le f\le1$ (here the matched errors remain below $1/2$ and increase with $f$; the privacy term is nonincreasing and the reconciliation term increases). Solving for these zeros on the signed rate, instead of on the clipped zero plateau, gives the boundaries in Table~\ref{tab:eve_ir}. Between the lower root (included) and the upper root (excluded), free evolution gives zero and CPMG-4 a positive predicted rate, and $f=0.25$ lies in this interval. The boundaries belong to the chosen disturbance model and fixed source configuration; they are not estimates of the fraction of pulses an adversary would intercept.

\begin{table}[htbp]
\caption{Effective intercept-resend mixture at 49~km. The boundary $f_0$ is the zero of the signed rate as a function of the effective mixture weight $f$; positive rate requires $f<f_0$ within the studied model. The last three columns use $f=0.25$. Rates are bits per million total emitted gates.}
\label{tab:eve_ir}
\begin{ruledtabular}
\begin{tabular}{lrrrrr}
Control & $100 f_0$ & $100p_Z^{(m)}$ & $100e_1^{X,U}$ & $100E_\mu^Z$ & $10^6R_L^{\mathrm{gate}}$\\
\colrule
No DD & 22.09058 & 4.758129 & 12.21691 & 8.01779 & 0\\
CPMG-4 & 29.02775 & 0.069783 & 8.19652 & 8.01779 & 122.017\\
\end{tabular}
\end{ruledtabular}
\end{table}

\subsection{Local control and comparison with a reference}

DD is performed on the trusted receiver. If a local trace-preserving map $\mathcal E_B(\rho)=\sum_i K_i\rho K_i^\dagger$ has $\sum_i K_i^\dagger K_i=I_B$, then by cyclicity of the partial trace with operators acting on $B$,
\begin{equation}
\begin{aligned}
\rho'_E&=\sum_i\mathrm{Tr}_B[(K_i\otimes I_E)\rho_{BE}(K_i^\dagger\otimes I_E)]\\
&=\mathrm{Tr}_B[(\textstyle\sum_i K_i^\dagger K_i\otimes I_E)\rho_{BE}]=\rho_E.
\end{aligned}
\end{equation}
The identity concerns the unconditional marginal; Eve's conditional information after Bob's measurement and public communication needs a separate argument.

The observed gains and error gains of Eq.~\eqref{eq:observed_gains} can be compared with an independently calibrated honest reference by means of the simultaneous confidence intervals of Sec.~\ref{sec:experiments}, under iid acquisition. A rejection is evidence against the reference model and says nothing about who caused the deviation (Sec.~\ref{sec:limitations}). Calibration uncertainty, drift, inter-round correlations and multiple comparisons across configurations would require a separate treatment.

\subsection{Numerical verification of the stress tests}

The accompanying scripts evaluate the two scenarios independently of the main code. Explicit Poisson sums with photon numbers $0\le n\le59$ agree with the closed gains and error gains for 201 mixture weights in the PNS-inspired test to $3.04\times10^{-18}$ in absolute probability; the signal observables remain invariant to $4.34\times10^{-19}$. A separate density-matrix evaluation of the four BB84 states, the effective measure-and-prepare channel, fiber depolarization, and memory phase flips over 402 control-weight configurations agrees with the predicted error probabilities to $1.12\times10^{-16}$. Independently assembled rates agree to $1.74\times10^{-18}$ bits per gate. Signed-rate roots have residuals below $3.5\times10^{-19}$ bits per gate and opposite signs on either side at offsets $10^{-6}$ in $f$. The lower-yield and upper-error inequalities were additionally checked on 10\,000 random common photon-number profiles in both bases with seed 2026121419, without violations at tolerance $10^{-12}$. These checks verify the implementation and reproduce the reference values reported in Tables~\ref{tab:eve_pns} and~\ref{tab:eve_ir}.

\clearpage
\section{Notation}
\label{app:symbols}

\begin{table}[h!]
\caption{Physical and optical notation.}
\label{tab:symbols}
\begin{ruledtabular}
\begin{tabular}{lll}
Quantity & Symbol & Unit \\
\colrule
\multicolumn{3}{l}{\textit{Optical channel and protocol}}\\
Intensity and photon number & $a,\mu,\nu;\ n$ & photons/pulse; 1\\
Poisson probability & $P_a(n)$ & 1\\
Intensity and matching-basis probabilities & $\pi_a,s_b$ & 1\\
Fiber distance and attenuation & $L,\alpha$ & km; dB/km\\
Detector and memory efficiencies & $\eta_d,\eta_{\mathrm{mem}}$ & 1\\
Fiber transmission and single-photon survival & $\eta_{\mathrm{att}},\psurv$ & 1\\
Genuine signal detection probability & $\psig,g_a$ & 1\\
Dark-count probability and dark-only probability (baseline) & $\pdark,d$ & 1\\
Depolarization and reference probability & $\pdepol,p_0$ & 1\\
Reference distance & $L_{\mathrm{ref}}$ & km\\
Genuine bit-flip probability in fiber & $q$ & 1\\
Background probability in adversarial profiles & $d_0=\pdark$ & 1\\
PNS-inspired profile weight and detection probability & $\lambda,s_{\mathrm{PNS}}$ & 1\\
Effective intercept-resend weight and combined error & $f,q_f$ & 1\\
Genuine basis-dependent error & $e_b^{\mathrm{sig}},e_Z,e_X^{(m)}$ & 1\\
\multicolumn{3}{l}{\textit{Memory and control}}\\
Storage and correlation times & $\tau,\tau_c$ & s\\
Correlation ratio and reciprocal & $x=\tau_c/\tau,\ u=1/x$ & 1\\
Reference calibration and free coherence time & $T_{2,\mathrm{ref}},T_{2,\mathrm{free}}$ & s\\
Reported inhomogeneous coherence time & $T_2^*$ & s\\
Memory Hamiltonian & $\hat{H}(t)$ & energy\\
Noise fluctuation and RMS amplitude & $\beta(t),\sigma_\beta$ & rad/s\\
Reference amplitude & $\sigma_{\beta,\mathrm{ref}}$ & rad/s\\
Noise autocorrelation and spectrum & $C(\Delta t),S_\beta(\omega)$ & rad$^2$/s$^2$; rad$^2$/s\\
Angular frequency & $\omega$ & rad/s\\
Hadamard gate & $\mathsf{H}$ & 1\\
Pulse count and tested family & $m,\mathcal M$ & 1\\
Number of time segments & $M_{\mathrm{seg}}=m+1$ & 1\\
Pulse times and spacing & $t_j,\Delta$ & s\\
Segment length and separation & $d_i,g_{ij}$ & s\\
Normalized segment length and sign & $\delta_i,s_i$ & 1\\
Toggling function and accumulated phase & $y_m(t),\phi_m$ & 1; rad\\
Segment phase and covariance integral & $B_i,J_{ij}$ & rad; s$^2$\\
Dimensionless covariance function and exponential factors & $\Phi_m(u),x_4,x_8$ & 1\\
Dephasing exponent and reference exponent & $\chi_m,\chi_{\mathrm{ref}}$ & 1\\
Coherence factor and filter function & $W_m(t),F_m(\omega)$ & 1; s$^2$\\
Lambert function (principal branch) & $\mathcal W_0$ & 1\\
Residual phase-flip probability & $p_Z^{(m)}$ & 1\\
Independent pulse phase error and total error & $\epsilon,p_{\mathrm{eff}}^{(m)}$ & 1\\
\end{tabular}
\end{ruledtabular}
\end{table}
\clearpage
\begin{table}[h!]
\caption{Cryptographic, inverse-design and statistical notation.}
\label{tab:symbols_crypto}
\begin{ruledtabular}
\begin{tabular}{lll}
Quantity & Symbol & Unit \\
\colrule
\multicolumn{3}{l}{\textit{Decoy estimation and inverse design}}\\
Photon-number yield and conditional error & $Y_n^b,e_n^b$ & 1\\
Gain, error gain and conditional error & $Q_a^b,T_a^b,E_a^b$ & 1\\
Single-photon yield lower bound & $Y_1^{b,L}$ & 1\\
Raw and physical single-photon error bounds & $e_{1,\mathrm{raw}}^{X,U},e_1^{X,U}$ & 1\\
Entropy-maximizing error argument & $\bar e,\bar e_1^{X,U}$ & 1\\
Transfer intercept and slope & $e_{\mathrm{base}},\kappa$ & 1\\
Binary entropy and increasing-branch inverse & $h_2,h_2^{-1}$ & bits; 1\\
Privacy weight and reconciliation cost & $A,B$ & 1; bits per category gate\\
Selection weight and reconciliation factor & $w=\pi_\mu s_Z,f_{\mathrm{EC}}$ & 1\\
Signed rate, truncated lower bound, target & $S,R_L^{\mathrm{gate}},r$ & bits per gate\\
Intensity ratio and lower bound & $\rho,\rho_{\min}$ & 1\\
Common optical grid & $\mathcal D^{\mathrm{grid}}_{\rho_{\min}}$ & 1\\
Rate- and budget-maximizing intensities & $(\mu_R^*,\nu_R^*),(\mu_p^*,\nu_p^*)$ & photons per pulse\\
Fixed-source and optimized thresholds & $p_{\mathrm{crit}},P_{\mathrm{crit}}$ & 1\\
Critical exponent and admissible RMS noise boundary & $\chi_{\mathrm{crit}},\sigma_{\beta,\max}^{(m)}$ & 1; rad/s\\
Minimum tested pulse count and reach & $m_{\min},L_{\mathrm{reach}}^{(m)}$ & 1; km\\
\multicolumn{3}{l}{\textit{Statistical estimation}}\\
Emitted gates and category size & $N,n_a^b$ & 1\\
Detection and erroneous-detection counts & $D_a^b,M_a^b$ & 1\\
Independent block count & $K$ & 1\\
One-sided tail probabilities & $\delta,\delta_s$ & 1\\
Conservative rate estimate & $\widehat R_{\mathrm{cons}}$ & bits per gate\\
Positive-estimate probability and frequency & $F_+^{(m)},\widehat F_+^{(m)}$ & 1\\
\end{tabular}
\end{ruledtabular}
\end{table}


\bibliography{references}

\end{document}